\documentclass[a4paper,11pt]{article}
\usepackage{jheppub}
\renewcommand{\afterTocRuleSpace}{\clearpage}
\usepackage{amsmath,amssymb,mathtools,bm,microtype,xcolor}
\usepackage{tikz}
\usepackage{mathrsfs}
\usetikzlibrary{arrows.meta,decorations.markings}
\definecolor{contour}{RGB}{26,85,128}
\definecolor{contour2}{RGB}{181,89,36}
\hypersetup{colorlinks,citecolor=blue,linkcolor=black,urlcolor=blue,
 pdftitle={A New Spin on Naturalness: Mass and Vacuum Energy Stability in Continuous-Spin Field Theory},
 pdfauthor={Philip Schuster, Gowri Sundaresan, Natalia Toro}}
\newcommand{\dd}{\mathrm d}
\newcommand{\ii}{\mathrm i}

\allowdisplaybreaks[1]
\newcommand{\Piscalar}{\Pi_{\rm scalar}}

\DeclareMathOperator{\sign}{sign}

\usepackage{orcidlink} 

\title{\boldmath A New Spin on Naturalness: Mass and Vacuum Energy Stability in Continuous-Spin Field Theory}
\author[a]{Philip Schuster\orcidlink{0000-0002-6959-8974}}
\emailAdd{schuster@slac.stanford.edu}
\author[a,b]{, Gowri Sundaresan\orcidlink{0000-0003-3417-7739}}
\emailAdd{gowrisun@stanford.edu}
\author[a]{, Natalia Toro\orcidlink{0000-0002-8150-3990}}
\emailAdd{ntoro@slac.stanford.edu}

\affiliation[a]{SLAC National Accelerator Laboratory, Stanford University, Stanford, CA 94309, USA}
\affiliation [b]{Department of Physics, Stanford University, Stanford, CA 94305, USA}

\abstract{Heavy particles can destabilize the mass of a light scalar, and their vacuum energy contributes to the cosmological constant in general relativity. We study both effects in a simple model in which the scalar or graviton is part of a continuous-spin particle (CSP). A CSP is massless and has an infinite tower of helicities that mix under Lorentz boosts by an amount controlled by a spin scale \(\rho\). We find that both effects are absent at one loop for arbitrarily small nonzero \(\rho\). The suppression has a simple physical origin. The spin wave-functions sourced by the virtual excitations of heavy matter have vanishing overlap with the external states in precisely the region of loop momentum responsible for the scalar mass correction. A similar suppression at zero momentum prevents the vacuum energy of heavy matter from sourcing the gravitational field. In both cases the short-distance physics is unchanged. The spin scale itself receives no one-loop correction from heavy matter, suggesting that small \(\rho\) is technically natural. These results point to a possible new approach to the mass hierarchy and cosmological constant problems. Remarkably, the symmetry underlying this mechanism is simply familiar Lorentz invariance, realized for nonzero $\rho$.}

\begin{document}
\maketitle
\flushbottom

\section{Introduction}\label{sec:intro}

The Higgs mass hierarchy problem and the cosmological constant problem both concern the sensitivity of low-energy physics to the effects of heavy particles~\cite{tHooft:1979naturalness,Susskind:1978ms,Weinberg:1989cc,Craig:2022eqo}. A particle of mass \(m\) can generate a correction of order \(m^2\) to the squared mass of a light scalar and of order \(m^4\) to the vacuum energy, up to coupling constants and loop factors. In general relativity the latter contributes to the cosmological constant~\cite{Burgess:2013ara}. How much of this sensitivity follows from our assumptions about the light degrees of freedom? In this paper we explore the possibility, allowed by Lorentz symmetry, that boosts mix different helicity states of a single massless particle. We show in a simple model that, at one loop, heavy matter neither shifts the scalar mass nor sources the gravitational field through its vacuum energy, while the interactions responsible for these effects remain.

As Wigner showed long ago~\cite{Wigner:1939cj}, a massless particle can possess an intrinsic spin scale \(\rho\) with dimensions of mass. The two Casimir invariants of the Poincar\'e group are \(k^2=0\) and \(W^2=-\rho^2\), where \(W^\mu\) is the Pauli--Lubanski vector. For familiar massless particles \(\rho=0\) and helicity is Lorentz invariant. For any nonzero \(\rho\), however small, a bosonic continuous-spin particle (CSP) has one polarization state for every integer helicity. Lorentz boosts mix these states, which together form a single irreducible representation of the Poincar\'e group~\cite{SchusterToro:2013soft,Schuster:2013vpr}. Which of these helicities are most readily produced depends on how the CSP couples to matter. At energies \(E\gg\rho\) and fixed generic kinematics, CSP interactions can closely resemble those of familiar scalars, gauge bosons, or gravitons, with corrections suppressed by powers of \(\rho/E\)~\cite{Schuster:2013vpr,Schuster:2023xqa,KunduST:2026gravity}. We call a CSP scalar-like or graviton-like when its coupling to matter reduces as \(\rho\to0\) to that of a minimally coupled scalar or graviton, respectively, with the other helicities decoupling.

There is nevertheless an important difference between CSP theories and the familiar theories they resemble, concerning precisely the relevant operators at the heart of the hierarchy and cosmological constant problems. At \(\rho=0\), Lorentz invariance allows a scalar mass term, and general covariance allows a cosmological constant. At any nonzero \(\rho\), a mass term for the scalar alone would violate Lorentz invariance by singling out one helicity among infinitely many that mix under boosts. Similarly, the linear source for the metric trace associated with a cosmological constant is no longer gauge invariant on its own. A related source involving both the scalar and tensor components of the CSP is allowed, however, and we must determine whether heavy matter generates it.

This raises a puzzle. If the interactions of a CSP approach those of familiar particles at high energies, how can a modification of physics at arbitrarily low energies affect our sensitivity to arbitrarily heavy particles? 

The resolution of this puzzle lies in the distinction between high energies and large relative boosts. Here the energy is that of the CSP in the reference frame used to label helicity states, and the boost relates this frame to the one in which the momenta of the CSP and the matter coupled to it are collinear. At high energies and fixed relative boosts, as encountered in the tree-level $E\gg\rho$ limit discussed above, CSP interactions approach those of familiar particles. At fixed energy and sufficiently large relative boosts, the two theories can differ dramatically. Remarkably, elementary kinematics implies that the region of loop momentum responsible for the usual ultraviolet (UV) sensitivity of the scalar mass probes precisely this latter limit. The short-distance contribution of heavy matter is unchanged, but its overlap with the physical spin wave-functions vanishes because it arises at large relative boosts in the sense just described. A closely related mechanism removes the UV sensitivity of the gravitational vacuum source. Our primary goal is to show explicitly how this decoupling comes about in a simple model and to understand its physical origin.

Consider a scalar-like CSP coupled with strength \(g\) to a heavy scalar of mass \(m\). At \(\rho=0\) the one-loop self-energy is the familiar scalar bubble. Using a Pauli--Villars regulator of mass \(M_{\rm PV}\), we obtain
\begin{equation}
 \Piscalar(k^2)=\frac{g^2}{32\pi^2}
 \left[\log\frac{M_{\rm PV}^2}{m^2}
 +O\!\left(\frac{k^2}{m^2}\right)\right].
 \label{eq:intro-scalar}
\end{equation}
The dependence on the regulator is absorbed into a mass counterterm, but the sensitivity to the heavy mass remains. For example, doubling \(m\) while holding the other short-distance parameters fixed changes \(\Piscalar(0)\) by \(-g^2\log 4/(32\pi^2)\), independently of the regulator. Since \(g\) has dimensions of mass, for \(g\sim m\) this is a change of order \(m^2/(32\pi^2)\) in the squared mass of the light scalar.

At nonzero \(\rho\), the self-energy acquires a nontrivial spin structure. As we show in Sections~\ref{sec:matter} and~\ref{sec:overlaps}, its dependence on the heavy mass separates from its spin dependence in a particularly simple way,
\begin{equation}
 \Pi_{hh'}(k^2)=
 \underbrace{\Piscalar(k^2)}_{\substack{\text{short-distance}\\ \text{contribution}}}
 \times
 \underbrace{\langle h|\Phi|h'\rangle}_{\text{spin overlap}}
 +~\frac{g^2}{32\pi^2}O\!\left(\frac{k^2}{m^2}\right).
 \label{eq:intro-schematic}
\end{equation}
All of the logarithmic sensitivity to the heavy mass resides in the first factor, which is independent of \(\rho\). The second factor depends on the spin wave-functions and is independent of the heavy mass. At \(\rho=0\) it is unity for the scalar. Remarkably, for any nonzero \(\rho\) it vanishes for every pair of helicities. The entire UV-sensitive contribution to the mass correction therefore drops out.

The tadpole calculation exhibits the same separation between short-distance physics and spin wave-function overlaps. At \(\rho=0\) we recover the familiar scalar tadpole and gravitational vacuum source, with their respective \(m^2\) and \(m^4\) dependence on the heavy mass. At nonzero \(\rho\) these same contributions are present in the matter loop. Their overlaps with a homogeneous CSP field, however, vanish. In particular, the linear source allowed by CSP gauge invariance is not generated by either coupling.

The suppression of short-distance contributions by wave-function overlaps is reminiscent of mechanisms for generating hierarchies in theories with extra dimensions, such as the Randall--Sundrum model with bulk fermions~\cite{Randall:1999ee,Grossman:1999ra,Gherghetta:2000qt} and models with split fermions~\cite{ArkaniHamed:1999dc}. What is particularly striking here is that the overlaps are in spin space, and their structure follows from ordinary Poincar\'e invariance in \(3+1\) dimensions.

To clarify the physical origin of this suppression, we sharpen the two kinematic observations made above. First, a scalar-like source emits a CSP of helicity zero in its own rest frame. Even virtual matter picks out a preferred frame for defining helicity, as we explain in Section~\ref{sec:review}. This frame is reached from the reference frame by a combination of a boost and a rotation that leaves the CSP four-momentum \(k\) unchanged, called a null rotation. Null rotations belong to the little group of a massless particle, and for any nonzero \(\rho\) a sufficiently large one spreads the helicity-zero state over arbitrarily many helicities~\cite{SchusterToro:2013soft,Schuster:2014hca,Schuster:2023xqa}. For virtual matter of momentum \(\ell\) in the loop, the mixing is controlled by the dimensionless parameter
\[
 \frac{\rho\,|\bm\ell_T|}{|k\cdot\ell|},
\]
where \(\bm\ell_T\) is the component of \(\ell\) transverse to the direction of propagation of the CSP in the reference frame (Section~\ref{ssec:null-derivation}). The second observation is a property of the ordinary scalar bubble, entirely independent of continuous spin. The two virtual matter particles can be arbitrarily far off shell, yet the mass correction comes from configurations in which their virtualities are equal. Since the virtualities differ by \(2k\cdot\ell\), these configurations have \(k\cdot\ell=0\), the limit of infinite relative boost. For an ordinary scalar this is of no consequence. For a CSP, however small its \(\rho\), the overlap of the state sourced by the virtual matter with any fixed helicity vanishes in this limit (Figure~\ref{fig:spin-cylinder}).

For the tadpole the kinematics are even simpler. Momentum conservation requires the external momentum itself to vanish. Thus \(k\cdot\ell\to0\) for every fixed loop momentum. The spin wave-function sourced by the virtual matter oscillates increasingly rapidly in this limit, and its overlap with a homogeneous field vanishes.

We can now give a partial answer to the question posed at the outset. In our simple model, changing how the light degrees of freedom transform under Lorentz boosts removes both sensitivities to heavy matter at one loop. What makes this particularly intriguing is that we can take \(\rho\) arbitrarily small. At fixed generic kinematics, the amplitudes for emission of scalar and gravitational radiation then approach their familiar values to arbitrary accuracy, while the scalar mass correction and gravitational vacuum source remain exactly zero. Moreover, the spin scale \(\rho\) itself receives no one-loop correction from heavy matter, suggesting that small \(\rho\) is technically natural. These results suggest that the assumptions we make about the light degrees of freedom may be as important for understanding naturalness as those we make about physics at short distances.

Several steps remain before these ideas can be applied directly to the Higgs mass hierarchy problem. The Higgs boson is massive and belongs to an electroweak doublet with gauge and Yukawa interactions. We would therefore like to understand whether the protection of the scalar mass survives in a massive phase of the CSP and with more realistic interactions. For gravity, the connection to the cosmological constant is more direct, but an important open question is whether the linear theory used here admits a non-linear completion in which the insensitivity to vacuum energy survives. We discuss these questions in Section~\ref{sec:discussion}.

The couplings to matter that we use are effective descriptions, with a non-locality dictated by CSP gauge invariance.\footnote{The light-cone structure of the currents we use here suggests that an equivalent local gauge theory description may be possible (see Section~\ref{sec:discussion}).} As emphasized in ref.~\cite{Schuster:2023xqa}, a large class of such couplings agree in their description of CSP radiation, but differ at order \(k^2\). It is precisely at this order that the first non-vanishing contributions to the CSP self-energy appear. Although these corrections depend on the particular choice of coupling, they are of interest for three reasons.
\begin{itemize}
\item First, they allow us to address an important question about the quantum theory. Even if the massless modes of every helicity survive, do they continue to transform as a CSP with the same spin scale? We find
\begin{equation}
 \Pi_{hh'}(k^2)=\delta_{hh'}\,\frac{g^2}{32\pi^2}\left(n_J\,\frac{k^2}{m^2}+O\!\left(\frac{k^4}{m^4}\right)\right)\qquad(\rho\neq0).
 \label{eq:intro-csp}
\end{equation}
The numerical value of \(n_J\) depends on the coupling to matter. Its \emph{independence of helicity}, however, has a simple physical significance. The loop rescales the residue of the massless pole by a common factor, leaving unchanged the way boosts mix the helicities. Thus the spin scale \(\rho\) receives no one-loop correction.

\item Second, even establishing the vanishing of the mass correction involves subtleties in defining both the Minkowski loop integrals and the integrals over the auxiliary variable \(\eta\) that encodes spin in the gauge theory of ref.~\cite{Schuster:2014hca}. That we obtain an analytic self-energy near \(k^2=0\), in agreement with a direct calculation at \(k^2=0\), provides an important check of our methods. Understanding the behavior of the self-energy away from \(k^2=0\) is also necessary for propagator resummation, an interesting problem beyond the scope of this work.

\item Finally, we do not yet know the analogue of minimal coupling for CSPs. The ``temporal current'' of ref.~\cite{Schuster:2023xqa}, which we study here for its simplicity, illustrates one of the challenges. Its phase oscillates increasingly rapidly as both matter legs of equal mass approach their mass shells, making it unsuitable for describing the two-particle threshold. The ability to compute loop corrections away from \(k^2=0\) opens up the possibility of using familiar requirements of quantum field theory, such as unitarity and causality, to distinguish among interactions that give identical predictions for CSP radiation.
\end{itemize}

We use the CSP gauge theory of ref.~\cite{Schuster:2014hca}, in which the action reduces at \(\rho=0\) to a sum of actions for individual helicities. For related work see refs.~\cite{Schuster:2013pta,Rivelles:2014fsa} and the review by Bekaert and Skvortsov~\cite{Bekaert:2017khg}. Other approaches to describing free CSPs make use of modified Wigner equations~\cite{Najafizadeh:2017tin}, the frame-like formalism~\cite{KZ:2018frame} and BRST methods~\cite{Metsaev:2018brst,BKT:2018brst}. Takata~\cite{Takata:2024srr} has also given an unconstrained formulation in which the action contains no \(\delta\)-functions. Metsaev constructed cubic interactions of CSPs with matter in light-cone gauge~\cite{Metsaev:2017cuz,Metsaev:2025qkr}. CSP interactions have also been studied through exchange between conserved sources~\cite{BMN:2017exchange,Rivelles:2023hzo} and on-shell scattering amplitudes~\cite{Bellazzini:2024onshell,Basile:2026spinor}. Worldline couplings to matter were developed in ref.~\cite{Schuster:2023xqa} and subsequently used to compute scattering amplitudes~\cite{Schuster:2023jgc} and to study linearized continuous-spin gravity~\cite{KunduST:2026gravity}. A nonzero spin scale for the photon has consequences for the thermodynamics of a photon gas~\cite{SST:2025thermal} and for atomic transition rates~\cite{Reilly:2025lnm,Reilly:2025vqs}. The possibility that continuous spin could shed light on the hierarchy and cosmological constant problems was raised in ref.~\cite{Schuster:2023xqa}. In particular, it was suggested that the analytic structure of the theory in the auxiliary spin variable \(\eta\) might play a role in protecting scalar masses. Here we investigate these questions by computing the one-loop radiative corrections due to heavy matter.

Section~\ref{sec:review} reviews continuous-spin fields and their simplest couplings to matter. We introduce one important new ingredient, a definition of the spin integral directly in Minkowski space. This definition is motivated by tree-level factorization and resolves an issue concerning the CSP propagator raised in ref.~\cite{BMN:2017exchange}. Section~\ref{sec:matter} computes the one-loop self-energy and isolates its short-distance and spin-dependent factors, as in eq.~\eqref{eq:intro-schematic}. Section~\ref{sec:overlaps} explains why the UV-sensitive contribution vanishes upon taking overlaps with physical spin wave-functions and derives eq.~\eqref{eq:intro-csp}. Section~\ref{sec:tadpoles} identifies the tadpole allowed by CSP gauge invariance and shows that it is not generated by a loop of heavy matter. Section~\ref{sec:discussion} discusses the implications of our results and the steps needed to apply them to the hierarchy and cosmological constant problems. The appendices contain supporting derivations.

\section{Continuous-Spin Fields and Simple Interactions with Matter}\label{sec:review}
This section introduces the continuous-spin field and its gauge redundancy, its helicity wave-functions, and its coupling to a matter particle, at the level needed for the loop calculations. Much of this material is a brief review of results in refs.~\cite{Schuster:2014hca,Schuster:2023xqa}. The new element is the formulation in Section~\ref{ssec:newEtaIntegral} of the spin integral directly in Minkowski space, which is essential to our calculation and which also addresses points raised in ref.~\cite{BMN:2017exchange}. The ordinary massless scalar, the Maxwell field, and linearized general relativity are embedded in the $\rho=0$ limit of the continuous-spin field theory \cite{Schuster:2014hca,Schuster:2023xqa,KunduST:2026gravity}, and we use them as reference points throughout.

\subsection{A field for all helicities}
A CSP field must carry every integer helicity at once. A compact way to do this is to let the field depend on an auxiliary dimensionless four-vector $\eta^\mu$ in addition to $x^\mu$ \cite{Schuster:2014hca,Schuster:2023xqa},
\begin{equation}
 \Psi(\eta,x)=\sum_{n\ge0}\frac{1}{n!}\,\eta^{\mu_1}\cdots\eta^{\mu_n}\,\Psi_{\mu_1\cdots\mu_n}(x).
 \label{eq:tower}
\end{equation}
The coefficients are symmetric tensor fields of every rank, expressible in terms of a scalar $\varphi$, a vector $A_\mu$, a rank-two tensor $h_{\mu\nu}$, and so on. With $\Delta=\partial_\eta\cdot\partial_x+\rho$, the free action is
\begin{equation}
 S_0=\frac12\int\dd^4x\,[\dd^4\eta]\,
 \left\{\delta'(\eta^2+1)\,\partial_\mu\Psi\,\partial^\mu\Psi
       +\tfrac12\delta(\eta^2+1)(\Delta\Psi)^2\right\},
 \label{eq:action}
\end{equation}
using signature $(+---)$. This action is invariant under the gauge transformations, written in momentum space for plane waves $e^{-\ii k\cdot x}$,
\begin{equation}
 \delta\Psi(k)=D_k\epsilon+(\eta^2+1)^2\chi,
 \label{eq:gauge}
\end{equation}
for arbitrary $\epsilon(\eta,k)$ and $\chi(\eta,k)$, where $D_k=-\ii k\cdot\eta-\tfrac12(\eta^2+1)\Delta_k$ and $\Delta_k=\rho-\ii k\cdot\partial_\eta$. The spin scale $\rho$ enters only through $\Delta$. The $\chi$ symmetry reflects the fact that the action depends only on the value of $\Psi$ and its first normal derivative on the hyperboloid $\eta^2=-1$~\cite{Rivelles:2017remarks}. The bracketed integrals over $\eta$ in eq.~\eqref{eq:action} are defined in Section~\ref{ssec:newEtaIntegral}. Until then we need only that they obey the usual $\delta$-function identities and allow integration by parts in $\eta$.

\subsection{Helicity wave-functions and conserved sources}\label{ssec:wavefunctions}
The free equation of motion obtained by varying \eqref{eq:action} admits a basis, up to gauge, of plane-wave solutions $e^{-\ii k\cdot x}\psi_h(\eta)$ with $k^2=0$, one for each integer helicity $h$.
Following refs.~\cite{Schuster:2014hca,Schuster:2023xqa}, we introduce a null reference vector $q$ with $k\cdot q=1$ and two null polarization vectors $\varepsilon_\pm$ orthogonal to $k$ and $q$, with $\varepsilon_+\cdot\varepsilon_- = -2$, and take
\begin{equation}
 \psi_h(\eta)=e^{-\ii\rho\,\eta\cdot q}\,(\eta\cdot\varepsilon_\pm)^{|h|},
 \label{eq:helicitywave}
\end{equation}
with $\varepsilon_+$ for $h>0$ and $\varepsilon_-$ for $h<0$. At $\rho=0$ the phase is absent and $\psi_h$ is a polynomial of degree $|h|$: a constant for the scalar, $\eta\cdot\varepsilon_\pm$ for the two photon polarizations, and $(\eta\cdot\varepsilon_\pm)^2$ for the two graviton polarizations. Lorentz transformations do not mix these, and each helicity is a separate particle. At nonzero $\rho$, the expansion of $\psi_h$ in powers of $\eta$ contains every rank starting at $|h|$.

The reference vector $q$ labels the frame in which the states~\eqref{eq:helicitywave} diagonalize the helicity operator. Specifically, the helicity operator generates rotations that preserve both $k$ and $q$. In a frame where the CSP travels along the $z$-axis and $\bm q$ points in the opposite direction, helicity is the angular momentum about the $z$-axis. Boosts along this axis leave the helicity operator unchanged. We will call this family of frames a \emph{helicity frame}, and use $q$ to label it (see related constructions in~\cite{Cosyn:2020tagged,Csaki:2021multiparticle}).

A particle of momentum $p$ naturally picks out a helicity frame for the CSP, namely one in which rotations about the direction of propagation of the CSP leave $p$ unchanged. For a massive particle, its rest frame is an obvious choice. But a particle with null or spacelike momentum also picks out a helicity frame provided $k\cdot p\ne0$, since we can always choose a timelike linear combination of $p$ and $k$ as the time axis. Clearly, adding any multiple of $k$ to $p$ leaves its helicity frame unchanged.

One can transform from one helicity frame to another by a combination of a boost and a rotation that leaves the CSP four-momentum $k$ unchanged, called a \emph{null rotation}. If the two helicity frames are labeled by $q$ and $q'$, the null rotation takes
\[
 q\longrightarrow q'=q+b_T+\tfrac12|\bm b_T|^2 k,
\]
where $b_T$ is transverse to both $k$ and $q$. The component along $k$ is fixed by the requirement that $q'$ be null. Throughout this paper, a subscript $T$ denotes the two spacelike components transverse to a specified pair of four-vectors, usually $k$ and either $q$ or a physical momentum.

The two components of $\bm b_T$ parametrize the null rotation. Its magnitude is Lorentz invariant,
\[
 |\bm b_T|^2=-(q'-q)^2.
\]
In the language of the Little Group $E(2)$, null rotations are generated by the two translation generators $\bm T$, which obey $\bm T^2=\rho^2$, or $W^2=-\rho^2$ for the Pauli--Lubanski vector $W$~\cite{Wigner:1939cj,Bargmann:1948ck}, \cite[Sec.~II]{SchusterToro:2013soft}.

At nonzero $\rho$, a state of definite helicity in one helicity frame is generally a superposition of helicities in another. To see how this works, consider the helicity-zero wave-function $\psi_0(\eta)$ in~\eqref{eq:helicitywave}. Up to a gauge transformation, a null rotation takes it to the plane wave
\begin{equation}
 e^{-\ii\rho\,\eta\cdot V},\qquad k\cdot V=1,
 \label{eq:planewave-source}
\end{equation}
with $V$ the rotated reference vector. This state has helicity zero in the helicity frame of $V$. In the helicity frame of $q$, the same state is a superposition of helicities, with coefficients $J_h(\rho|\bm b_T|)$ up to phases. Two properties of these coefficients are central to what follows,
\begin{equation}
 \sum_{h=-\infty}^{\infty}J_h^2(\rho|\bm b_T|)=1,\qquad
 \lim_{|\bm b_T|\to\infty}J_h^2(\rho|\bm b_T|)=0\quad\text{at fixed $h$ and $\rho>0$}.
 \label{eq:helicity-spread}
\end{equation}
The rotated state keeps unit norm, while its overlap with any fixed helicity becomes arbitrarily small, because it is shared among a number of helicities of order $\rho|\bm b_T|$ that grows without bound. For $\rho|\bm b_T|\ll1$ the state is instead helicity zero up to corrections of order $\rho|\bm b_T|$. This is the sense in which a CSP with small $\rho$ resembles an ordinary scalar: the resemblance holds for null rotations small compared with $1/\rho$, not uniformly.

We will use the plane waves~\eqref{eq:planewave-source} throughout our analysis. The reference vector $V$ need not be null. Indeed, adding a multiple of $k$ to $V$ leaves its helicity frame unchanged and, for null $k$, amounts to a gauge transformation of the wave-function (Appendix~\ref{app:free}).

Adding $\int\dd^4x\,[\dd^4\eta]\,\delta'(\eta^2+1)\,J(\eta,x)\Psi(\eta,x)$ to the action couples the field to a source $J$. Gauge invariance requires $\delta(\eta^2+1)\Delta J=0$. We call a source satisfying this condition weak harmonic. If $\Delta J=0$ for all $\eta$, we call it strong harmonic. The plane waves \eqref{eq:planewave-source} obey this stronger condition, as do the wave-functions \eqref{eq:helicitywave} and the matter current of Section~\ref{ssec:matter-coupling}. For a strong-harmonic source, we can choose the sourced field to satisfy $\Delta\Psi=0$ for all $\eta$. The wave equation then reduces to
\[
 \delta'(\eta^2+1)\Box\Psi=\delta'(\eta^2+1)J,
\]
and the components of the source, defined as in \eqref{eq:tower}, obey
\begin{equation}
 \partial^\mu J_{\mu\mu_1\cdots\mu_n}=-\rho\,J_{\mu_1\cdots\mu_n}.
 \label{eq:conservation}
\end{equation}
At $\rho=0$, currents of each rank are separately conserved. At nonzero $\rho$, a scalar source $J$, for example, requires a vector current with divergence $\partial^\mu J_\mu=-\rho J$, which in turn requires a rank-two current, and so on. More generally, the lowest-rank current, if of positive rank, must be conserved, and is accompanied by an infinite tower of higher-rank currents whose divergences are fixed by eq.~\eqref{eq:conservation}.

For the interactions considered here, each successive rank in this tower is suppressed by an additional power of $\rho$ at fixed generic kinematics. The lowest-rank independent current therefore determines which familiar theory the CSP resembles at small $\rho$. The usual soft theorems allow only three possibilities for leading long-range interactions~\cite{Weinberg:1964ew,Schuster:2013vpr,Porrati:2012rd}. A scalar source gives a scalar-like CSP, a conserved vector current gives a vector-like CSP, and a conserved stress tensor gives a graviton-like CSP.

\subsection{The \texorpdfstring{$\eta$}{eta}-space spin integral in Minkowski space}\label{ssec:newEtaIntegral}
The preceding analysis used two properties of the measure $\dd\mu(\eta)=[\dd^4\eta]\,\delta'(\eta^2+1)$: that it computes sums of contractions of tensor components of $\Psi$ and that it satisfies $\delta$-function and integration-by-parts identities underpinning the variational argument of Section \ref{ssec:wavefunctions}.  It is not clear that they are compatible --- for example, an ordinary integral over the hyperboloid $\eta^2=-1$ fails the first requirement, as its infinite volume makes all tensor moments diverge. Yet both requirements must be met for the tree-level residue from $\Psi$ exchange at $k^2=0$ to represent propagation of exactly one CSP.  It is instructive to derive the definition of $\dd\mu(\eta)$ from \cite{Schuster:2014hca}, which has both needed properties, directly from the physical residue requirement. This fully specifies the measure on entire functions of $\eta$, which we then extend to functions with branch cuts as encountered at one loop. 

The form of the residue follows from Little Group covariance alone \cite{Wigner:1939cj,Bargmann:1948ck}, \cite[Sec.~II]{SchusterToro:2013soft}, \cite{Bellazzini:2024onshell,Basile:2026spinor}. Let one source emit the plane wave \eqref{eq:planewave-source} with reference vector $V_L$ and another absorb the one with $V_R$. At null $k$, the helicity frames defined by $V_L$ and $V_R$ are related by a null rotation with $|\bm b_T|=r$, where $r^2=-(V_L-V_R)^2$. The tree-level residue $\mathcal R_{\rm tree}(r)$ is the overlap of the helicity-zero states defined in these two frames. A null rotation of one source translates $\bm b_T$, so that $W^2=\nabla_{\bm b_T}^2$, and a single CSP requires
\begin{equation}
 (W^2+\rho^2)\,\mathcal R_{\rm tree}=(\nabla_{\bm b_T}^2+\rho^2)\,\mathcal R_{\rm tree}=0,\qquad \mathcal R_{\rm tree}(0)=1,
 \label{eq:casimir-cut}
\end{equation}
where the normalization follows from the unit overlap of a state with itself. The solution is $\mathcal R_{\rm tree}(r)=J_0(\rho r)$. It is one at $\rho=0$, where helicity zero is the same state in every frame, and it can be written as a sum over one intermediate state for each integer helicity (Appendix~\ref{app:free}). In other words, the helicity states are the cylindrical waves $J_h(\rho|\bm b_T|)\,e^{\ii h\varphi}$ of wavenumber $\rho$ in the plane of null rotations, with $\varphi$ the azimuth of $\bm b_T$ and the helicity as their angular momentum.

In field language this residue is the spin integral of the product of the two plane waves, $\int\dd\mu(\eta)\,e^{-\ii\rho\,\eta\cdot V_L}\,e^{+\ii\rho\,\eta\cdot V_R}=J_0(\rho r)$. Writing $a=\rho(V_R-V_L)$ and using Lorentz invariance and analyticity in $a$, we obtain the integral of every plane wave,
\begin{equation}
 \int\dd\mu(\eta)\,e^{\ii\eta\cdot a}=J_0\!\left(\sqrt{-a^2}\right)=1+\frac{a^2}{4}+\cdots,
 \label{eq:planewave}
\end{equation}
which is the generating function of refs.~\cite{Schuster:2014hca,Schuster:2023xqa}. Its Taylor series gives the integral of any polynomial in $\eta$. These are the tensor contractions, for example $\int\dd\mu(\eta)\,\eta^\mu\eta^\nu=-g^{\mu\nu}/2$. For $\Psi=\varphi+\sqrt{2}\,\eta^\mu A_\mu$ at $\rho=0$, the action \eqref{eq:action} becomes
\begin{equation}
 S_0\big[\varphi+\sqrt{2}\,\eta\cdot A\big]\Big|_{\rho=0}
 =\int\dd^4x\,\left[\tfrac12\partial_\mu\varphi\,\partial^\mu\varphi
 -\tfrac12\partial_\mu A_\nu\,\partial^\mu A^\nu
 +\tfrac12(\partial_\mu A^\mu)^2\right],
\end{equation}
the sum of a massless Klein--Gordon action and a Maxwell action, up to integration by parts.

The loop calculations below involve functions that are not entire in $\eta$, for which a power series is not enough. For these we use a representation of the same measure as an ordinary integral over Minkowski $\eta$. Replace the measure in \eqref{eq:planewave} by a double pole with the Feynman prescription. For spacelike $a$,
\begin{equation}
 F_u(a)=\int\dd^4\eta\,\frac{e^{\ii\eta\cdot a}}{(\eta^2+u+\ii0)^2}
 =-\pi^3\left[J_0\!\left(\sqrt{-ua^2}\right)+\ii\,Y_0\!\left(\sqrt{-ua^2}\right)\right].
 \label{eq:feynman-hankel}
\end{equation}
At $u=1$ and $a=\rho\,(V_R-V_L)$ this is the Green's function of the operator in \eqref{eq:casimir-cut}, $(W^2+\rho^2)F\propto\delta^2(\bm b_T)$. Like a Feynman propagator, it contains the single-particle cut, here $J_0$, together with a part that is singular at coincident sources, here $Y_0$. The two terms have different analytic properties in $u$: $J_0(\sqrt{-ua^2})$ is
entire in $u$, while $Y_0(\sqrt{-ua^2})$ has a logarithmic branch point at $u=0$. This motivates considering a discontinuity in $u$. Let $\mathrm{Disc}_u F\equiv F(u)-F(e^{2\pi\ii}u)$ denote the change in a function of $u$ when $u$ is carried once counterclockwise around the origin. Only the logarithmic term in $Y_0(\sqrt{-ua^2})$,
$\frac{2}{\pi}J_0(\sqrt{-ua^2})\log\sqrt{-ua^2}$, changes, and
\begin{equation}
 -\frac{1}{2\pi^3}\,\mathrm{Disc}_u\,F_u(a)=J_0(\sqrt{-ua^2}) \,.
 \label{eq:disc-J0}
\end{equation}

The discontinuity in $u$ of the integral~\eqref{eq:feynman-hankel} is therefore the physically correct measure, and we take it as the definition of the integral of any spin function $f(\eta)$, with a single or a double pole:
\begin{align}
 \int[\dd^4\eta]\,\delta(\eta^2+u)\,f(\eta)&\equiv\frac{1}{2\pi^3}\,\mathrm{Disc}_u\!\int\dd^4\eta\,\frac{f(\eta)}{\eta^2+u+\ii0}, \label{eq:MinkDelta}\\
 \int[\dd^4\eta]\,\delta'(\eta^2+u)\,f(\eta)&\equiv-\frac{1}{2\pi^3}\,\mathrm{Disc}_u\!\int\dd^4\eta\,\frac{f(\eta)}{(\eta^2+u+\ii0)^2}. \label{eq:MinkDeltaPrime}
\end{align}
We use the $\delta$-function and pole notations interchangeably.\footnote{For the continuous-spin representation and its wave equations see refs.~\cite{Wigner:1939cj,Bargmann:1948ck,Wigner:1947}. For a first-quantized description see ref.~\cite{Edgren:2005gq}, and for a BRST treatment of Wigner's equations see ref.~\cite{Bengtsson:2013vra}. In forthcoming work~\cite{SchusterToro:firstquant} we derive the action \eqref{eq:action}, including the $\delta(\eta^2+1)$ and $\delta'(\eta^2+1)$ integrations, directly from BRST quantization. This derivation may offer a useful alternative physical interpretation of the spin integrals.} This is the familiar relation between a $\delta$-function and the discontinuity of a pole, with the discontinuity taken in the invariant $u$, after the integral over $\eta$.

The direct-integration definitions in the earlier literature compute exactly this discontinuity. For entire $f$, the discontinuity receives contributions only from the poles at $\eta^2+u=0$, and is supported on the Euclidean sphere $\eta_E^2=u$ (Appendix~\ref{app:free}), which gives the formula of refs.~\cite{Schuster:2014hca,Schuster:2023xqa},
\begin{equation}
 \int[\dd^4\eta]\,\delta'(\eta^2+1)\,f(\eta)
 =-\frac{1}{\pi^2}\int\dd^4\eta_E\,\delta'(\eta_E^2-1)\,f\big(\ii\eta_E^0,\bm\eta_E\big).
 \label{eq:euclid-measure}
\end{equation}
The spin integral therefore has compact support and is finite on polynomials. 
Integrating $\delta$ and $\delta'$ over real Minkowski $\eta$-space
would instead give the ordinary integral over the hyperboloid, which diverges even for a constant integrand. Bekaert, Mourad and Najafizadeh~\cite[Sec.~7.1, Eq.~(7.21), and Sec.~8]{BMN:2017exchange} found that this prescription appeared to propagate a continuum of CSPs and speculated that a suitable prescription in Minkowski space might recover the exchange of a single CSP. Taking the discontinuity after integrating over $\eta$, as we do here, accomplishes precisely this.  The discontinuity measure obeys delta-function and integration-by-parts identities for fields analytic in $\eta$, justifying the use of the $\delta$ and $\delta'$ notation in variational calculations, such as the one used in Section~\ref{ssec:wavefunctions}.  

The definition as a discontinuity matters for functions with branch points in $\eta$, which the direct-integration definitions do not cover. The one-loop self-energy is such a function: it depends on $\eta$ through the square root $D$ defined in Section~\ref{ssec:Minkowski_loop}. For such a function the poles that the discontinuity picks out can be carried across a branch cut, and their residues are then taken on the continuation of the function. The compact formula \eqref{eq:euclid-measure} with the principal root omits this contribution. Its inclusion is critical for the loop calculations carried out in this paper, as Appendix~\ref{app:loop-first} shows explicitly.

In the following sections we study the CSP self-energy $\Pi(k;\eta_L,\eta_R)$. It contains pure-gauge terms that vanish in contractions with conserved sources, so its physical content is in its overlaps with the plane waves \eqref{eq:planewave-source},
\begin{equation}
 \Pi_{LR}(s;V_L,V_R)=\int\dd\mu(\eta_L)\,\dd\mu(\eta_R)\;
 e^{-\ii\rho\,\eta_L\cdot V_L}\,\Pi(k;\eta_L,\eta_R)\,
 e^{+\ii\rho\,\eta_R\cdot V_R},\qquad s=k^2,
 \label{eq:overlap}
\end{equation}
with $k\cdot V_L=k\cdot V_R=1$. Derivatives with respect to $V_L$ and $V_R$ along the polarization vectors, evaluated at $V_L=V_R=q$, give the matrix elements between the helicity wave-functions \eqref{eq:helicitywave}. To ensure that these derivatives exist, we require the overlap to be analytic in $V_L$ and $V_R$ near the common reference. This is a second requirement on the spin integrals, now applied to a loop, and it is where the direct Minkowski integration described above will become important. Section~\ref{sec:overlaps} and Appendix~\ref{app:pair} describe how.

\subsection{Coupling a heavy particle to the CSP}\label{ssec:matter-coupling}
In the calculations below the matter is heavy and the CSP is light. As in Feynman's early treatment of quantum electrodynamics \cite{Feynman:1950ir}, it is natural to describe the heavy particle by its worldline $z^\mu(\tau)$ and the light degree of freedom by a field \cite{Strassler:1992zr,Schubert:2001worldline,Edwards:2019eby}, as developed for CSPs in refs.~\cite{Schuster:2023xqa,Schuster:2023jgc}.
The worldline action is that of a free relativistic particle plus the coupling to $\Psi$ through a current. Ref.~\cite{Schuster:2023xqa} classified such currents. None are strictly localized to the worldline. This non-local behavior is dictated by gauge invariance at nonzero $\rho$, through the condition $\delta(\eta^2+1)\Delta J=0$ of Section~\ref{ssec:wavefunctions}, and we regard the currents as effective descriptions of the coupling. The temporal current that we use below nevertheless admits a causal structure in the classical theory~\cite{Schuster:2023xqa}. Large classes of currents behave identically in couplings to radiation: the radiation emitted by an accelerated particle and the force on a particle in a radiation background depend only on $\rho$ and the lowest-rank conserved tensor component of $J$.
A particularly simple current that reduces to an ordinary scalar charge as $\rho\to0$ is the temporal current of ref.~\cite{Schuster:2023xqa},
\begin{equation}
 J(\eta,k)=g\int\dd\tau\,e^{\ii k\cdot z(\tau)}\,
 \exp\!\left[-\ii\rho\,\frac{\eta\cdot p(\tau)}{k\cdot p(\tau)}\right],
 \label{eq:temporal_current}
\end{equation}
where $p^\mu$ is the momentum of the particle. The integrand is the vertex with which a CSP of momentum $k$ attaches to the worldline; the two vertices of a loop are related by reversing $k$. The vertex is the plane wave~\eqref{eq:planewave-source} with $V=p/(k\cdot p)$. For null $k$, the particle therefore emits and absorbs a CSP of helicity zero in the helicity frame defined by its momentum $p$. The null rotation relating this frame to that of an external state defined by $q$ can be read off from
\begin{equation}
 \frac{p}{k\cdot p}=q+\frac{p_T}{k\cdot p}+\frac{q\cdot p}{k\cdot p}\,k,\qquad
 \bm b_T=\frac{\bm p_T}{k\cdot p},
 \label{eq:matter-null-rotation}
\end{equation}
where $p_T$ is the part of $p$ transverse to $k$ and $q$. The component along $k$ does not affect the helicity frame. By eq.~\eqref{eq:helicity-spread}, the particle couples mainly to helicity zero relative to $q$ when $\rho\,|\bm p_T|\ll |k\cdot p|$. This is the familiar correspondence with a scalar at high energies and fixed relative boosts. In the opposite limit, $|k\cdot p|\ll\rho\,|\bm p_T|$, the coupling is spread over many helicities.
At $\rho=0$ the phase is one, recovering the usual scalar worldline current in momentum space.

Two properties motivate its use here. Scalar-like currents agree in their interactions with on-shell CSP radiation~\cite{Schuster:2023xqa}, so we expect them to behave similarly near $k^2=0$, and the temporal current has a simple causal structure. Our analysis of radiative corrections near the light cone should therefore be informative for more general currents.

The temporal current as written has two limitations. First, for matter momenta \(p\) and \(p'=p+k\), the denominator of the vertex phase is proportional to \(k\cdot(p+p')=p'^2-p^2\). It therefore vanishes whenever \(p'^2=p^2\), in particular when both equal-mass legs are on shell. The problem is avoided at the two-particle threshold \(k^2=4m^2\) by other currents of ref.~\cite{Schuster:2023xqa}, such as the inhomogeneous current, or by unequal masses at the vertex, as in the on-shell analysis of ref.~\cite{Bellazzini:2024onshell}.\footnote{For a different approach to equal-mass couplings, see the distributional cubic vertices constructed by Metsaev~\cite[Sec.~6.5]{Metsaev:2025qkr}.} We keep the temporal current and restrict to \(k^2<4m^2\), which contains the light cone. Second, because the current is non-local, the Feynman rules do not by themselves say how a loop integral should pass the surface \(k\cdot\ell=0\), where the vertex is singular. We have no first-principles derivation of this contour. Section~\ref{ssec:Minkowski_loop} infers it from the requirement that the overlaps~\eqref{eq:overlap} converge and are analytic in $V_{L,R}$.

\section{The CSP Self-Energy at One Loop}\label{sec:matter}
Integrating out matter at one loop yields an effective action for the CSP. Its quadratic term,
\begin{equation}
 \mathcal{W}_2=\frac12\!\int\frac{\dd^4k}{(2\pi)^4}
 \int\dd\mu(\eta_L)\dd\mu(\eta_R)\,
 \Psi(k,\eta_L)\Pi(k;\eta_L,\eta_R)\Psi(-k,\eta_R),
 \label{eq:effective}
\end{equation}
defines the CSP self-energy $\Pi(k;\eta_L,\eta_R)$. The arguments $\eta_L$ and $\eta_R$ carry the spin structure of the self-energy and its off-shell extension, as the vector indices do in the photon self-energy $\Pi_{\mu\nu}(k)$. The full one-loop-corrected propagator involves a sum over strings of $\Pi$'s contracted with propagators, which we do not consider here. The overlaps \eqref{eq:overlap} of a single $\Pi$ with two conserved sources already show how radiative corrections behave. The calculation of this section explains the structure of eq.~\eqref{eq:intro-schematic}: the self-energy is the ordinary scalar bubble multiplied by a spin factor that is independent of the heavy mass, plus a remainder that falls as $1/m^2$. Section~\ref{ssec:pi_setup} summarizes the Minkowski path-integral derivation of $\Pi$ for a scalar-like CSP with the temporal current and reduces it to a loop integral. Section~\ref{ssec:euclidean_loop} first evaluates the loop in Euclidean signature, where it converges, and isolates the ultraviolet logarithm. Section~\ref{ssec:Minkowski_loop} returns to Minkowski signature and defines the loop by Wick rotation, which leaves two branches for the phase multiplying that logarithm. Section~\ref{ssec:minkowski-phase-average} separates the integral over the scale of the loop momentum, which carries the UV-sensitive dependence on the heavy matter mass, from the integral over its direction, which carries the spin dependence. Section~\ref{sec:overlaps} then takes the overlaps with external wave-functions to obtain the helicity matrix elements on both sides of the light cone. 

\subsection{From the worldline to a loop integral}\label{ssec:pi_setup}
\begin{figure}[tb]
\centering
\begin{tikzpicture}[>=Stealth,thick,scale=.9]
 \draw[dashed,->] (-3.05,0)--(-1.21,0) node[midway,above=3pt] {$k,\eta_L$};
 \draw[dashed,->] (3.05,0)--(1.21,0) node[midway,above=3pt] {$-k,\eta_R$};
 \draw[postaction={decorate},decoration={markings,mark=at position .53 with {\arrow{>}}}]
 (-1.21,0) arc[start angle=180,end angle=0,x radius=1.21,y radius=.69];
 \draw[postaction={decorate},decoration={markings,mark=at position .53 with {\arrow{>}}}]
 (1.21,0) arc[start angle=0,end angle=-180,x radius=1.21,y radius=.69];
 \fill (-1.21,0) circle(2pt); \fill (1.21,0) circle(2pt);
 \node at (0,1.01) {$\ell+k/2$}; \node at (0,-1.01) {$\ell-k/2$};
\end{tikzpicture}
\caption{The real-scalar loop with two temporal vertices. The external field momenta point into the diagram. The arrows on the solid lines specify the momentum routing. Their average $\ell$ enters both vertex phases in eq.~\eqref{eq:loop}.}
\label{fig:scalarbubble}
\end{figure}
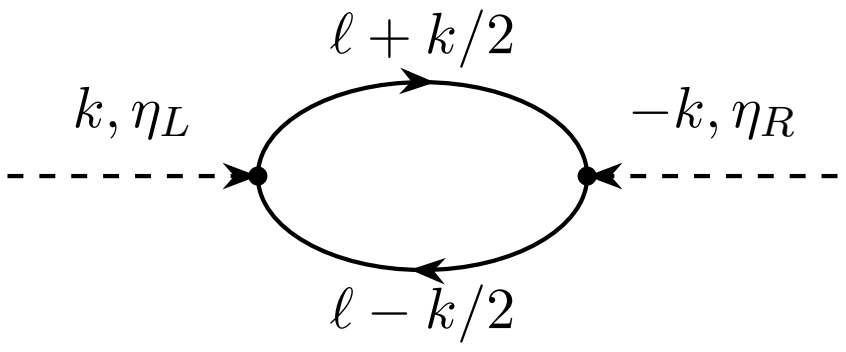

We take one real scalar of mass $m$ and normalize $g$ so that its interaction at $\rho=0$ is $-g\Psi\phi^2/2$. The factor $1/2$ in the real-scalar functional determinant gives the symmetry factor of the loop. The one-loop CSP self-energy can be calculated by inserting two CSP-matter coupling vertices in the one-loop matter path integral: 
\begin{align}
 \Pi(k;\eta_L,\eta_R)
 &=\frac{\ii g^2}{2}\int_{\mathcal P}
 \frac{\mathcal D\mathcal E\,\mathcal Dp\,\mathcal Dz}
 {{\mathcal V}_{\rm repar}}
\exp\!\left\{\ii\int \dd\tau\left[
 p\cdot\dot z+\frac{\mathcal E}{2}(p^2-m^2+\ii\epsilon)
 \right]\right\}\nonumber\\
 &\quad\quad \times  \left(\int \dd\tau_L\, \frac{\mathcal E(\tau_L)}{2} \mathcal V^{-k,\eta_L}(\tau_L)\right)
 \left( \int \dd\tau_R\, \frac{\mathcal E(\tau_R)}{2} \mathcal V^{k,\eta_R}(\tau_R) \right),
 \label{eqn: CSP self energy set up main text}
\end{align}
where $z^\mu(\tau)$ and $p^\mu(\tau)$ are periodic worldline coordinates, ${\cal E}(\tau)$ is the worldline einbein, and the vertex operator
\begin{align}
\mathcal V^{k,\eta}(\tau) = e^{\ii k\cdot z(\tau)} \exp\!\left[-\ii\rho\frac{\eta\cdot p(\tau)}{k\cdot p(\tau)}\right]\label{eq:TemporalVertex}
\end{align}
is the integrand of the temporal current \eqref{eq:temporal_current}. 
We evaluate this path integral in Appendix~\ref{app:worldline}, generalizing the approach of ref.~\cite{Schuster:2023jgc} to the phase-space path integral and to loops. 
As the final result is more familiar-looking than the derivation,  we summarize our approach only briefly here. 
Using the auxiliary integral representation of the vertex operators in eqs.~\eqref{eq_aux int}--\eqref{eqn: dmu definition}, we bring the gauge-fixed path integral into a standard Gaussian form that can be evaluated by Green's function methods as in ref.~\cite{Schubert:2001worldline}. What remain are ordinary integrals over the total proper time $T$ of the worldline, the relative proper time $\Delta\tau=(\tau_L-\tau_R)\bmod 1$ between the two insertions in units of $T$, and the auxiliary parameters introduced to make the phase of the vertex operators linear in the worldline momentum. Introducing the loop momentum \(\ell\) and denoting the difference between the two auxiliary spin coordinates by \(\Delta\eta=\eta_L-\eta_R\), we obtain
\begin{equation}
 \begin{aligned}
 \Pi(k;\eta_L,\eta_R)
 &=\frac{\ii g^2}{2}\int_0^1\dd(\Delta\tau)\int_0^\infty T\dd T
 \int\!\frac{\dd^4\ell}{(2\pi)^4}\,
 e^{\ii\rho\Delta\eta\cdot\ell/(k\cdot\ell)}\\
 &\quad\times e^{\ii T[\Delta\tau(\ell+k/2)^2+(1-\Delta\tau)(\ell-k/2)^2-m^2+\ii \epsilon]},
 \end{aligned}
 \label{eq:loop-proper-time}
 \end{equation}
 or, after integrating over the worldline proper time $T$ (a Schwinger parameter) and relative proper time $\Delta\tau$ (a Feynman parameter),
 \begin{equation}
 \Pi(k;\eta_L,\eta_R)=-\frac{\ii g^2}{2}\int\frac{\dd^4\ell}{(2\pi)^4}\,
\frac{e^{\ii\rho\,\Delta\eta\cdot\ell/(k\cdot\ell)}}{P_+ P_-},
 \qquad P_\pm=(\ell\pm k/2)^2-m^2+\ii\epsilon.
 \label{eq:loop}
\end{equation}
This is what one obtains by inserting the temporal vertex at each end of the loop in Figure~\ref{fig:scalarbubble}, with $p$ the average $\ell$ of the two matter momenta. Each vertex is then the plane wave \eqref{eq:planewave-source} with $V=v_\ell=\ell/(k\cdot\ell)$.
At $\rho=0$ the phase is one and we recover the scalar bubble integral independent of $\eta$.  Using a Pauli--Villars regulator at mass $M_{\rm PV}$ this yields the usual log-divergent scalar self-energy at $k^2=s$,
\begin{equation}
 \Piscalar(s)=\frac{g^2}{32\pi^2}\int_0^1\dd(\Delta\tau)\,
 \log\frac{M_{\rm PV}^2-s\Delta\tau(1-\Delta\tau)-\ii0}{m^2-s\Delta\tau(1-\Delta\tau)-\ii0}.
 \label{eq:scalarBubble}
\end{equation}

\subsection{The Euclidean loop integral}\label{ssec:euclidean_loop}
As a first step in evaluating the loop integral \eqref{eq:loop}, we analyze the analogous loop integral with real Euclidean vectors, where  Minkowski products $a\cdot b$ are replaced by a Euclidean product with flipped sign $-a_E\cdot b_E$.  At this stage, this is simply a replacement rule; we defer a discussion of when and how it can be achieved by a bounded Wick rotation to Section~\ref{ssec:Minkowski_loop}.
The Euclidean integral retains the same UV divergence as the ordinary scalar bubble.  In fact, the UV divergence factorizes: at $|\ell_E| \gg m, |k_E|$, the  denominator approaches $|\ell_E|^4$ independent of orientation, while the CSP phase is independent of the scale of $\ell_E$ and depends \emph{only} on its orientation.  Therefore, up to ${\cal O}(\max(|k_E|^2,m^2)/|\ell_E|^2)$ corrections, whose integrals are UV-finite, the integral factorizes into a Pauli--Villars-regulated radial log-divergence times an angular average. Schematically,
\begin{equation}
 \Pi_E(k_E;\eta_{L,E},\eta_{R,E})
 =\frac{g^2}{32\pi^2}\log\frac{M_{\rm PV}^2}{m^2}
   \exp\!\left[\frac{\rho}{k_E^2}
       \left(\ii\,\Delta\eta_E\cdot k_E-\sqrt{D_E^2}\right)\right]
   +\text{(UV-insensitive)} ,
 \label{eq:euclidean-schematic}
\end{equation}
where \(D_E^2=\Delta\eta_E^2 k_E^2-(\Delta\eta_E\cdot k_E)^2\) is nonnegative. 
Appendix~\ref{app:euclidean-loop} evaluates the full Euclidean integral.  Eq.~\eqref{eq:app-euclidean-radial} expresses the result as the ordinary scalar bubble \eqref{eq:scalarBubble} multiplied by the angular average appearing in eq.~\eqref{eq:euclidean-schematic}, plus a UV-insensitive remainder that falls as \(1/m^2\) at large \(m\).

Under continuation, \(D_E^2\) becomes \(k^2\Delta\eta^2-(\Delta\eta\cdot k)^2\), which can take either sign and is negative near null $k$ with \(\Delta\eta\cdot k\ne0\). The direction of continuation selects the root.

\subsection{Wick rotation and the two branches of the self-energy}\label{ssec:Minkowski_loop}

We now return to the Minkowski loop~\eqref{eq:loop}. The Feynman prescription fixes how the contour passes the matter poles. The temporal vertex has an essential singularity at $k\cdot\ell=0$, where the reference vector of the matter, $v_\ell=\ell/(k\cdot\ell)$, is infinite. Although the phase has unit modulus for real $\ell$, the value of the integral depends on how the contour passes this surface. We define the loop by Wick rotation from the Euclidean contour of Section~\ref{ssec:euclidean_loop}, on which the Pauli--Villars-subtracted integral converges.

Unlike in an ordinary scalar loop, we cannot freely choose the time axis of the Wick rotation. For a generic axis the rotated phase grows exponentially where $\bm k\cdot\bm\ell$ is small and $\Delta\bm\eta\cdot\bm\ell$ is large. The growth is avoided when the time axis lies in the plane of $k$ and $\Delta\eta$ with both $k^0$ and $\bm k$ nonzero, or when it is orthogonal to both vectors. Appendix~\ref{app:wick-families} derives these restrictions and shows how different, equally valid Wick rotations can select opposite signs of the square root. These roots give the two branches of the Minkowski self-energy.

All valid Wick rotations bring the Minkowski loop to the Euclidean form of Section~\ref{ssec:euclidean_loop}. We continue eq.~\eqref{eq:app-euclidean-radial} back with \(k_E^2\to-s\), \(\Delta\eta_E\cdot k_E\to-\Delta\eta\cdot k\), and \(\sqrt{D_E^2}\to-\ii D_\sigma\). For real \(s=k^2<4m^2\) we can write the result as an integral over a real variable \(w\),
\begin{align}
 \Pi_\sigma(k;\eta_L,\eta_R)
 &=\Piscalar(s)\,\Phi_\sigma(s,0)\notag\\
 &\quad+\frac{g^2}{32\pi^2}\int_0^{w_m}\frac{\dd w}{w}\,
 \frac{f_m(w)-f_{M_{\rm PV}}(w)}{B}\,
 \big[\Phi_\sigma(s,w)-\Phi_\sigma(s,0)\big],
 \label{eq:uncontracted}
\end{align}
where
\[
 B=\sqrt{1+sw},\qquad w_m=\frac{1}{4m^2-s},\qquad
 f_m(w)=\sqrt{1-w/w_m}\quad(0\le w\le w_m).
\]
We set \(f_m(w)=0\) above \(w_m\) and define \(f_{M_{\rm PV}}\) by replacing \(m\) with \(M_{\rm PV}\). Leaving \(\Delta\eta\) implicit in the arguments of the phase, we write
\begin{equation}
 \Phi_\sigma(s,w)=\exp\!\left[\frac{\ii\rho}{s}\left(\Delta\eta\cdot k-BD_\sigma\right)\right],\qquad
 D_\sigma^2=(\Delta\eta\cdot k)^2-s\,\Delta\eta^2.
 \label{eq:Phi}
\end{equation}

The factor \(\Phi_\sigma(s,0)\) is the continuation of the angular average in eq.~\eqref{eq:euclidean-schematic}. We refer to it as the coefficient of the UV logarithm, with the overall factor \(g^2/(32\pi^2)\) understood. To see why the remaining integral is UV-insensitive, observe that
\[
 \Phi_\sigma(s,w)=\Phi_\sigma(s,0)
 \exp\!\left[-\frac{\ii\rho wD_\sigma}{1+B}\right].
\]
The phase difference in eq.~\eqref{eq:uncontracted} is therefore \(O(w)\), canceling the \(1/w\) in the measure. At large \(m\) the integration interval shrinks as \(1/m^2\), and the remainder falls accordingly. Its Pauli--Villars subtraction thus vanishes as \(M_{\rm PV}\to\infty\).

At nonzero null $k$ with $\Delta\eta\cdot k\ne0$, all valid rotations select $D=\Delta\eta\cdot k$. At fixed $\Delta\eta$, the root that tends to this value gives $\Pi_+$ smoothly through the forward light cone and $\Pi_-$ smoothly through the backward light cone. The opposite root gives a rapidly oscillating factor $e^{2\ii\rho\,\Delta\eta\cdot k/s}$ as $s\to0$. Both branches satisfy the Ward identities on both legs,
\begin{equation}
 \Delta_{-k}^{(\eta_L)}\Pi_\sigma(k;\eta_L,\eta_R)=\Delta_k^{(\eta_R)}\Pi_\sigma(k;\eta_L,\eta_R)=0.
 \label{eq:self-energy-ward}
\end{equation}

The two branches are boundary values of a single function, and this is the form we use in the spin integrals. For $s=k^2\ne0$, we denote the component of any four-vector $a$ transverse to $k$ by
\[
 a_\perp=a-\frac{a\cdot k}{s}\,k.
\]
Let $\xi$ be future timelike or future null with $k\cdot\xi\ne0$, and displace $\Delta\eta\to\Delta\eta+\ii\sigma\lambda\xi$ with $\lambda>0$. Using the principal square root, we write
\begin{equation}
 X_\lambda=\Delta\eta_\perp+\ii\sigma\lambda\xi_\perp,\qquad D_{\sigma,\lambda}=\ii\sqrt{sX_\lambda^2},\qquad D_\sigma=\lim_{\lambda\to0^+}D_{\sigma,\lambda}.
 \label{eq:displaced-root}
\end{equation}
At $\lambda>0$ the root is analytic at every real $\Delta\eta$, and its limit is independent of $\xi$. The two branches agree for spacelike $\Delta\eta_\perp$ and have opposite real roots for timelike $\Delta\eta_\perp$ (Appendix~\ref{app:wick-families}). We write $\Phi_{\sigma,\lambda}(s,w)$ for the phase in eq.~\eqref{eq:Phi} with the same displacement in both terms of the exponent. For a given set of sources $V_L$ and $V_R$, the correct branch to use is singled out by requiring that the overlaps~\eqref{eq:overlap} exist and are analytic in $V_L$ and $V_R$, as the helicity matrix elements require (Sections~\ref{ssec:newEtaIntegral} and~\ref{ssec:overlap-setup}).

A finite $\lambda$ damps the region $k\cdot\ell\to0$, where $v_\ell$ is large (Sections~\ref{ssec:minkowski-phase-average} and~\ref{ssec:overlap-setup}), and moves the branch points of $D_{\sigma,\lambda}$ away from the real $\eta^0$ axis (Appendices~\ref{app:loop-first} and~\ref{app:tensor-tadpole}). We keep $\lambda>0$ until we have evaluated the spin integrals and imposed momentum conservation. Unlike the $\epsilon\to0$ limit in dimensional regularization, the limit $\lambda\to0^+$ is then finite for all $\rho$ and defines the integral on the chosen branch. Taking $\rho\to0$ first gives a $\lambda$-independent result consistent with the usual scalar or tensor calculation. We use $\xi=q$ null in Section~\ref{sec:overlaps}, where $\lambda$ has units of momentum, and $\xi$ unit timelike in Section~\ref{sec:tadpoles}, where it is dimensionless.

\subsection{Separating the scale and direction of the loop momentum}
\label{ssec:minkowski-phase-average}
For spacelike \(k\) we can give a simple interpretation of the two branches of \(\Phi_\sigma\) by separating the integrals over the scale and direction of the loop momentum \(\ell\). We use \(k\cdot\ell\) for the scale of the loop momentum and \(v_\ell=\ell/(k\cdot\ell)\), with \(k\cdot v_\ell=1\), for its direction. Since the product of the two vertex phases in eq.~\eqref{eq:loop} is unchanged by a rescaling of \(\ell\), all of the spin dependence resides in the integral over \(v_\ell\).

The matter couples at each vertex to the plane wave with reference vector \(v_\ell\), giving the phase \(e^{\ii\rho\,\Delta\eta\cdot v_\ell}\) in the loop. At null \(k\), \(\bm v_{\ell T}\) is precisely the parameter of the null rotation relating the helicity frames of the virtual matter and the external state, as in eq.~\eqref{eq:matter-null-rotation}.

We can now identify the variable \(w\) in eq.~\eqref{eq:uncontracted} directly in the loop integral. We combine the propagators with a Feynman parameter \(x=2\Delta\tau-1\in[-1,1]\). For \(s=k^2<0\), the resulting denominator is the square of
\begin{equation}
 \ell^2+x\,k\cdot\ell-m^2+\frac{s}{4}+\ii\epsilon
 =(k\cdot\ell)^2(v_\ell^2+w)+\ii\epsilon,\qquad
 w=\frac{x}{k\cdot\ell}-\frac{m^2-s/4}{(k\cdot\ell)^2}.
 \label{eq:minkowski-phase-scale}
\end{equation}
Changing variables from \(x\) to \(w\) allows us to integrate over \(k\cdot\ell\) at fixed \(v_\ell\) and \(w\). The weight for \(w<0\) is independent of the mass and drops out of the Pauli--Villars subtraction. As shown in Appendix~\ref{app:covariant-matter-directions}, this gives
\begin{equation}
 \Pi_\sigma=\frac{g^2}{32\pi^2}\int_0^{w_m}\frac{\dd w}{w}\,
 \underbrace{\frac{f_m(w)-f_{M_{\rm PV}}(w)}{B}}_{\text{matter contribution}}\,
 \underbrace{\vphantom{\frac{f_m(w)}{B}}\Phi_\sigma(s,w)}_{\text{spin factor}}.
 \label{eq:minkowski-phase-weight}
\end{equation}

The combined propagators give a double pole at \(v_\ell^2=-w\). On this surface \(k\cdot v_\ell=1\) implies that \(v_{\ell\perp}=v_\ell-k/s\) is timelike, with squared norm \(B^2/(-s)\). The surface has two sheets \(\mathcal H_\sigma\), with \(v_{\ell\perp}\) future directed for \(\sigma=+1\) and past directed for \(\sigma=-1\). The same sign \(\sigma\) labels the branch \(\Pi_\sigma\) and the displacement \(\Delta\eta\to\Delta\eta+\ii\sigma\lambda\xi\) of eq.~\eqref{eq:displaced-root}. The displacement gives a factor \(e^{-\sigma\rho\lambda\,\xi\cdot v_\ell}\) that damps the integral at large \(v_\ell\) on \(\mathcal H_\sigma\). We close the contour on this side and write the double pole as \(-\partial_w\) of a simple pole, obtaining
\begin{equation}
 \Phi_{\sigma,\lambda}(s,w)=\frac{2B}{\pi}\,\partial_w
 \int_{\mathcal H_\sigma}\dd^4v_\ell\,\delta(k\cdot v_\ell-1)\,\delta(v_\ell^2+w)\,
 e^{\ii\rho(\Delta\eta+\ii\sigma\lambda\xi)\cdot v_\ell}.
 \label{eq:minkowski-phase-shell}
\end{equation}
The derivative acts only on \(\delta(v_\ell^2+w)\). At fixed \(\Delta\eta\), \(\Phi_\sigma(s,w)=\lim_{\lambda\to0^+}\Phi_{\sigma,\lambda}(s,w)\). In Section~\ref{ssec:overlap-setup} we use \(\xi=q\) and take the spin overlaps at fixed \(v_\ell\), keeping \(\lambda>0\) until after the integrations.

We can now see where the ultraviolet logarithm comes from. At finite \(M_{\rm PV}\), the difference \(f_m-f_{M_{\rm PV}}\) vanishes linearly at \(w=0\). As \(M_{\rm PV}\) increases, the interval
\mbox{\(w_{M_{\rm PV}}\ll w\ll w_m\)} opens up. There \(f_{M_{\rm PV}}=0\), \(f_m/B\simeq1\), and the integral has weight \(\dd w/w\). At finite \(\lambda\) the logarithm therefore multiplies \(\Phi_{\sigma,\lambda}(s,0)\), obtained by setting \(w=0\) in eq.~\eqref{eq:minkowski-phase-shell} after taking the derivative.

Setting the spin factor to one in eq.~\eqref{eq:minkowski-phase-weight} gives the ordinary scalar bubble~\eqref{eq:scalarBubble}. Adding and subtracting \(\Phi_\sigma(s,0)\) therefore gives eq.~\eqref{eq:uncontracted}.

\section{Matrix Elements of \texorpdfstring{\(\Pi\)}{Pi} and the Light-Cone Limit}
\label{sec:overlaps}
At fixed spin coordinates the matter loop of Section~\ref{sec:matter} contains the usual scalar ultraviolet logarithm, multiplied by a function of \(\Delta\eta\) and \(k\). To determine its effect on CSP exchange we take the overlap with conserved sources. As motivated in Section~\ref{sec:review}, we use the plane waves~\eqref{eq:planewave-source}, for which the overlap~\eqref{eq:overlap} is
\[
 \Pi_{LR}(s;V_L,V_R)=
 \int\dd\mu(\eta_L)\,\dd\mu(\eta_R)\,
 e^{-\ii\rho\,\eta_L\cdot V_L}\,\Pi_\sigma(k;\eta_L,\eta_R)\,e^{+\ii\rho\,\eta_R\cdot V_R},
 \qquad k\cdot V_L=k\cdot V_R=1 .
\]
The source pair selects the branch \(\sigma\) as described below, so we suppress \(\sigma\) on \(\Pi_{LR}\). For a common null reference \(q\), with \(q^2=0\) and \(k\cdot q=1\), we define
\[
 \Pi_{00}(s)\equiv\Pi_{LR}(s;q,q).
\]
This gives the helicity-zero matrix element at \(s=0\) and defines its continuation to nonzero \(s\) with the same conditions on \(q\).

Derivatives of these overlaps with respect to the two sources $V_{L,R}$ generate the helicity matrix elements, and more generally the overlap with any strong-harmonic spin wave-function. A single insertion of the loop between free propagators contributes \(-\Pi_{LR}(s)/s^2\), with the overall factor \(\ii\) removed. If \(\Pi_{LR}\) has a nonzero limit as \(s\to0\), this is a double pole, the first sign of a perturbative mass shift. A term linear in \(s\) changes the residue of the massless pole. For consistency, that change must be the same for every helicity.

The helicity matrix elements vanish at $s=0$ and have a common slope. Section~\ref{ssec:null-derivation} shows why they vanish, by a short calculation at exactly null momentum. Section~\ref{ssec:overlap-setup} recovers \(\Pi_{00}(0)=0\) from the light-cone limit. Appendix~\ref{app:spin-setup} performs the spin integrals first, and Appendix~\ref{app:loop-first} performs the matter loop first. Section~\ref{sec:hel} treats unequal sources and uses them to obtain general helicity matrix elements. Section~\ref{sec:spin-scale} uses their common slope to test whether the spin scale is renormalized and comments on implications for the spectral representation.

\subsection{Why the mass correction vanishes}\label{ssec:null-derivation}
Before evaluating the overlaps of the loop defined in Section~\ref{sec:matter}, we give a short derivation of their value at \(k^2=0\) that shows where the result comes from. Take \(k\) null and nonzero, and choose a null reference \(q\) with \(k\cdot q=1\) to define the external helicities. Write \(\ell=(q\cdot\ell)\,k+(k\cdot\ell)\,q+\ell_T\).

The two virtual matter particles carry momenta \(\ell+k/2\) and \(\ell-k/2\). Although neither need have a rest frame, they define the same helicity frame whenever \(k\cdot\ell\ne0\), since their momenta differ by a multiple of \(k\). This is also the helicity frame of their average momentum \(\ell\), which enters the temporal vertex. In this frame, the CSP couples to helicity zero at both vertices.

\begin{figure}[!htb]
\centering
\includegraphics[width=\linewidth]{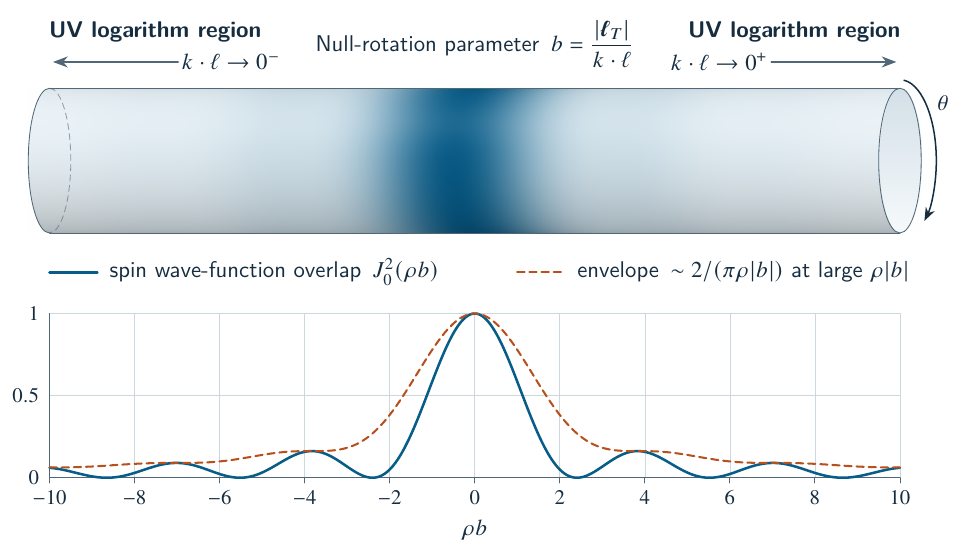}
\caption{The spin angle \(\theta\) runs around the cylinder and the null-rotation parameter \(b\) runs along it. At fixed nonzero \(\bm\ell_T\), the two ends correspond to \(k\cdot\ell\to0^\pm\). The scalar bubble samples these ends at every proper time, including the short times that give rise to the UV logarithm. The blue curve shows the product of the two spin overlaps for an external helicity-zero state. The shading follows the dashed envelope. The wave-function suppression in the UV region is reminiscent of how small Yukawa couplings arise in split fermion models~\cite{ArkaniHamed:1999dc} and in Randall--Sundrum models with bulk fermions~\cite{Randall:1999ee,Grossman:1999ra,Gherghetta:2000qt}.}
\label{fig:spin-cylinder}
\end{figure}

How large is the null rotation relating this helicity frame to that of the external state? From Section~\ref{ssec:matter-coupling},
\begin{equation}
 v_\ell=\frac{\ell}{k\cdot\ell}=q+b_T+\frac{q\cdot\ell}{k\cdot\ell}\,k,
 \qquad \bm b_T=\frac{\bm\ell_T}{k\cdot\ell}.
 \label{eq:loop-null-rotation}
\end{equation}
The possible helicity frames of the virtual matter are parametrized by the two components of \(\bm b_T\). Fixing a nonzero \(\bm\ell_T\) and varying \(k\cdot\ell\) traces out a line in this plane. The coordinate \(b=|\bm\ell_T|/(k\cdot\ell)\) runs along the cylinder in Figure~\ref{fig:spin-cylinder}.

At each \(b\) we draw the circle on which the spin wave-function lives (Appendix~\ref{app:free}). The angle \(\theta\) around this circle measures the direction of \(\bm\eta_T\) relative to the fixed \(\bm\ell_T\). A rotation about the direction of propagation shifts \(\theta\), and helicity \(h\) corresponds to the Fourier mode \(e^{\ii h\theta}\). A null rotation by \(b\) multiplies the wave-function by \(e^{\ii\rho b\cos\theta}\). For a diagonal helicity matrix element the two vertices therefore multiply the ordinary scalar bubble integrand by the spin overlap
\[
 \left|\int_0^{2\pi}\frac{\dd\theta}{2\pi}\,e^{-\ii h\theta}e^{\ii\rho b\cos\theta}\right|^2
 =J_h^2(\rho b).
\]
As \(|b|\) increases at fixed nonzero \(\rho\), the unit norm of the state is shared among more and more helicities. For each fixed \(h\), \(J_h^2(\rho b)\) tends to zero.

Which part of the cylinder does the loop sample? In the proper-time representation of eq.~\eqref{eq:loop-proper-time}, \(T\) is the total proper time of the matter worldline and \(\Delta\tau\) the relative proper time between the two vertices in units of \(T\). At \(k^2=0\) the matter exponent is
\(\ii T[2(q\cdot\ell)(k\cdot\ell)-|\bm\ell_T|^2+(2\Delta\tau-1)\,k\cdot\ell-m^2]\).
Varying \(q\cdot\ell\) adds a multiple of \(k\) to the loop momentum. This leaves the helicity frame of the virtual matter unchanged, and hence also the spin overlap \(J_h^2(\rho b)\). We can therefore perform the integral over \(q\cdot\ell\) exactly as in the ordinary scalar bubble,
\begin{equation}
 \int\frac{\dd(q\cdot\ell)}{2\pi}\,e^{2\ii T(q\cdot\ell)(k\cdot\ell)}
 =\frac{\delta(k\cdot\ell)}{2T}.
 \label{eq:longitudinal-delta}
\end{equation}
The two matter virtualities differ by \(2k\cdot\ell\), so the integral selects equal virtualities.\footnote{The localization of the ordinary scalar loop integral at \(k\cdot\ell=0\) is familiar from the treatment of zero modes in light-front perturbation theory~\cite{Yan:1973lightfront,Heinzl:2007lightfront}.} For nonzero \(\bm\ell_T\), this is precisely where the virtual matter ceases to have a helicity frame, as no linear combination of \(k\) and \(\ell\) is timelike. Approaching this configuration from either sign of \(k\cdot\ell\) requires an arbitrarily large null rotation relative to any fixed external helicity frame, taking us to the two ends of the cylinder.

In fact, any bounded range of null rotations gives zero contribution to the ordinary scalar bubble. Restricting \(|\bm b_T|<R\) confines the transverse integral to a disk of area \(\pi R^2(k\cdot\ell)^2\), which vanishes on the support of the delta function. This holds at every proper time, including the short proper times that give rise to the UV logarithm. At both ends the spin overlap is one for an ordinary scalar and vanishes for any nonzero \(\rho\).

To check that the region near \(\bm\ell_T=0\) leaves no residual contribution, we perform the transverse Gaussian integral before taking \(k\cdot\ell\to0\). Keeping the two spin directions fixed, the Gaussian gives the ordinary scalar result multiplied by \(e^{\ii U(1-\cos\varphi)}\), where \(\varphi\) is the angle between the two directions and \(U=\rho^2/[2T(k\cdot\ell)^2]\). The integral over the common angle sets \(h=h'\), while the relative angle integral gives
\[
 \int_0^{2\pi}\frac{\dd\varphi}{2\pi}\,e^{-\ii h\varphi+\ii U(1-\cos\varphi)}
 =e^{\ii U}(-\ii)^{|h|}J_{|h|}(U).
\]
Combining this with eq.~\eqref{eq:longitudinal-delta}, we find
\begin{equation}
 \Pi_{hh}(0)=\frac{g^2}{32\pi^2}\int_0^\infty\!\frac{\dd T}{T}
 \left[e^{-\ii Tm^2}-e^{-\ii TM_{\rm PV}^2}\right]\,
 \lim_{k\cdot\ell\to0}\,e^{\ii U}(-\ii)^{|h|}J_{|h|}(U).
 \label{eq:null-proper-time}
\end{equation}
For nonzero \(\rho\) and fixed \(T>0\), the last factor vanishes as \(O(\sqrt{T}\,|k\cdot\ell|/\rho)\). It is therefore continuous and vanishes precisely where the delta function in eq.~\eqref{eq:longitudinal-delta} has support.

The argument above makes the separation in eq.~\eqref{eq:intro-schematic} explicit. The matter loop gives the usual proper-time integral, while the last factor gives the spin overlap. At \(\rho=0\) this factor is one for \(h=0\), and the integral is \(\log(M_{\rm PV}^2/m^2)\). For any nonzero \(\rho\) the spin overlap vanishes at every proper time, so the finite contribution of the heavy threshold is removed along with the logarithm. For \(h=0\) the limits \(\rho\to0\) and \(k\cdot\ell\to0\) do not commute.

This derivation is specific to null $k$, and it relies on taking the spin overlaps before the limit $k\cdot\ell\to0$, where the vertex has an essential singularity (Section~\ref{ssec:Minkowski_loop}). The displacement $\lambda$ introduced there gives a convergent definition of the integral in the region $k\cdot\ell\to0$ and, at nonzero $k^2$, keeps the branch points of the self-energy away from the real $\eta^0$ axis. With this definition we can also compute the self-energy at nonzero $k^2$, which we need for the residue of the massless pole in Section~\ref{sec:spin-scale}. In the next two subsections we evaluate its overlaps at finite $\lambda$ and recover $\Pi_{hh}(0)=0$, with two different orders of integration for helicity zero.

\subsection{The spin overlap and the UV logarithm}\label{ssec:overlap-setup}
\paragraph{General setup.} All the spin dependence of the self-energy in eq.~\eqref{eq:uncontracted} resides in \(\Phi_\sigma(s,w)\). Taking the overlap with the two sources gives
\begin{align}
 \Pi_{LR}(s)
 &=\Piscalar(s)\,G(s,0)\notag\\
 &\quad+\frac{g^2}{32\pi^2}\int_0^{w_m}\frac{\dd w}{w}\,
 \frac{f_m(w)-f_{M_{\rm PV}}(w)}{B}\,
 \big[G(s,w)-G(s,0)\big].
 \label{eq:projected}
\end{align}
We first evaluate the regulated spin overlap
\begin{equation}
 G_\lambda(s,w)=\int\dd\mu(\eta_L)\,\dd\mu(\eta_R)\;
 e^{-\ii\rho\,\eta_L\cdot V_L}\,\Phi_{\sigma,\lambda}(s,w)\,e^{+\ii\rho\,\eta_R\cdot V_R}.
 \label{eq:G-overlap}
\end{equation}
We suppress the dependence on $V_L$ and $V_R$. To obtain $G(s,w)$ we take $\lambda\to0^+$ after the spin integrals. For unequal sources we keep the two spin radii distinct until after this limit (Appendix~\ref{app:spin-unequal}). The coefficient of the ultraviolet logarithm is \(G(s,0)\), the spin overlap of \(\Phi_\sigma(s,0)\).
The $d\mu(\eta)$ integrals are defined by \eqref{eq:MinkDeltaPrime} and the sources determine the branch: we focus on sources whose $k$-transverse projections \(V_{i\perp}=V_i-k/s\) are future timelike, so that the \(\Pi_+\) integral is well-defined, while the \(\Pi_-\) integral grows without bound as $\lambda\to0$. For past timelike projections the two branches exchange roles (Appendix~\ref{app:spin-setup}), giving the same result in terms of invariants.

\paragraph{Helicity zero at null momentum.}
We now compute \(G(0,0)\), the coefficient of the scalar bubble in \(\Pi_{00}(0)\).

The result is most simply understood by moving the $\eta$ integrals of \eqref{eq:G-overlap} \emph{inside} the integral representation \eqref{eq:minkowski-phase-shell}. As shown in Appendix~\ref{app:spin-setup}, the integrals converge absolutely for sufficiently large $\lambda$, and the result can then be analytically continued to smaller positive $\lambda$. The $\eta$-integrals are of the same kind that arise at tree level, and yield Bessel functions:
\begin{equation}
G_\lambda(s,w) = \frac{2B}{\pi}\,\partial_w\!
 \int_{\mathcal H_+}\!\dd^4v_\ell\,\delta(k\cdot v_\ell-1)\,\delta(v_\ell^2+w)\,e^{-\rho\lambda q\cdot v_\ell}\,J_0^2\!\left(\rho\sqrt{-(v_\ell-q)^2}\right).
\end{equation}
Appendix~\ref{app:spin-setup} justifies and analyzes this expression in general; we focus here on $s=0$. 

Specializing to null $k$, we can write $v_\ell=\alpha q+xk+v_{\ell T}$ with $v_{\ell T}$ transverse to $k$ and $q$ and $\dd^4v_\ell =\dd\alpha\,\dd x\,\dd^2\bm v_{\ell T}$.
Thus $\bm v_{\ell T}=\bm\ell_T/(k\cdot\ell)$ parametrizes the null rotation $\bm b_T$ of Section~\ref{ssec:null-derivation}.
The $\delta$-functions localize $\alpha=1$ and $x=\frac{1}{2}(|\bm v_{\ell T}|^2-w)$.
Taking $w\to 0$ after evaluating the $w$ derivative leaves 
\begin{equation}
 G_\lambda(0,0)=\int\frac{\rho\lambda\,\dd^2\bm v_{\ell T}}{2\pi}\,
 e^{-\rho\lambda |\bm v_{\ell T}|^2/2}\,J_0^2\bigl(\rho|\bm v_{\ell T}|\bigr).
 \label{eq:direct-null-gaussian}
\end{equation}
Each factor of $J_0$ is the overlap of the helicity-zero states defined in the external and virtual matter helicity frames. The integral averages the product of these overlaps over the relative null rotations sampled by the loop.

With the $J_0^2$ weight set to one, the Gaussian in eq.~\eqref{eq:direct-null-gaussian} integrates to one for any positive $\rho\lambda$. The damping regulator alone therefore leaves the scalar-bubble coefficient unchanged. As $\lambda\to0$ at fixed nonzero $\rho$, the Gaussian samples $|\bm v_{\ell T}|\sim 1/\sqrt{\rho\lambda}$, corresponding to the arbitrarily large null rotations encountered in Section~\ref{ssec:null-derivation}. The $J_0^2$ factor suppresses the integrand at $|\bm v_{\ell T}|\gtrsim 1/\rho$, so the average vanishes in this limit.

The integral in \eqref{eq:direct-null-gaussian} evaluates to $e^{-\rho/\lambda} I_0(\rho/\lambda)$, which falls at small $\lambda$ as $\sqrt{\lambda/\rho}$ and gives exactly zero when the regulator is removed. This is the spin factor of eq.~\eqref{eq:null-proper-time} at $h=0$ with $\lambda$ in place of $2\ii T(k\cdot\ell)^2/\rho$, so removing $\lambda$ plays the role of the limit $k\cdot\ell\to0$ there. The scalar-bubble coefficient in \(\Pi_{00}(s)\) also vanishes at spacelike \(s\ne0\) by eq.~\eqref{eq:spin-first-null-regulated}. For nonzero \(w\), Appendix~\ref{app:spin-setup} gives
\[
 G(s,w;q,q)=-\frac{sw}{2}+O(s^2w).
\]
The factor of \(w\) cancels the \(1/w\) in eq.~\eqref{eq:projected}, leaving a contribution to \(\Pi_{00}(s)\) of order \((g^2/32\pi^2)\,s/m^2\).

For a common null source we can also evaluate $G_\lambda(s,w)$ by taking the discontinuity in $u$ directly in the spin integrals of eq.~\eqref{eq:G-overlap}, using the integrated form of $\Phi_{+,\lambda}(s,w)$. This avoids the integral over large $|\bm v_{\ell T}|$. The phase is bounded for real $\eta$, but the square root in its exponent introduces branch cuts in $\Delta\eta^0$. For spacelike $k$ in the frame of Appendix~\ref{app:loop-first}, the cuts lie $\lambda/\sqrt{-k^2}$ below the real $\Delta\eta^0$ axis for real spatial spin coordinates. The contribution along the cut as $u$ winds around the origin restores agreement with eq.~\eqref{eq:spin-first-null}.

\subsection{Helicity matrix elements from independent sources}\label{sec:hel}
The null-$k$ argument of Section~\ref{ssec:null-derivation} indicates that the mass correction vanishes for every helicity. To obtain this result from a controlled limit and study its slope at nonzero $k^2$, we must evaluate helicity matrix elements of $\Pi$.  These can be expressed as derivatives of the overlap with respect to source directions $V_L$ and $V_R$ near a common null $q$.  To compute them, we begin by constructing the overlap of Section~\ref{ssec:newEtaIntegral} for independent sources $V_L$ and $V_R$ with future timelike $V_{L\perp}$ and $V_{R\perp}$.

One technical step beyond the common-null calculation in Appendix~\ref{app:loop-first} is needed to obtain this result. The two spin measures are given different radii while $\lambda$ is removed, and the radii are set to one afterwards. If we set both radii to one first, the overlap can develop a cusp as the sources coincide, obstructing the derivatives needed to obtain the helicity matrix elements. Appendix~\ref{app:spin-unequal} explains the step and contains the derivation. For null sources, which are all that the helicity matrix elements need, the result does not depend on how the radii are ordered.
Writing $r^2=-(V_L-V_R)^2|_{s=0}$ in the $s\to0$ limit, the leading overlap for null $V_L$ and $V_R$ is
\begin{equation}
 \Pi_{LR}(s)=-s\,J_0(\rho r)\,\frac{g^2}{384\pi^2m^2}+O(s^2).
 \label{eq:leading}
\end{equation}
The slope is \(\Pi'_{LR}(0)=J_0(\rho r)\Pi'_{00}(0)\), with \(\Pi'_{00}(0)\) given by either calculation in Appendix~\ref{app:diagonal}, eqs.~\eqref{eq:spin-first-null-full} and~\eqref{eq:Pi00}.

To generate the other helicities, set $\varepsilon_h=\varepsilon_+$ for $h>0$ and $\varepsilon_h=\varepsilon_-$ for $h<0$. Then
$q+\alpha\varepsilon_h$ is null and obeys $k\cdot(q+\alpha\varepsilon_h)=1$. Equation~\eqref{eq:helicitywave} gives
\begin{equation}
 \Pi_{hh'}(s)=
 \left.\frac{\partial_\alpha^{|h|}\partial_\beta^{|h'|}}
 {(-\ii\rho)^{|h|}(\ii\rho)^{|h'|}}\,
 \Pi_{LR}(s;q+\alpha\varepsilon_h,q+\beta\varepsilon_{h'}^*)
 \right|_{\alpha=\beta=0}.
 \label{eq:helgen}
\end{equation}
Invariance under rotations preserving both $k$ and $q$ implies that $\Pi_{hh'}$ is diagonal. For every helicity the coefficient of the scalar bubble vanishes; at small $s$, Appendix~\ref{app:spin-helicity} finds
\begin{equation}
 \Pi_{hh'}(s)=\delta_{hh'}\,\frac{g^2}{32\pi^2}
 \left\{-\frac{s}{12m^2}
 +s^2\left[-\frac{7+3|h|}{480m^4}
           +\frac{\rho^2}{6720(|h|+1)m^6}\right]+O_h(s^3)\right\}.
 \label{eq:secondorder}
\end{equation}
Every helicity has zero mass correction and the same slope, $\Pi'_{hh}(0)=-g^2/(384\pi^2m^2)$. Helicity dependence first appears at order $s^2$. Between two free propagators that term is regular, while the common slope changes the strength of the massless pole. 

For sources that are not null, the slope acquires an additional term proportional to $\Piscalar(0)\,(V_L^2+V_R^2)$ (Appendix~\ref{app:spin-helicity}). At $s=0$ a shift of $V$ by a multiple of $k$ is a gauge transformation (Section~\ref{ssec:wavefunctions}) that changes $V^2$, so this term depends on how the sources are continued away from the light cone. It is absent for the null sources that generate the helicity matrix elements.

\subsection{The spin scale and the residue of the massless pole}\label{sec:spin-scale}
Two consequences follow from the expansion of \(\Pi\) about \(s=0\). The spin scale is not corrected at one loop, and the change in the residue of the pole can be compared with the spectral representation of the propagator.

\paragraph{The spin scale at one loop.}
As we saw in Section~\ref{ssec:newEtaIntegral}, \(\rho\) is measured by the dependence of the residue on the null rotation relating the helicity frames of two sources. For two null-oriented sources with \(k\cdot V_i=1\) at a nonzero null momentum, the tree-level residue is \(\mathcal R_{\rm tree}(r)=J_0(\rho r)\), with \(r^2=-(V_L-V_R)^2\). A single insertion of the self-energy contributes \(-\Pi_{LR}(s)/s^2\) to the propagator, shifting the residue by \(-\lim_{s\to0}\Pi_{LR}(s)/s\). Equation~\eqref{eq:leading} then gives
\begin{equation}
 \mathcal R(r)=Z\,\mathcal R_{\rm tree}(r)+O(g^4),\qquad
 Z=1+\frac{g^2}{384\pi^2m^2}.
 \label{eq:tree-spin-residue}
\end{equation}
The loop changes the normalization of the residue while preserving its dependence on \(r=|\bm b_T|\). Since \(W^2\) acts as \(\nabla_{\bm b_T}^2\) on the residue, eq.~\eqref{eq:casimir-cut} gives \((W^2+\rho^2)\mathcal R=0\) through order \(g^2\). A shift in \(\rho\) would instead have added a term \(-\delta\rho\,r\,J_1(\rho r)\). The spin scale therefore receives no correction from the heavy matter at one loop, for any nonzero \(\rho\). In terms of the helicity matrix elements, this is the statement that the slopes \(\Pi'_{hh}(0)\) in eq.~\eqref{eq:secondorder} are the same for every helicity.

\paragraph{The spectral representation.}
The common slope fixes the normalization \(Z\) of the massless pole. In the notation of eq.~\eqref{eq:intro-csp},
\begin{equation}
 Z=1-\Pi'_{hh}(0)=1-\frac{g^2}{32\pi^2m^2}\,n_J,
 \qquad n_J=-\frac{1}{12}\quad\text{for the temporal current}.
 \label{eq:pole-normalization}
\end{equation}
The value of \(n_J\), unlike the vanishing of \(\Pi_{hh}(0)\), depends on how the current is extended away from the light cone. Scalar-like currents agree only in their coupling to on-shell CSP radiation (Section~\ref{ssec:matter-coupling}), and a change in the current at order \(k^2\) changes the slope.

To test the consistency of our result with a positive spectrum of intermediate states, suppose that the propagator between two conserved sources of helicity \(h\) admits the usual K\"all\'en--Lehmann representation~\cite{Kallen:1952zz,Lehmann:1954xi}
\begin{equation}
 D_h(s)=\frac{Z}{s+\ii\epsilon}+\int_{4m^2}^{\infty}\dd t\,\frac{\varrho_h(t)}{s-t+\ii\epsilon}+P_h(s),
 \qquad \varrho_h(t)\ge0,
 \label{eq:spectral}
\end{equation}
with a massless pole of residue \(Z\), a continuum that begins at the threshold for producing matter, and possible contact terms \(P_h(s)\), polynomial in \(s\), in the time-ordered propagator. Since our currents are nonlocal and the helicity projections depend on momentum, whether this representation holds for the projected propagator is itself a question about the interacting theory.

For the temporal current \(Z\) is larger than one, whereas an ordinary heavy particle gives \(Z<1\). For a canonically normalized field in an ordinary local theory, the equal-time commutation relation implies the sum rule \(Z+\int\dd t\,\varrho_h(t)=1\)~\cite{Lehmann:1954xi,WeinbergQFT}. Positivity of the continuum then implies \(Z\le1\). Without this normalization condition, spectral positivity alone requires only \(Z\ge0\). For our nonlocal effective currents, we do not know whether the sum rule holds. We therefore do not regard \(Z>1\) as an inconsistency by itself. Whether it persists is a question about the continuum, which the temporal current cannot describe, because its vertex is singular for on-shell matter of equal mass (Section~\ref{ssec:matter-coupling}).

The next term in the expansion about \(s=0\) tests positivity without assuming the sum rule. A single insertion of the self-energy gives \(D_h(s)=1/s-\Pi_{hh}(s)/s^2\) to order \(g^2\), and the constant left after subtracting the pole is \(-\Pi''_{hh}(0)/2\). Comparing with eq.~\eqref{eq:spectral} gives, provided the integral converges,
\begin{equation}
 \frac12\,\Pi''_{hh}(0)+P_h(0)=\int_{4m^2}^{\infty}\frac{\dd t}{t}\,\varrho_h(t)\ \ge\ 0 .
 \label{eq:dispersion}
\end{equation}
If the bubble is the entire self-energy and \(P_h(0)=0\), its coefficient of \(s^2\) must be nonnegative. For the temporal current, eq.~\eqref{eq:secondorder} gives
\begin{equation}
 \frac12\,\Pi''_{hh}(0)\Big|_{\rm bubble}=
 \frac{g^2}{32\pi^2m^4}\left[-\frac{7+3|h|}{480}
 +\frac{\rho^2}{6720\,(|h|+1)\,m^2}\right],
 \label{eq:temporal-curvature}
\end{equation}
which is negative for \(\rho\ll m\), for every helicity. The bubble with the temporal current therefore does not satisfy this condition by itself.

Both conditions concern the behavior of the self-energy near \(s=0\): its slope, through \(Z\), and its curvature. Both depend on how the current is extended away from the light cone, and on the continuum. Neither involves \(\Pi_{hh}(0)\). The spectral form in fact presupposes a pole at \(s=0\), which is what the vanishing of \(\Pi_{hh}(0)\) provides, and that result, the removal of the UV sensitivity, is fixed by the current at \(k^2=0\). We therefore do not see the spectral conditions as an obstacle to it. They are instead a guide to identifying valid deformations of the current relative to the temporal form away from $k^2=0$, along with potential contact terms or an additional contribution to \(\Pi_{hh}\) from an interaction quadratic in the CSP field (a seagull). 
For the spatial and inhomogeneous currents of ref.~\cite{Schuster:2023xqa}, the contribution to the spectral density from a pair of on-shell matter particles is finite and positive. The full discontinuity can also receive contributions from singularities of the off-shell current, depending on the loop prescription. More work is needed to constrain the current, and any accompanying seagull terms, so that the full spectral decomposition is self-consistent far from the light cone near the \(4m^2\) threshold. This is work in progress, and we comment on it further in Section~\ref{sec:discussion}.

\section{CSP Tadpoles at One Loop}\label{sec:tadpoles}
A loop of heavy matter can also generate a term linear in a light field, as in Figure~\ref{fig:scalartadpole}. The simplest example is the scalar tadpole. In GR linearized about flat space, the vacuum energy of the heavy particle similarly sources the trace of the metric perturbation. Given the absence of a mass correction in Section~\ref{sec:overlaps}, it is natural to ask whether these tadpoles also vanish at nonzero \(\rho\).

The kinematic argument of Section~\ref{ssec:null-derivation} is particularly simple here. In the scalar bubble, the UV logarithm comes from the region \(k\cdot\ell\to0\). For the tadpole, momentum conservation requires the entire four-momentum \(k\) to vanish. We call \(k\to0\) the homogeneous limit, to distinguish it from the light-cone limit \(k^2\to0\) at nonzero \(k\) studied in Section~\ref{sec:overlaps}. In the homogeneous limit, \(k\cdot\ell\to0\) for \emph{every} fixed loop momentum \(\ell\). At any nonzero \(\rho\), the spin wave-function \(e^{-\ii\rho\,\eta\cdot\ell/(k\cdot\ell)}\) sourced by the scalar-like current then oscillates arbitrarily rapidly in \(\eta\). This suggests that its overlap with a fixed spin wave-function should vanish.

At nonzero \(\rho\), gauge invariance allows just one linear combination of the scalar and tensor tadpoles (Section~\ref{ssec:tad-source}). Does a loop of heavy matter generate it? We show how to extract its coefficient in Section~\ref{ssec:tad-limit} and find that it vanishes for both the scalar-like and graviton-like couplings (Sections~\ref{ssec:tad-scalar} and~\ref{ssec:tad-tensor}).

\subsection{Gauge-invariant operators linear in the CSP field}\label{ssec:tad-source}
At zero momentum, the gauge transformation~\eqref{eq:gauge} reduces to
\[
 \delta\Psi=-\frac{\rho}{2}(\eta^2+1)\epsilon+(\eta^2+1)^2\chi.
\]
Consider first \(\rho=0\). A Lorentz-invariant source depends on \(\eta\) only through \(\eta^2\). Since \((\eta^2+1)\delta'(\eta^2+1)=-\delta(\eta^2+1)\) and \((\eta^2+1)^2\delta'(\eta^2+1)=0\), only the first two terms in the expansion of a regular source about \(\eta^2=-1\) contribute.

To identify the two independent operators, take the scalar and rank-two components
\[
 \Psi(\eta,x)=\varphi(x)+\left(2\eta^\mu\eta^\nu-(\eta^2+1)g^{\mu\nu}\right)h_{\mu\nu}(x).
\]
Here \(h_{\mu\nu}\) is canonically normalized and the metric is \(g_{\mu\nu}+\kappa h_{\mu\nu}\), with \(\kappa=\sqrt{32\pi G_N}\). The spin integrals~\eqref{eq:MinkDelta} and~\eqref{eq:MinkDeltaPrime}, in the notation of Appendix~\ref{app:free}, give
\begin{align}
 S'_1[\Psi]&=\int[\dd^4\eta]\,\delta'(\eta^2+1)\,\Psi(\eta,x)=\varphi,
 \label{eq:tad-component-prime}\\
 S_1[\Psi]&=\int[\dd^4\eta]\,\delta(\eta^2+1)\,\Psi(\eta,x)=\varphi-\frac12 h^\mu{}_\mu.
 \label{eq:tad-component}
\end{align}
Thus the most general term linear in \(\Psi\) at \(\rho=0\) is
\begin{equation}
 {\cal W}_1=\int\dd^4x\,\big(C S_1[\Psi]+C'S'_1[\Psi]\big)
 =\int\dd^4x\,\left((C+C')\varphi-\frac{C}{2}h^\mu{}_\mu\right).
 \label{eq:linearEffAction}
\end{equation}
The scalar tadpole \(T_S\varphi\) corresponds to \(C=0,\ C'=T_S\). The vacuum-energy source \(T_{\rm GR}h^\mu{}_\mu\) corresponds to \(C'=-C=2T_{\rm GR}\). For a loop of a real scalar of mass \(m\), the \(\overline{\mathrm{MS}}\)-subtracted results in dimensional regularization are
\begin{equation}
 T_S=\frac{gm^2}{32\pi^2}\left(1-\log\frac{m^2}{\mu^2}\right),\qquad
 T_{\rm GR}=-\frac{\kappa m^4}{128\pi^2}\left(\log\frac{m^2}{\mu^2}-\frac32\right).
 \label{eq:rhozero_tadpole_functions}
\end{equation}
The first is the standard scalar one-point integral~\cite[eqs.~(4.21)--(4.22)]{Denner:1993tadpole}. The second follows from the one-loop vacuum energy~\cite[eq.~(5.9)]{Sola:2013vacuum} and its coupling to the metric volume element~\cite[eqs.~(2.3)--(2.4)]{Padilla:2015CCreview}. For a direct calculation of the gravitational tadpole see also ref.~\cite[Eq.~(III.35)]{Burns:2015graviton}. In addition to these matter-loop contributions at renormalization scale \(\mu\), the scalar source and vacuum energy at \(\rho=0\) contain independent renormalized local couplings.

At nonzero \(\rho\), we have \(\delta S_1[\Psi]=0\) and \(\delta S'_1[\Psi]=\tfrac{\rho}{2}S_1[\epsilon]\), so gauge invariance requires \(C'=0\). Both familiar tadpoles involve the forbidden operator \(S'_1[\Psi]\). Either coupling could, however, generate \(C(\varphi-\tfrac12 h^\mu{}_\mu)\) with a coefficient sensitive to the heavy mass. We compute \(C\) and independently check that \(C'=0\).

\subsection{The tadpole and its homogeneous limit}\label{ssec:tad-limit}
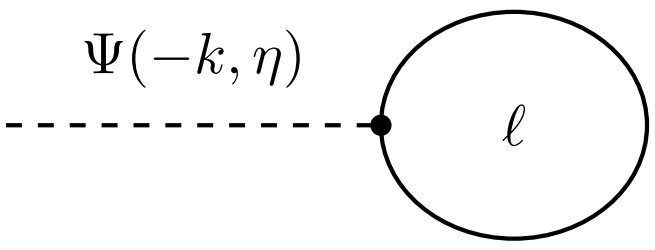
\begin{figure}[!hb]
\centering
\begin{tikzpicture}[thick]
 \draw[dashed] (-2.48,0)--(0,0) node[midway,above=3pt] {\(\Psi(-k,\eta)\)};
 \draw (.88,0) ellipse [x radius=.88,y radius=.75];
 \fill (0,0) circle(2pt);
 \node at (.88,0) {\(\ell\)};
\end{tikzpicture}
\caption{A scalar of momentum \(\ell\) in the tadpole loop for either CSP coupling.}
\label{fig:scalartadpole}
\end{figure}

The contribution of Figure~\ref{fig:scalartadpole} to the effective action is
\begin{equation}
 \int\dd^4k\,\delta^{(4)}(k)\int\dd\mu(\eta)\,\Psi(-k,\eta)\,T(\eta,k).
 \label{eq:tadpoleLoopGeneralCSP}
\end{equation}
The phase in the matter vertex is singular at precisely the momentum selected by the \(\delta\)-function.

As in Section~\ref{ssec:Minkowski_loop}, we impose momentum conservation before removing the displacement \(\lambda\) in the spin integral. The displacement acts only on the spin coordinates, so translation invariance requires momentum conservation even at finite \(\lambda\). For the self-energy this leaves one external momentum arbitrary. For the tadpole it fixes the only external momentum to zero.

To implement this constraint in eq.~\eqref{eq:tadpoleLoopGeneralCSP}, we replace \(\delta^{(4)}(k)\) by a smooth momentum packet of width \(k_\delta\), \(f_{k_\delta}(k)=k_\delta^{-4}f(k/k_\delta)\), with \(f\) compactly supported and of unit integral. The homogeneous limit then corresponds to taking \(k_\delta\to0\) at fixed \(\lambda>0\). Only then do we take \(\lambda\to0^+\). As we will see in eq.~\eqref{eq:tadpolemoment}, the two limits do not commute at nonzero \(\rho\): taken in the opposite order, the spin integrals diverge as \(1/\lambda\).

On the background \(\Psi=\eta^2+1\), eqs.~\eqref{eq:tadpoleLoopGeneralCSP} and~\eqref{eq:linearEffAction} give \(-S_1[T]\) and \(-C'\), respectively. On \(\Psi=1\) they give \(S'_1[T]\) and \(C+C'\). Solving for the two coefficients gives
\begin{equation}
 \lim_{\lambda\to0^+}\lim_{k_\delta\to0}
 \int\dd^4k\,f_{k_\delta}(k)
 \begin{pmatrix}S_1[T]\\ S'_1[T]-S_1[T]\end{pmatrix}_{\!\lambda,k}
 =\begin{pmatrix}C'\\ C\end{pmatrix}.
 \label{eq:tadpole-matching}
\end{equation}
At nonzero \(\rho\) the first background is pure gauge, so the first row tests the Ward identity \(C'=0\). The second row gives the coefficient \(C\) of the allowed tadpole.

\subsection{The scalar-like current}\label{ssec:tad-scalar}
A single insertion of the scalar-like vertex in the matter path integral gives (Appendix~\ref{app:worldline})
\begin{equation}
 T(\eta,k)=-\frac g2\,\mu^{4-d}\!\int\!\frac{\dd^d\ell}{(2\pi)^d}\,
 \frac{\ii\,e^{-\ii\rho\,\eta\cdot\ell_{(4)}/(k\cdot\ell_{(4)})}}{\ell^2-m^2+\ii\epsilon}.
 \label{eq:tadpoleloop}
\end{equation}
We use dimensional regularization with \(\overline{\mathrm{MS}}\) subtraction for the matter loop. We write \(\ell_{(4)}\) for the projection of the \(d\)-dimensional loop momentum \(\ell\) onto the four physical dimensions and keep \(k\) and the spin integral four-dimensional. At \(\rho=0\) we recover \(T_S\) of eq.~\eqref{eq:rhozero_tadpole_functions}.

Since the phase is invariant under rescaling \(\ell\), only the angular integral depends on \(\rho\) after Wick rotation. The radial integral still gives \(T_S\). Performing the angular integral and continuing back to Minkowski space as in Sections~\ref{ssec:euclidean_loop} and~\ref{ssec:Minkowski_loop}, we find
\begin{equation}
 T(\eta,k)=T_S\,\Phi_\sigma(s,0)\Big|_{\Delta\eta=-\eta}.
 \label{eq:tadpolekernel}
\end{equation}
The same spin factor multiplies the UV logarithm in eq.~\eqref{eq:uncontracted}. All dependence on the heavy mass resides in \(T_S\). To see whether the \(m^2\) term survives, it suffices to replace \(T\) by \(\Phi_\sigma(s,0)\) in eq.~\eqref{eq:tadpole-matching}. The Ward identity \(\Delta_k T=0\) holds already at the level of the integrand in eq.~\eqref{eq:tadpoleloop}.

For a future unit timelike vector \(\xi\), the displacement of Section~\ref{ssec:Minkowski_loop} gives the tadpole argument
\[
 \eta_\lambda=\eta-\ii\sigma(k)\lambda\xi,\qquad \sigma(k)=\operatorname{sgn}(\xi\cdot k).
\]
The minus sign follows from \(\Delta\eta=-\eta\). At finite \(\lambda\) we thus use \(\Phi_{\sigma,\lambda}(s,0)\) in eq.~\eqref{eq:tadpolekernel}. This prescription selects the regular branch on each light cone. At fixed nonzero spatial momentum the spin integrals are continuous across \(\xi\cdot k=0\).

To compute \(S_1[T]\) and \(S'_1[T]\), we replace \(\delta(\eta^2+1)\) by \(\delta(\eta^2+u)\) in \(S_1[T]\) and use \(S'_u[T]=\partial_u S_u[T]\). We start at timelike \(k\) and take \(\lambda\) large enough that both residues of the spin measure sample the same branch. We then continue through the light cone and to smaller positive \(\lambda\) (Appendix~\ref{app:tensor-tadpole}). Writing \(p_\xi=\sqrt{(\xi\cdot k)^2-k^2}\) for the magnitude of the spatial momentum in the rest frame of \(\xi\), we obtain
\begin{equation}
 \begin{pmatrix} S_1[T]\\ S'_1[T]\end{pmatrix}_{\!\lambda,k}
 =T_S\,e^{-\rho\lambda/(|\xi\cdot k|+p_\xi)}
 \begin{pmatrix}1-\dfrac{\rho}{4\lambda p_\xi}\\[5pt]
                 1-\dfrac{\rho}{2\lambda p_\xi}\end{pmatrix}.
 \label{eq:tadpolemoment}
\end{equation}
At \(\rho=0\) both entries equal \(T_S\), giving \(C=0\) and \(C'=T_S\) as expected.

For fixed \(\rho,\lambda>0\) the exponential vanishes faster than any power of the packet width \(k_\delta\). The singularity at \(p_\xi=0\) is integrable in three spatial dimensions, so the packet average of \(1/p_\xi\) grows only as \(1/k_\delta\) (Appendix~\ref{app:tensor-tadpole}). Thus
\begin{equation}
 \lim_{k_\delta\to0}\int\dd^4k\,f_{k_\delta}(k)\,
 \big(S_1[T],S'_1[T]\big)_{\lambda,k}=(0,0)\qquad(\rho,\lambda>0).
 \label{eq:tadpolesoft}
\end{equation}
Both overlaps vanish for any \(\xi\) before we remove \(\lambda\). By eq.~\eqref{eq:tadpole-matching}, the first gives \(C'=0\) and their difference gives \(C=0\). This holds for any UV regulator that preserves the factorization in eq.~\eqref{eq:tadpolekernel}.

\subsection{The graviton-like current}\label{ssec:tad-tensor}
We now choose a current that couples the rank-two component of \(\Psi\) to the matter stress tensor as \(\rho\to0\). Using the phase and polynomial subtractions of ref.~\cite{KunduST:2026gravity}, we replace the scalar vertex in eq.~\eqref{eq:tadpoleloop} by \(4\kappa j_{\rm tensor}\), with
\begin{equation}
 j_{\rm tensor}=\frac{\ell_{(4)}^2}{4}\,e^{-\ii\rho\,\eta\cdot\ell_{(4)}/(k\cdot\ell_{(4)})}
 -\frac{(k\cdot\ell_{(4)})^2}{\rho^2}
 \left[e^{-\ii\rho\,\eta\cdot\ell_{(4)}/(k\cdot\ell_{(4)})}-1+\ii\rho\frac{\eta\cdot\ell_{(4)}}{k\cdot\ell_{(4)}}\right].
 \label{eq:tadpoletensor}
\end{equation}
The exponential satisfies the Ward identity at arbitrary \(k\). The subtractions give \(\Delta_k j_{\rm tensor}=-\ii(\eta\cdot\ell_{(4)})(k\cdot\ell_{(4)})\), which vanishes for the tadpole by momentum conservation.

The same subtractions ensure a finite \(\rho\to0\) limit. Expanding at fixed \(k\cdot\ell_{(4)}\ne0\) and using the component expansion of Section~\ref{ssec:tad-source}, we find
\[
 \lim_{\rho\to0}j_{\rm tensor}=\frac{\ell_{(4)}^2}{4}+\frac{(\eta\cdot\ell_{(4)})^2}{2},\qquad
 \lim_{\rho\to0}4\kappa S'_1[\Psi j_{\rm tensor}]=\kappa h_{\mu\nu}\ell_{(4)}^\mu\ell_{(4)}^\nu.
\]
The \(\ell_{(4)}^2/4\) term cancels the scalar coupling since \(S'_1[(\eta\cdot\ell_{(4)})^2]=-\ell_{(4)}^2/2\). The remaining coupling is that of linearized GR, giving the trace tadpole in eq.~\eqref{eq:rhozero_tadpole_functions} through the metric volume element.

Under \(\ell\to a\ell\), the phase is unchanged and \(j_{\rm tensor}\to a^2j_{\rm tensor}\). The radial integral thus carries two additional powers of loop momentum, giving the familiar \(m^4\) dependence of the vacuum energy. The polynomial subtractions in eq.~\eqref{eq:tadpoletensor} remain at most linear in \(\eta\) after the displacement. Since \(S_u[1]=u\) and \(S_u[\eta^\mu]=0\), their contribution to \(S_u[T]\) is proportional to \(u\) and therefore cancels in the difference \(S'_1[T]-S_1[T]\) that determines \(C\). From eq.~\eqref{eq:tensor-shell-moments} we obtain
\begin{equation}
 \big(S'_1[T]-S_1[T]\big)_{\lambda,k}
 =-2T_{\rm GR}\,e^{-\rho\lambda/(|\xi\cdot k|+p_\xi)}
 \left(1+\frac{\rho}{3\lambda p_\xi}\right).
 \label{eq:tensor-tadpole-overlaps}
\end{equation}
At \(\rho=0\) this gives \(-2T_{\rm GR}\), as expected. For \(\rho>0\) the same exponential as in eq.~\eqref{eq:tadpolemoment} suppresses the packet integral, giving \(C=0\).

To check the Ward identity we also need \(S_1[T]\). Its only term without exponential suppression, \(4T_{\rm GR}(k^2-\lambda\rho|\xi\cdot k|)/\rho^2\), vanishes uniformly on the shrinking packet. The remaining terms vanish upon integration as in Section~\ref{ssec:tad-scalar}, verifying \(C'=0\).

For both couplings the result is discontinuous at \(\rho=0\). Taking \(\rho\to0\) first recovers the familiar scalar and gravitational tadpoles, with their respective \(m^2\) and \(m^4\) dependence. For arbitrarily small nonzero \(\rho\), these same UV-sensitive contributions are present in the matter loop, but their spin overlaps with a homogeneous field vanish.

\section{Discussion and Future Directions}\label{sec:discussion}

\paragraph{Summary of results.}
We have shown in a simple model that two familiar manifestations of ultraviolet sensitivity disappear when the light particles have continuous spin. At one loop, heavy matter generates neither a mass correction for a scalar-like CSP nor a gravitational source from its vacuum energy. Both results hold for arbitrarily small nonzero \(\rho\). For the scalar-like CSP, the self-energy vanishes at \(k^2=0\) for every pair of helicities. The leading correction is of order \(g^2k^2/m^2\) and changes the residue of the massless pole by the same factor for every helicity. In particular, the dependence of the residue on a relative null rotation of the sources retains its tree-level form \(J_0(\rho r)\). Thus the spin scale itself receives no one-loop correction from heavy matter. For the tadpole, gauge invariance allows a linear source for the combination \(\varphi-\tfrac12 h^\mu{}_\mu\) of the scalar and tensor components of the CSP. Its coefficient could in principle be sensitive to the heavy mass. We find that it vanishes for both the scalar-like and graviton-like couplings. In both calculations, the short-distance contribution of heavy matter is unchanged. Its overlap with the physical spin wave-functions, however, vanishes precisely in the region of loop momentum responsible for the UV sensitivity. For the scalar mass correction, the helicity frames of the virtual matter and the external state are related by an arbitrarily large null rotation (Figure~\ref{fig:spin-cylinder}). For the tadpole, the suppression occurs in the limit of vanishing external momentum. Both calculations recover the usual result when $\rho$ is exactly 0. The degenerate loop kinematics responsible for UV sensitivity explains how an arbitrarily small spin scale can have such a dramatic effect on naturalness while having negligible effects on familiar scattering and radiation processes~\cite{SchusterToro:2013soft,Schuster:2023xqa,Schuster:2023jgc}.

\paragraph{Extending the results.}
How general are these results? Scalar-like currents agree in their coupling to radiation~\cite{Schuster:2023xqa}, suggesting that the absence of a mass correction may extend well beyond the temporal current studied here. It would be interesting to verify that the correction to the residue of the massless pole remains independent of helicity, even as its magnitude varies with the choice of current.

A further question is whether the massless pole survives resummation of the self-energy. Our calculation in Section~\ref{sec:overlaps} concerns a single insertion of \(\Pi\). Already for two insertions, we must integrate over a spin variable shared by both. Encouragingly, our preliminary analysis identifies a branch of this integral on which the matrix elements of \(\Pi^2\) reduce to the squares of the corresponding matrix elements of \(\Pi\) near \(k^2=0\). Since each insertion supplies a factor of \(k^2\), the contribution to the propagator again has a simple pole at \(k^2=0\). It remains for us to understand what selects this branch and whether this factorization persists for an arbitrary number of insertions. Other interesting extensions include higher orders in the matter coupling, loops of CSPs themselves, matter with spin~\cite{Kundu:2025mzm}, and vector-like CSPs. In particular, does continuous spin modify the familiar logarithmic running of coupling constants?

Unitarity and causality may help distinguish among couplings to matter that give identical predictions for CSP radiation. As we saw in Section~\ref{sec:spin-scale}, even the behavior of the self-energy near \(k^2=0\) provides a test of whether CSP exchange admits a spectral representation with a positive density. The spatial and inhomogeneous currents of ref.~\cite{Schuster:2023xqa} are particularly interesting in this regard, since both give a finite, positive contribution from on-shell matter pairs. Whether either yields a consistent spectral representation for the full exchange amplitude remains to be established. Of particular interest is whether a model can simultaneously satisfy the requirements of unitarity and causality while retaining the insensitivity to heavy matter found here. It is conceivable that doing so will require additional degrees of freedom in the matter sector.

A particularly interesting direction is to seek a local gauge theory description of the coupling to matter. Even in such a theory, we expect gauge-invariant operators that create a CSP from the vacuum to be localized at best along semi-infinite spacelike strings~\cite{Yngvason:1970fy,Mund:2004sy,Mund:2005cv,Longo:2015tra}. The same limit \(k\cdot\ell\to0\) that accounts for the vanishing of the scalar mass correction also presents the principal difficulty in defining the loop integral. As we saw in Section~\ref{ssec:Minkowski_loop}, the Feynman prescription specifies how the integration contour passes the matter poles, but leaves open how it passes the essential singularity of the vertex at \(k\cdot\ell=0\). It may be possible to resolve this singularity by integrating in additional auxiliary or physical degrees of freedom, and thereby derive the appropriate prescription from first principles. Such a theory might also require interactions quadratic in the CSP field, analogous to the seagull term of scalar electrodynamics. Since the temporal current satisfies the conservation condition~\eqref{eq:conservation} by itself, the Ward identity leaves these interactions undetermined. The kinematic origin of the suppression found here gives us reason to expect that it will persist in a more complete theory. Understanding how this comes about in the presence of additional interactions and degrees of freedom would be particularly illuminating.

\paragraph{Towards the hierarchy and cosmological constant problems.}
The Higgs boson is massive, while the scalar-like CSP studied here is exactly massless. A first step towards addressing the hierarchy problem is therefore to understand how the protection of the scalar mass is affected by a soft breaking of CSP gauge symmetry. In work to appear, we will show how such a breaking can be realized through a Kaluza--Klein reduction, yielding a tower of massive particles of different spins.\footnote{The converse question of how a continuous-spin representation can arise as a limit of massive higher-spin representations has been studied in refs.~\cite{Khan:2004nj,BekaertMourad:2006limit}.} The central question is whether radiative corrections to the scalar mass are then controlled by the scale of symmetry breaking, even in the presence of arbitrarily heavy particles. Ultimately, one would also like to incorporate the electroweak gauge and Yukawa interactions of the Higgs.

For gravity, the connection to the cosmological constant problem is more direct. The graviton can remain exactly massless, and we already have an example of a theory in which matter responds to gravitational radiation much as it does in general relativity~\cite{KunduST:2026gravity}, yet its vacuum energy does not source the gravitational field at one loop. Consider, for example, the time delay induced in a laser interferometer by a helicity-two gravitational wave of frequency \(\omega\). For the geometry of ref.~\cite{KunduST:2026gravity}, the fractional deviation from general relativity is of order \((\rho_g/\omega)^2\) for \(\omega\gg\rho_g\), where \(\rho_g\) is the graviton spin scale, now constrained by pulsar timing~\cite{Ambasht:2026anp,Han:2026wpv}. Remarkably, this deviation can be made arbitrarily small without reintroducing sensitivity to vacuum energy.

An important theoretical question is whether continuous-spin gravity admits a non-linear completion and, if so, what geometric interpretation it has. Other approaches to the cosmological constant problem modify how vacuum energy gravitates, as in degravitation~\cite{Dvali:2007kt} and vacuum energy sequestering~\cite{Kaloper:2013zca}. For the linear version of CSP-gravity considered here, the suppression occurs already in the generation of the gravitational source by heavy matter, as a consequence of Lorentz invariance. In the linear theory, we would like to understand the physical effects of the homogeneous source allowed by gauge invariance in eq.~\eqref{eq:linearEffAction}. Does a nonzero \(C\) produce the analogue of the curvature induced by a cosmological constant in general relativity? Answering this question requires understanding the gravitational response at very long distances, where we expect the choice of matter coupling to be particularly important. Ultimately, it would be interesting to understand how continuous spin modifies the Friedmann equation, and whether the observed acceleration of the universe~\cite{SupernovaSearchTeam:1998fmf,SupernovaCosmologyProject:1998vns} could itself be a manifestation of the new gravitational physics at distances of order \(\rho_g^{-1}\).

The hierarchy and cosmological constant problems are often taken as clues to new physics at short distances. Our results suggest that it may be equally interesting to look to the far infrared. In the simple model studied here, an arbitrarily small change in the spin scale of the light particles removes both sensitivities to arbitrarily heavy particles at one loop. Remarkably, the symmetry underlying this mechanism is ordinary Lorentz invariance in \(3+1\) dimensions. Could the familiar UV sensitivity of scalar masses and the cosmological constant just be a special pathology of \(\rho=0\)?

\section*{Acknowledgments}
The authors thank Simon Caron-Huot, Lance Dixon, Peter Graham, Michael Peskin, Michael Ruf, and Kevin Zhou for helpful conversations that influenced our thinking at various points during this research. G.S. thanks the entire SLAC Theory Group, especially Shayarneel Kundu and Aidan Reilly, for thoughtful input during the many twists and unexpected turns of this work. P.S. and N.T. thank Maddy Schuster for her patience and good humor during its completion. The authors used Mathematica and later on both OpenAI's GPT and Anthropic's Claude models to assist in calculations, cross-checks, rapid testing of ideas, and refinement of the authors' direct calculations (for example, the Euclidean integration and physical importance of the Minkowski root choice in Section \ref{sec:matter} were done directly by the authors; the constrained-Wick-rotation picture \eqref{eq:modulus} for its contour selection was suggested by GPT, as was the final integral form of the finite corrections in \eqref{eq:uncontracted} after the authors obtained equivalent results from a series expansion). AI was also used to assist in editing LaTeX drafts of this paper. All ideas and core content of this work came from the authors. The authors are supported by the U.S. Department of Energy under contract number DE-AC02-76SF00515.

\appendix
\addtocontents{toc}{\protect\setcounter{tocdepth}{1}}
\section{The free spin integral and the helicity sum}\label{app:free}
The definition of the spin integral determines which polarizations propagate between two conserved sources. We first follow the two poles in \(\eta^0\) to show how the discontinuity in \(u\) reduces the spin integral of Section~\ref{ssec:newEtaIntegral} to an integral over a compact three-sphere. We then use this representation to evaluate the residue of the free propagator and recover the sum over physical helicities.

\paragraph{The two spin measures.}
Let \(z_u=\eta^2+u\) with \(u>0\). We write \(S_u[f]\) and \(S'_u[f]=\partial_uS_u[f]\) for the spin integrals \eqref{eq:MinkDelta} and \eqref{eq:MinkDeltaPrime} with the single and the double pole,
\begin{align}
 S_u[f]&=\frac{1}{2\pi^3}\mathrm{Disc}_u
       \int\frac{\dd^4\eta\,f(\eta)}{z_u+\ii0},&
 S'_u[f]&=-\frac{1}{2\pi^3}\mathrm{Disc}_u
       \int\frac{\dd^4\eta\,f(\eta)}{(z_u+\ii0)^2}.
 \label{eq:wind}
\end{align}
To evaluate the discontinuity for entire \(f\), impose a spatial cutoff \(|\bm\eta|<R\) with \(u<R^2\), start on the real \(\eta^0\) line with the \(+\ii0\) prescription, and carry \(u\) once counterclockwise along \(u e^{\ii\varphi}\), keeping the endpoints of the line fixed and each pole on its original side. After one circuit, \(u\) returns to its original value, but the \(\eta^0\) contour need not. We define \(\mathrm{Disc}_u\) as the integral along the original contour minus the integral along the final contour. The difference can be taken at finite endpoints beyond the poles before either integral is extended to infinity. This also defines it for polynomial insertions.

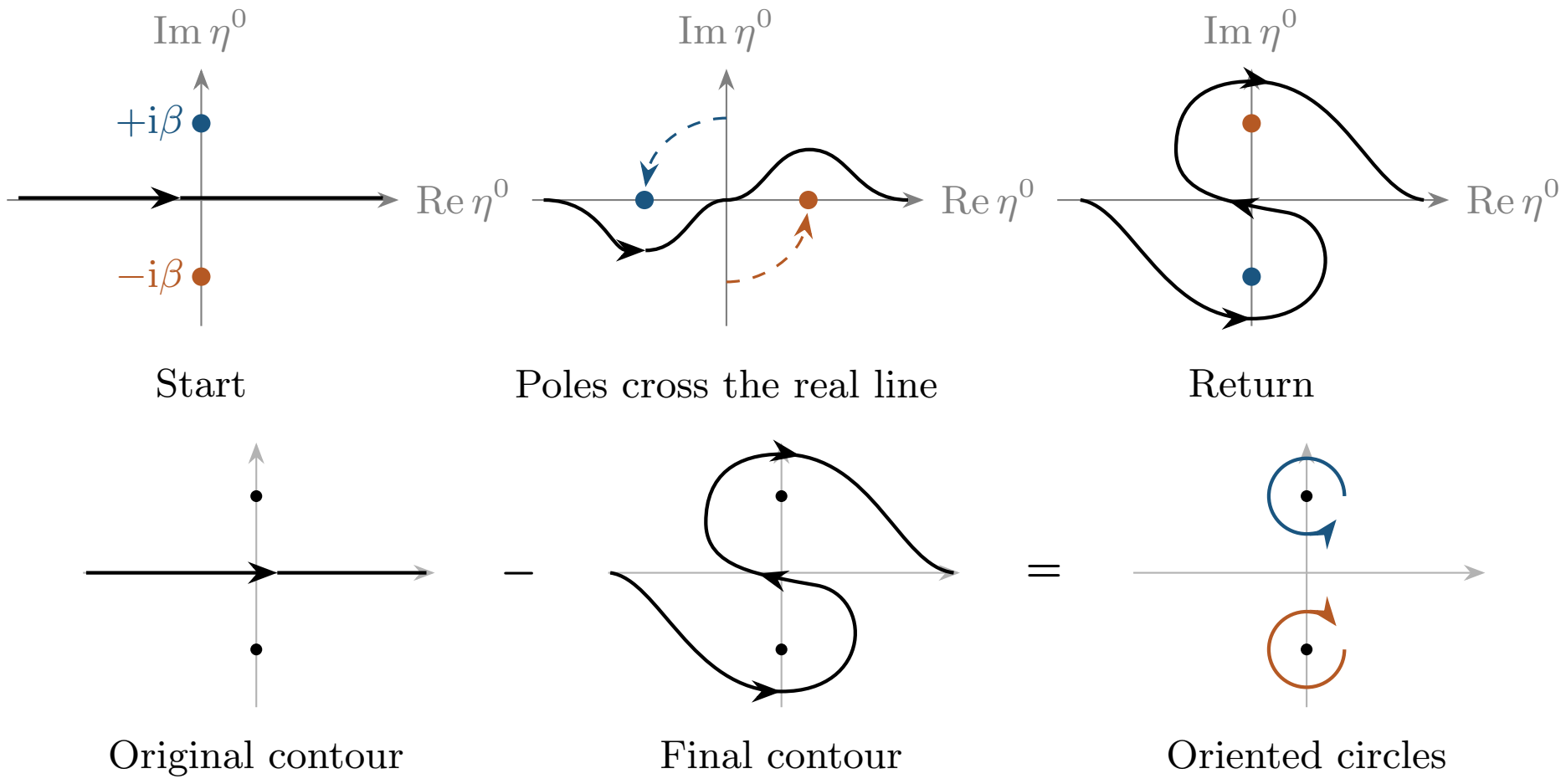
\begin{figure}[htbp]
\centering
\begin{tikzpicture}[>=Stealth,scale=.83, every node/.style={font=\footnotesize}]
 \foreach \shift/\heading in {0/{Start},5/{Poles cross the real line},10/{Return}} {
   \begin{scope}[xshift=\shift cm]
   \draw[->,gray] (-1.85,0)--(1.88,0) node[right] {\(\operatorname{Re}\eta^0\)};
   \draw[->,gray] (0,-1.20)--(0,1.25) node[above] {\(\operatorname{Im}\eta^0\)};
   \node[below] at (0,-1.45) {\heading};
   \end{scope}
 }
 \draw[thick,->] (-1.74,.02)--(-.20,.02);
 \draw[thick] (-.20,.02)--(1.73,.02);
 \fill[contour] (0,.73) circle(2.5pt) node[left] {\(+\ii\beta\)};
 \fill[contour2] (0,-.73) circle(2.5pt) node[left] {\(-\ii\beta\)};
 \begin{scope}[xshift=5cm]
 \draw[contour,semithick,dashed,->] (0,.78) arc (90:171:.78);
 \draw[contour2,semithick,dashed,->] (0,-.78) arc (270:351:.78);
 \draw[thick,->] (-1.74,0) .. controls (-1.20,0) and (-1.10,-.48) .. (-.77,-.48);
 \draw[thick] (-.77,-.48) .. controls (-.38,-.48) and (-.32,0) .. (0,0)
  .. controls (.36,0) and (.42,.48) .. (.79,.48)
  .. controls (1.18,.48) and (1.22,0) .. (1.73,0);
 \fill[contour] (-.78,0) circle(2.5pt);
 \fill[contour2] (.78,0) circle(2.5pt);
 \end{scope}
 \begin{scope}[xshift=10cm]
 \draw[black,thick,postaction={decorate},
       decoration={markings,mark=at position .25 with {\arrow{>}},mark=at position .52 with {\arrow{>}},mark=at position .77 with {\arrow{>}}}]
       (-1.63,0) .. controls (-1.17,-.06) and (-.85,-1.13) .. (0,-1.13)
       .. controls (.87,-1.13) and (.87,-.22) .. (.34,-.12)
       .. controls (-.21,-.02) and (-.72,.04) .. (-.72,.48)
       .. controls (-.72,.94) and (-.42,1.13) .. (0,1.13)
       .. controls (.88,1.13) and (1.12,.06) .. (1.64,0);
 \fill[contour] (0,-.73) circle(2.5pt);
 \fill[contour2] (0,.73) circle(2.5pt);
 \end{scope}
\end{tikzpicture}\\[.45em]
\begin{tikzpicture}[>=Stealth,scale=.83,every node/.style={font=\footnotesize}]
 \foreach \x in {0,5,10} {
  \begin{scope}[xshift=\x cm]
    \draw[->,gray!60] (-1.65,0)--(1.7,0);
    \draw[->,gray!60] (0,-1.28)--(0,1.24);
    \fill (0,.73) circle(1.6pt);
    \fill (0,-.73) circle(1.6pt);
  \end{scope}
 }
 \draw[thick,->] (-1.62,0)--(.20,0);
 \draw[thick] (.20,0)--(1.62,0);
 \node[below] at (0,-1.43) {Original contour};
 \node at (2.5,0) {\(\boldsymbol{-}\)};
 \begin{scope}[xshift=5cm]
 \draw[black,thick,postaction={decorate},
       decoration={markings,mark=at position .25 with {\arrow{>}},mark=at position .52 with {\arrow{>}},mark=at position .77 with {\arrow{>}}}]
       (-1.63,0) .. controls (-1.17,-.06) and (-.85,-1.13) .. (0,-1.13)
       .. controls (.87,-1.13) and (.87,-.22) .. (.34,-.12)
       .. controls (-.21,-.02) and (-.72,.04) .. (-.72,.48)
       .. controls (-.72,.94) and (-.42,1.13) .. (0,1.13)
       .. controls (.88,1.13) and (1.12,.06) .. (1.64,0);
 \node[below] at (0,-1.43) {Final contour};
 \end{scope}
 \node at (7.5,0) {\(\boldsymbol{=}\)};
 \begin{scope}[xshift=10cm]
 \draw[contour,thick,->] (.36,.73) arc (0:322:.36);
 \draw[contour2,thick,->] (.36,-.73) arc (0:-322:.36);
 \node[below] at (0,-1.43) {Oriented circles};
 \end{scope}
\end{tikzpicture}
\caption{Top: the two poles exchange as $u$ moves. The integration contour deforms so that each pole stays on its starting side. Bottom: subtract the final contour from the original straight contour, with both directed from left to right. Their common parts cancel. The remaining circles run counterclockwise at $+\ii\beta$ and clockwise at $-\ii\beta$, with $\beta=\sqrt{u-|\bm\eta|^2}$. Spin wave-function overlaps use the $\eta^0$ contour derived above, or equivalently the discontinuity in $u$ of the overlap integrals; they are the same. Physically, the spin contour is uniquely picked out by the requirement that the propagator exchange corresponds to a single CSP.}
\label{fig:mainpoletransport}
\end{figure}

\begin{figure}[htbp]
\centering
\begin{tikzpicture}[>=Stealth,font=\footnotesize,scale=.87]
\begin{scope}
 \draw[->,gray] (-2.2,0)--(2.6,0) node[right,text=black] {$\Re u$};
 \draw[->,gray] (0,-1.55)--(0,1.55) node[above,text=black] {$\Im u$};
 \draw[contour,thick,postaction={decorate},
       decoration={markings,mark=at position .17 with {\arrow{>}}}]
       (1.2,0) arc[start angle=0,end angle=360,radius=1.2];
 \fill (.57,0) circle(1.5pt) node[below=3pt] {$|\bm\eta|^2$};
 \fill (1.2,0) circle(1.5pt) node[below right=2pt] {$u$};
 \fill (2.0,0) circle(1.5pt) node[below=3pt] {$R^2$};
\end{scope}
\begin{scope}[xshift=5.30cm]
 \draw[->,gray!55] (0,-1.37)--(0,1.56) node[above,text=black] {$\Im\eta^0$};
 \draw[->,gray!55] (-1.75,0)--(1.88,0) node[right,text=black] {$\Re\eta^0$};
 \draw[black,dashed,semithick,postaction={decorate},
       decoration={markings,mark=at position .20 with {\arrow{>}}}]
       (-1.63,0)--(1.64,0);
 \draw[black,thick,postaction={decorate},
       decoration={markings,mark=at position .25 with {\arrow{>}},mark=at position .52 with {\arrow{>}},mark=at position .77 with {\arrow{>}}}]
       (-1.63,0) .. controls (-1.17,-.06) and (-.85,-1.13) .. (0,-1.13)
       .. controls (.87,-1.13) and (.87,-.22) .. (.34,-.12)
       .. controls (-.21,-.02) and (-.72,.04) .. (-.72,.48)
       .. controls (-.72,.94) and (-.42,1.13) .. (0,1.13)
       .. controls (.88,1.13) and (1.12,.06) .. (1.64,0);
 \fill (0,.72) circle(1.6pt);
 \fill (0,-.72) circle(1.6pt);
\end{scope}
\begin{scope}[xshift=10.75cm]
 \draw[->,gray] (-1.35,0)--(1.6,0) node[right,text=black] {$\Re\eta^0$};
 \draw[->,gray] (0,-1.35)--(0,1.55) node[above,text=black] {$\Im\eta^0$};
 \fill (0,.72) circle(1.5pt) node[right=13pt] {$+\ii\beta$};
 \fill (0,-.72) circle(1.5pt) node[right=13pt] {$-\ii\beta$};
 \draw[contour,thick,postaction={decorate},decoration={markings,mark=at position .28 with {\arrow{>}}}]
      (.32,.72) arc (0:360:.32);
 \draw[contour2,thick,postaction={decorate},decoration={markings,mark=at position .28 with {\arrow{>}}}]
      (.32,-.72) arc (0:-360:.32);
\end{scope}
\end{tikzpicture}
\caption{The winding at fixed spatial \(\bm\eta\). On the left the path of the squared radius encloses \(|\bm\eta|^2\), where the poles meet. In the middle the original contour (dashed) and the final contour (solid) both run from left to right. Their difference, shown on the right, encircles \(+\ii\beta\) counterclockwise and \(-\ii\beta\) clockwise. Only spatial points inside \(|\bm\eta|=\sqrt u\) contribute.}
\label{fig:freepole}
\end{figure}
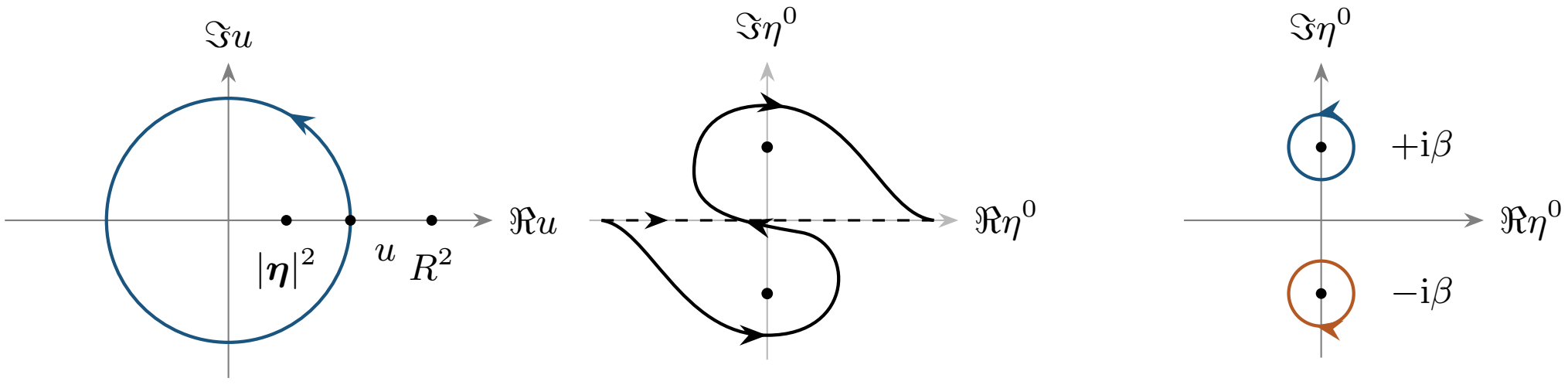

At fixed \(\bm\eta\), the poles \(\eta^0=\pm\sqrt{|\bm\eta|^2-u-\ii\epsilon}\) exchange places precisely when the path of \(u\) encloses their meeting point at \(u=|\bm\eta|^2-\ii\epsilon\), with \(\epsilon\to0^+\). Figure~\ref{fig:mainpoletransport} follows the two poles in the \(\eta^0\) plane, and Figure~\ref{fig:freepole} shows the path of \(u\) and the resulting contour. For \(|\bm\eta|<\sqrt u\), put \(\beta=\sqrt{u-|\bm\eta|^2}\). The residues at the two simple poles \(\pm\ii\beta\) have denominators \(\pm2\ii\beta\). The opposite orientations of the circles therefore give
\[
 \frac{\pi}{\beta}\big[f(\ii\beta,\bm\eta)+f(-\ii\beta,\bm\eta)\big].
\]
For \(|\bm\eta|>\sqrt u\) the contours agree. The integral of the difference is consequently independent of the spatial cutoff for \(R>\sqrt u\).

\paragraph{The plane wave.}
For spacelike \(a\), choose axes so that \(a^0=a^3=0\) and write \(\bm\eta_T=(\eta^1,\eta^2)\) and \(\bm a_T=(a^1,a^2)\). We integrate first over \(\eta^0\) and \(\eta^3\). With \(A=|\bm\eta_T|^2-u\) this integral is \(\ii\pi/(A-\ii0)\), so that
\begin{equation}
 \int\dd^4\eta\,\frac{e^{\ii\eta\cdot a}}{(\eta^2+u+\ii0)^2}
 =\ii\pi\!\int\dd^2\bm\eta_T\,\frac{e^{-\ii\bm\eta_T\cdot\bm a_T}}{|\bm\eta_T|^2-u-\ii0}
 =-\pi^3H_0^{(1)}\!\left(\sqrt{-ua^2}\right).
 \label{eq:app-hankel}
\end{equation}
This is the outgoing Green's function of the two-dimensional Helmholtz operator, which for \(a=\rho\,(V_R-V_L)\) is \(W^2+u\rho^2\). Since \(Y_0(\sqrt{-ua^2})=(2/\pi)J_0(\sqrt{-ua^2})\ln\sqrt{-ua^2}\) plus an even power series, carrying \(u\) once around the origin shifts \(Y_0\) by \(2\ii J_0\) and leaves \(J_0\) unchanged, which gives eq.~\eqref{eq:disc-J0}. The compact form below gives the same result, \(S'_u[e^{\ii\eta\cdot a}]=J_0(\sqrt{-ua^2})\).

\paragraph{Tensor moments.}
The two residues come from the two roots of \(u-\eta_E^2=0\) at fixed \(\bm\eta\), with \(\eta_E=(\eta_E^0,\bm\eta)\). With the normalization in eq.~\eqref{eq:wind} this gives
\begin{equation}
 S_u[f]=\frac{1}{\pi^2}\int_{\mathbb R^4}\dd^4\eta_E\,
 \delta(u-\eta_E^2) f(\ii\eta_E^0,\bm\eta),
 \qquad S'_u[f]=\partial_u S_u[f].
 \label{eq:compact}
\end{equation}
Thus \(S_u[1]=u\) and \(S'_u[1]=1\). When differentiating with respect to \(u\), we must include the \(u\)-dependence of the upper limit \(|\bm\eta|=\sqrt u\) of the spatial integral. In particular, the compact angular integral gives \(S_u[e^{\ii\eta\cdot a}]=2uJ_1(\sqrt{-ua^2})/\sqrt{-ua^2}\), and differentiation gives \(S'_u[e^{\ii\eta\cdot a}]=J_0(\sqrt{-ua^2})\). Expanding the latter identity gives zero for every odd moment and
\begin{equation}
 S'_u[\eta^{\mu_1}\cdots\eta^{\mu_{2n}}]
 =\frac{(-u)^n}{2^n n!}
   \sum_{\text{pairings}}g^{\mu_{i_1}\mu_{j_1}}\cdots
                             g^{\mu_{i_n}\mu_{j_n}} .
 \label{eq:moments}
\end{equation}
Each distinct pairing occurs once. At unit radius the second moment is \(-g^{\mu\nu}/2\). In particular the vector kinetic term for \(\Psi\supset\eta\cdot A\) is \(-F_{\mu\nu}(A)F^{\mu\nu}(A)/8\) up to a surface term, which is why Section~\ref{ssec:newEtaIntegral} uses \(\sqrt2\,\eta\cdot A\). For an entire function the Taylor series converges uniformly on the compact integration surface and in its neighborhood. Performing the spin integral on each leg gives the two Bessel functions in eq.~\eqref{eq:Gdef}.

\paragraph{The free pole.}
In the gauge where the gauge-fixing term cancels \(\delta(z)(\Delta\Psi)^2\) in eq.~\eqref{eq:action}, the propagator is \(\ii I/(s+\ii0)\) (see also ref.~\cite[Eqs.~(3.7)--(3.8)]{Rivelles:2023hzo}). Here \(I\) acts as the identity on the value and first normal derivative of a field at \(z=0\), the data sampled by \(S'_1\). The identities
\[
 \Delta_k D_k=-s-\tfrac12 z\Delta_k^2,\qquad
 \delta'(z)D_k\epsilon=\tfrac12\Delta_k[\delta(z)\epsilon]
\]
follow from eq.~\eqref{eq:gauge} and \(z\delta'(z)=-\delta(z)\). Integration by parts moves \(\Delta_k\) onto the other leg as \(\Delta_{-k}\), so a conserved source annihilates the gauge part of the propagator.

After factoring out the phase \(e^{-\ii\rho\,\eta\cdot q}\) of eq.~\eqref{eq:helicitywave}, the remaining part of a strong-harmonic wave-function is independent of \(q\cdot\eta\). Its remaining dependence on \(k\cdot\eta\) beyond its value at zero is a multiple of \(k\cdot\eta\), which is pure gauge because \(D_k\epsilon=-\ii(k\cdot\eta)\epsilon\) for strong-harmonic \(\epsilon\). Thus only the dependence on \(\bm\eta_T\) enters the cut. In particular, at null \(k\),
\[
 e^{-\ii\rho\,\eta\cdot(V+tk)}-e^{-\ii\rho\,\eta\cdot V}=D_k\epsilon,\qquad
 \epsilon=\ii\,e^{-\ii\rho\,\eta\cdot V}\,\frac{e^{-\ii\rho t\,k\cdot\eta}-1}{k\cdot\eta},
\]
with \(\Delta_k\epsilon=0\) for all \(\eta\), so shifting \(V\) by a multiple of \(k\) is a gauge transformation, as used in Section~\ref{ssec:wavefunctions}. Choose two orthonormal spacelike vectors \(e_1,e_2\) orthogonal to \(k,q\), and let \(\eta_\phi=e_1\cos\phi+e_2\sin\phi\). Projection of the compact three-sphere in eq.~\eqref{eq:compact} onto its two transverse coordinates gives a uniform disk. Differentiating with respect to its squared radius picks out the boundary and gives
\[
 S_u[f]=\frac1\pi\int_0^{\sqrt u}r\dd r\int_0^{2\pi}\dd\phi\,
 f(r\eta_\phi),\qquad
 S'_u[f]=\int_0^{2\pi}\frac{\dd\phi}{2\pi}\,f(\sqrt u\,\eta_\phi).
\]
The phases of conjugate wave-functions cancel in the pairing. On the unit circle the helicity wave-functions of eq.~\eqref{eq:helicitywave} reduce to the orthonormal Fourier modes \(e^{\ii h\phi}\) up to a phase convention. Completeness then gives the cut between conserved sources as
\[
 2\pi\theta(k^0)\delta(k^2)
 \sum_{h\in\mathbb Z}
 \left(\int\dd\mu\,J_L\psi_h\right)
 \left(\int\dd\mu\,\psi_h^*J_R\right).
\]
This counts one polarization for each integer helicity in a single representation of scale \(\rho\). For the plane-wave sources \eqref{eq:planewave-source} the sum over \(h\) is a sum of products of Bessel functions \(J_h\), and the addition theorem gives \(J_0(\rho r)\), the single-particle cut of eq.~\eqref{eq:casimir-cut}. The circle is what the discontinuity in \(u\) leaves of the Minkowski integral, so the compact support of the discontinuity is what gives one CSP. The direct real-hyperboloid prescription of ref.~\cite[Sec.~7.1, Eq.~(7.21)]{BMN:2017exchange} instead leaves a transverse-plane integral in the exchange.

\section{From the closed worldline to the loop integral}\label{app:worldline}
We derive the scalar matter loop in eq.~\eqref{eq:loop} of Section~\ref{ssec:pi_setup}. The worldline calculation fixes which momentum enters the two CSP vertex phases. We work in mostly-minus Minkowski signature with the Feynman \(+\ii\epsilon\) prescription. For introductions to the worldline formalism, see refs.~\cite{Strassler:1992zr,Schubert:2001worldline,Edwards:2019eby}.

\subsection{Worldline representation}

The path integral for a closed (one-loop) scalar worldline in Minkowski space can be represented in phase space as
\begin{equation}
 \mathcal A^{(0)}
 =\int_{\mathcal P}
 \frac{\mathcal D\mathcal E\,\mathcal Dp\,\mathcal Dz}{\mathcal V_{\rm repar}}\,
 \exp\!\left\{\ii\int_0^1\dd\tau\left[
 p\cdot\dot z+\frac{\mathcal E}{2}(p^2-m^2+\ii\epsilon)
 \right]\right\}.
 \label{eq:app-b-vacuum}
\end{equation}
Here \(z^\mu(\tau)\) and \(p^\mu(\tau)\) are periodic in the worldline parameter \(\tau\), which ranges from 0 to 1. The einbein is \(\mathcal E(\tau)\), \(\dot z=\dd z/\dd\tau\), and the integration is over closed worldlines modulo periodic reparametrizations. The total proper time \(T=\frac12\int_0^1\dd\tau\,\mathcal E(\tau)\) is reparametrization invariant. The \(\ii\epsilon\) term supplies a damping factor \(e^{-\epsilon T}\) on the real proper-time contour.

For the scalar-like temporal current~\eqref{eq:temporal_current}, each coupling to the background CSP field inserts the vertex operator~\eqref{eq:TemporalVertex}.
To evaluate the path integral, we express its momentum-dependent form factor
\begin{align}
 \mathcal U(\eta,k;p)
 &\equiv\exp\!\left[-\ii\rho\frac{\eta\cdot p}{k\cdot p}\right],
 \label{eq:app-b-form-factor}
 \end{align}
in terms of phases linear in the worldline momentum. To do this, we introduce auxiliary variables \(\theta_i\) and \(\alpha_i\) at each vertex and write
\begin{align}
 \mathcal U(\eta_L,-k;p)
 &=\int[\dd\mu_L]\,e^{\ii a_L\cdot p},&
 \mathcal U(\eta_R,k;p)
 &=\int[\dd\mu_R]\,e^{\ii a_R\cdot p},
 \label{eq_aux int}\\
 [\dd\mu_i]&\equiv\frac{\dd\theta_i\,\dd\alpha_i}{2\pi}
 e^{-\ii\alpha_i\theta_i},&
 a_L&=\alpha_L k+\frac{\rho\eta_L}{\theta_L},\qquad
 a_R=\alpha_R k-\frac{\rho\eta_R}{\theta_R}.
 \label{eqn: dmu definition}
\end{align}
The integrations over \(\theta_i\) and \(\alpha_i\) are over the real line. The \(\alpha_i\) integral gives \(\delta(\theta_i-k\cdot p)\), recovering the corresponding current form factor for \(k\cdot p\ne 0\).

Inserting one vertex at each of the worldline times \(\tau_L\) and \(\tau_R\) in \eqref{eq:app-b-vacuum} gives
\begin{align}
 \Pi(k;\eta_L,\eta_R)
 &=\frac{\ii g^2}{2}\int_{\mathcal P}
 \frac{\mathcal D\mathcal E\,\mathcal Dp\,\mathcal Dz}{\mathcal V_{\rm repar}}
 \int[\dd\mu_L][\dd\mu_R]\int_0^1\dd\tau_L\,\dd\tau_R\,
 \frac{\mathcal E(\tau_L)\mathcal E(\tau_R)}4
 \nonumber\\
 &\quad\times e^{-\ii k\cdot z(\tau_L)+\ii a_L\cdot p(\tau_L)}
 e^{\ii k\cdot z(\tau_R)+\ii a_R\cdot p(\tau_R)}
 \nonumber\\
 &\quad\times\exp\!\left\{\ii\int_0^1\dd\tau\left[
 p\cdot\dot z+\frac{\mathcal E}{2}(p^2-m^2+\ii\epsilon)
 \right]\right\}.
 \label{eq:app-b-inserted}
\end{align}
The momentum source vectors \(a_i\) and auxiliary measures encode the CSP form factors. Their combined integral reduces to unity at \(\rho=0\), and omitting them recovers the worldline form of the ordinary scalar bubble.

\subsection{Evaluating the worldline path integral}
Keeping fixed parameter length \(0\leq\tau\leq1\) for the worldline, the integral $T=\int_0^1\dd\tau\,{\mathcal E}(\tau)/2$  is a reparametrization-invariant modulus. Choosing a constant einbein \(\mathcal E(\tau)=2T\) fixes the parametrization of the loop up to a rigid translation of \(\tau\). This remaining freedom corresponds to the arbitrary choice of where to start traversing the loop~\cite[Eq.~(1.165)]{Corradini:2015spinning}. The path integral becomes
\begin{align}
 \Pi(k;\eta_L,\eta_R)
 &=\frac{\ii g^2}{2}\int_0^\infty\frac{\dd T}{T}
 e^{-\ii(m^2-\ii\epsilon)T}\,T^2
 \int[\dd\mu_L][\dd\mu_R]\int_0^1\dd\tau_L\,\dd\tau_R
 \nonumber\\
 &\quad\times\int_{\rm PBC}\mathcal Dp\,\mathcal Dz\,
 \exp\!\left\{\ii\int_0^1\dd\tau
 [p\cdot\dot z+Tp^2+z\cdot J_z+p\cdot J_p]\right\}.
 \label{eq:app-b-gauge-fixed}
\end{align}
The two worldline sources read off from \eqref{eq:app-b-inserted} are
\begin{align}
 J_z(\tau)&=-k\,\delta_{\rm P}(\tau-\tau_L)
              +k\,\delta_{\rm P}(\tau-\tau_R),\\
 J_p(\tau)&=a_L\,\delta_{\rm P}(\tau-\tau_L)
              +a_R\,\delta_{\rm P}(\tau-\tau_R),
 \label{eq:app-b-Jp}
\end{align}
where \(\delta_{\rm P}\) is the periodic delta function on the unit circle. The source \(J_z\) incorporates the Fourier phases of the scalar-charge vertices and \(J_p\) incorporates the additional momentum dependence of the CSP form factors.

The momentum path integral is Gaussian. To damp the quadratic momentum terms, we take \(T=e^{-\ii\delta}t\), with \(t>0\) and \(\delta>0\), while \(\tau\) remains real. Temporal momentum fluctuations are integrated on a contour \(p^0=e^{\ii\delta}r^0\) with real \(r^0\). We work with small damping about the Minkowski path integral. Setting \(\delta=\pi/2\) would give the Euclidean contours for these Gaussian integrals. Completing the square in \(p\) leaves the coordinate integral, up to a source-independent normalization that we compute later,
\begin{equation}
 \int_{\rm PBC}\mathcal Dz\,
 \exp\!\left\{\ii\int_0^1\dd\tau
 \left[-\frac{(\dot z+J_p)^2}{4T}+z\cdot J_z\right]\right\}.
 \label{eq:app-b-coordinate}
\end{equation}
To damp the coordinate Gaussian, we take \(z^0=e^{-\ii\delta}x^0\) for the fluctuations, with real \(x^0\). The translational zero mode can remain real. We take \(\delta\to0^+\) after the Gaussian integrations, retaining the Feynman prescription in the remaining proper-time integral.

On the unit circle, we use the dimensionless periodic Green function and its derivatives, given for \(-1<\tau-\tau'<1\) by \footnote{The zero-average Green function includes an additional constant \(-1/6\). This constant drops out because \(\int_0^1\dd\tau\,J_z(\tau)=0\)~\cite{Schubert:2001worldline,Edwards:2019eby}.}
\begin{align}
 G_B(\tau,\tau')&=|\tau-\tau'|-(\tau-\tau')^2,\\
 \dot G_B(\tau,\tau')&=\operatorname{sgn}(\tau-\tau')-2(\tau-\tau'),\\
 \ddot G_B(\tau,\tau')&=2\delta_{\rm P}(\tau-\tau')-2.
 \label{eq:app-b-Gddot}
\end{align}
We extend these expressions periodically outside this interval. Derivatives act on the first argument. We denote the relative proper time in units of \(T\) by \(\Delta\tau=(\tau_L-\tau_R)\bmod 1\), so \(G_B(\tau_L,\tau_R)=\Delta\tau(1-\Delta\tau)\) and \(\dot G_B(\tau_L,\tau_R)=1-2\Delta\tau\) for \(0<\Delta\tau<1\).

Write \(y=z+F\), where \(F\) is periodic and \(\dot F=J_p-(a_L+a_R)\), so that \(\dot z+J_p=\dot y+a_L+a_R\). Shifting \(y\) by its classical solution \(-T\int_0^1\dd\tau'\,G_B(\tau,\tau')J_z(\tau')\) gives the source term
\[
 -\frac T2\int_0^1\dd\tau\,\dd\tau'\,G_B(\tau,\tau')J_z(\tau)\cdot J_z(\tau')
 =Tk^2G_B(\tau_L,\tau_R)
\]
in the action. Integrating the translational zero mode gives \((2\pi)^4\delta^{(4)}(k_L+k_R)\) for incoming external momenta \(k_L,k_R\). We have imposed this constraint by assigning \(k,-k\) to the two legs and suppress the overall delta function. The remaining coordinate integral is the source-independent free Gaussian. Combining this with the
normalization from the momentum path integral we suppressed earlier gives the full
source-independent normalization \(\mathcal N_4(T)\). To evaluate it, we can equivalently perform the free
phase-space path integral in the opposite order:
integrating over the coordinate fluctuations imposes
\(\dot p=0\), leaving only the constant momentum mode,
which we denote by \(\bar p\). In four dimensions this gives
\begin{equation}
 \mathcal N_4(T)\equiv
 \int\frac{\dd^4\bar p}{(2\pi)^4}\,e^{\ii T\bar p^2}
 =\frac{\ii}{(4\pi\ii T)^2}.
 \label{eq:app-b-gaussian}
\end{equation}
With the momentum-source terms, the result of the path integrals in \eqref{eq:app-b-gauge-fixed} is
\begin{equation}
 \mathcal N_4(T)
 \exp\!\left\{\ii Tk^2G_B(\tau_L,\tau_R)
 +\frac{\ii k\cdot \mathcal B}{2}\dot G_B(\tau_L,\tau_R)
 -\frac{\ii \mathcal B^2}{4T}\right\}.
 \label{eq:app-b-source-factor}
\end{equation}
The momentum source vectors enter only through the combination \(\mathcal B=a_L+a_R\).

Worldline translation invariance permits a choice of origin at the second insertion. Equivalently, change variables from \(\tau_L,\tau_R\) to \(\Delta\tau,\tau_R\) on the unit circle. The integrand is independent of \(\tau_R\), whose integral gives unity. Combining the insertion factor \(T^2\) with the proper-time measure \(\dd T/T\) and Gaussian normalization, we obtain
\begin{align}
 \Pi(k;\eta_L,\eta_R)
 &=-\frac{g^2}{2(4\pi\ii)^2}
 \int_0^1\dd(\Delta\tau)\int_0^\infty\frac{\dd T}{T}\,
 e^{-\ii T[m^2-k^2\Delta\tau(1-\Delta\tau)-\ii\epsilon]}
 \nonumber\\
 &\quad\times\int[\dd\mu_L][\dd\mu_R]\,
 \exp\!\left\{\frac{\ii k\cdot \mathcal B}{2}(1-2\Delta\tau)-\frac{\ii \mathcal B^2}{4T}\right\}.
 \label{eq:app-b-proper-time}
\end{align}
The first line is precisely the \(\rho=0\) scalar-bubble integrand. The second line contains the CSP form factors and integrates to unity at \(\rho=0\).

\subsection{Restoring the loop momentum}
Reintroducing a loop momentum allows us to recast \eqref{eq:app-b-proper-time} in a more familiar form. We use the Gaussian momentum integral in \eqref{eq:app-b-gaussian} and shift
\begin{equation}
 \bar p=\ell+\left(\Delta\tau-\frac12\right)k+\frac{\mathcal B}{2T}.
 \label{eq:app-b-shift}
\end{equation}
The \(\mathcal B^2\) terms cancel,  the terms linear in \(\mathcal B\) combine into \(\ii \mathcal B\cdot\ell\), and the quadratic terms can be grouped into terms proportional to $(\ell\pm k/2)^2$, yielding 
\begin{align}
 \Pi(k;\eta_L,\eta_R)
 &=\frac{\ii g^2}{2}\int_0^1\dd(\Delta\tau)\int_0^\infty T\dd T
 \int\frac{\dd^4\ell}{(2\pi)^4}
 \int[\dd\mu_L][\dd\mu_R]\,e^{\ii \mathcal B\cdot\ell}
 \nonumber\\
 &\quad\times\exp\!\left\{\ii T
 \left[\Delta\tau(\ell+k/2)^2+(1-\Delta\tau)(\ell-k/2)^2-m^2+\ii\epsilon\right]\right\}.
 \label{eq:app-b-restored}
\end{align}
Changing time variables from \(T,\Delta\tau\) to the two segment proper times \(\tau_+=T\Delta\tau\), \(\tau_-=T(1-\Delta\tau)\) gives \(\dd\tau_+\,\dd\tau_-=T\dd T\,\dd(\Delta\tau)\). Each segment integral is a Schwinger representation $\int_0^\infty\dd\tau_\pm\,e^{\ii\tau_\pm P_\pm} = \frac{\ii}{P_\pm}$ of a propagator with
$ P_\pm=(\ell\pm k/2)^2-m^2+\ii\epsilon$. 
The relative proper time \(\Delta\tau\) is thus the usual Feynman parameter for the two matter propagators. Performing the segment integrals gives
\begin{equation}
 \Pi(k;\eta_L,\eta_R)
 =-\frac{\ii g^2}{2}\int\frac{\dd^4\ell}{(2\pi)^4}\,\frac{1}{P_+P_-}
 \int[\dd\mu_L][\dd\mu_R]\,e^{\ii \mathcal B\cdot\ell}.
 \label{eq:app-b-schwinger}
\end{equation}

The \([\dd\mu_L]\) and \([\dd\mu_R]\) integrals in \eqref{eq:app-b-schwinger} are separable. Each \(\alpha_i\) integral yields a delta function that localizes the corresponding \(\theta_i\) at \(k\cdot\ell\). With \(\Delta\eta=\eta_L-\eta_R\), the resulting loop representation is
\begin{equation}
 \Pi(k;\eta_L,\eta_R)
 =-\frac{\ii g^2}{2}\int\frac{\dd^4\ell}{(2\pi)^4}
 \frac{\exp\!\left[\ii\rho\,\Delta\eta\cdot\ell/(k\cdot\ell)\right]}{P_+P_-}.
 \label{eq:app-b-loop}
\end{equation}
Both vertex phases involve \(\ell\), the average of the two segment momenta \(\ell+k/2\) and \(\ell-k/2\). At \(\rho=0\), \eqref{eq:app-b-loop} is the ordinary scalar bubble \(\Piscalar(k^2)\).

The matter \(+\ii\epsilon\) prescription fixes how to pass the propagator poles. The essential singularity at \(k\cdot\ell=0\) requires a separate loop contour, specified in Section~\ref{ssec:Minkowski_loop}.

\section{The matter loop and its Wick rotation}\label{app:energy}

\subsection{Euclidean loop integration}\label{app:euclidean-loop}
For real Euclidean vectors and \(k_E\ne0\), the counterpart of eq.~\eqref{eq:loop} is
\begin{equation}
 \begin{aligned}
 \Pi_E(k_E;\eta_{L,E},\eta_{R,E})
 &=\frac{g^2}{2}\int\frac{\dd^4\ell_E}{(2\pi)^4}\,
 e^{\ii\rho\,\Delta\eta_E\cdot\ell_E/(k_E\cdot\ell_E)}\\
 &\quad\times\left[
 \frac{1}{[(\ell_E+k_E/2)^2+{m'}^2][(\ell_E-k_E/2)^2+{m'}^2]}
 \right]_{m'=M_{\rm PV}}^{m'=m}.
 \end{aligned}
 \label{eq:euclidean-loop}
\end{equation}
The two minus signs from the Euclidean scalar products cancel in the vertex ratio. The phase has unit modulus almost everywhere, and the Pauli--Villars-subtracted integral converges absolutely. For notational simplicity we suppress the \(E\) subscripts on the vectors and the self-energy in the calculation below and restore them
in the final result. We choose coordinates that simplify the phase --- since the phase depends only on the projections of \(\ell\)
along \(k\) and \(\Delta\eta\), we decompose \(\Delta\eta\) as
\[
 \Delta\eta=\Delta\eta_\parallel+\Delta\eta_\perp,\qquad
 \Delta\eta_\parallel=\frac{\Delta\eta\cdot k}{k^2}k,\qquad
 k\cdot\Delta\eta_\perp=0.
\]
We introduce polar coordinates \((r,\phi)\) in the plane spanned by
\(k\) and \(\Delta\eta_\perp\), with \(\phi\) measured from the
direction of \(k\) toward \(\Delta\eta_\perp\).
Here \(\bm\ell_T\) denotes the two components of the loop momentum orthogonal to both \(k\) and \(\Delta\eta\). In these coordinates,
\begin{equation}
 k\cdot\ell=|k|r\cos\phi,\qquad
 \frac{\Delta\eta\cdot\ell}{k\cdot\ell}
 =\frac{\Delta\eta_\parallel\cdot k}{k^2}
 +\frac{|\Delta\eta_\perp|}{|k|}\tan\phi\,.
\end{equation}
The phase is now independent of \(r\) and \(\bm\ell_T\).
The two inverse propagators are \(P_\pm=H\pm |k|r\cos\phi\), where \(H=r^2+|\bm\ell_T|^2+{m'}^2+k^2/4\). The loop becomes
\begin{align}
 \Pi(k;\eta_L,\eta_R)
 &=\frac{g^2}{2(2\pi)^4}
 \int\dd^2\bm\ell_T\,r\,\dd r
 \left[
 \int_0^{2\pi}\dd\phi\,
 \frac{\exp\!\left[\ii\rho\left(
 \frac{\Delta\eta_\parallel\cdot k}{k^2}
 +\frac{|\Delta\eta_\perp|}{|k|}\tan\phi
 \right)\right]}
 {H^2-k^2r^2\cos^2\phi}
 \right]_{m'=M_{\rm PV}}^{m'=m}.
 \label{eq:euclidean-tangent}
\end{align}

We first perform the angular integral at fixed \(r,\bm\ell_T\). Exploiting the \(\pi\)-periodicity of the angular integrand, we substitute \(z=\tan\phi\), which leaves a denominator \(z^2+B^2\) with \(w=r^2/H^2\) and \(B=\sqrt{1-k^2w}\). This allows us to use the Fourier transform \(\int_{\mathbb R}\dd z\,e^{\ii az}/(z^2+B^2)
=\pi e^{-B|a|}/B\) directly to evaluate the angular integral. Integrating over the azimuth
of \(\bm\ell_T\), so that \(\dd^2\bm\ell_T\to\pi\,\dd(|\bm\ell_T|^2)\), leaves
\begin{equation}
 \begin{aligned}
 \Pi(k;\eta_L,\eta_R)
 &=\frac{g^2}{32\pi^2}
 \int_0^\infty\dd(r^2)\int_0^\infty\dd(|\bm\ell_T|^2)
 \left[\frac{\Phi_E(k^2,w)}{H^2B}\right]_{m'=M_{\rm PV}}^{m'=m},\\
 \Phi_E(k^2,w)
 &=\exp\!\left[
 \frac{\ii\rho\,\Delta\eta_\parallel\cdot k}{k^2}
 -\frac{\rho|\Delta\eta_\perp|}{|k|}B
 \right].
 \end{aligned}
 \label{eq:euclidean-averaged}
\end{equation}

All spin dependence resides in \(\Phi_E(k^2,w)\). Setting this factor to one recovers the ordinary scalar bubble. Since \(w\to0\) at large \(|\ell|\), we isolate the UV-sensitive term by adding and subtracting \(\Phi_E(k^2,0)\) in the numerator,
\begin{equation}
 \begin{aligned}
 \Pi(k;\eta_L,\eta_R)
 &=\Piscalar(-k^2)\,\Phi_E(k^2,0)\\
 &\quad+\frac{g^2}{32\pi^2}
 \int_0^\infty\dd(r^2)\int_0^\infty\dd(|\bm\ell_T|^2)
 \left[
 \frac{\Phi_E(k^2,w)-\Phi_E(k^2,0)}{H^2B}
 \right]_{m'=M_{\rm PV}}^{m'=m}.
 \end{aligned}
 \label{eq:euclidean-isolate-bubble}
\end{equation}

To see that the second term in eq.~\eqref{eq:euclidean-isolate-bubble} is UV-finite, use \(
 B-1=-\frac{k^2w}{1+B}
     =O(|\ell|^{-2})
\), giving \(\Phi_E(k^2,w)-\Phi_E(k^2,0)=O(|\ell|^{-2})\) in the ultraviolet, while \(1/(H^2B)=O(|\ell|^{-4})\).
The remainder thus falls as \(|\ell|^{-6}\) after angular
averaging and is UV-finite for each loop mass separately.

To evaluate the UV-finite term we change variables from \(r^2,|\bm\ell_T|^2\) to \(w,H\). The Jacobian \(H^2\) cancels \(H^{-2}\) in
eq.~\eqref{eq:euclidean-isolate-bubble}, leaving an integrand independent of \(H\). The \(H\) integration therefore depends only on the integration domain. At fixed \(w\), nonnegativity of \(|\bm\ell_T|^2\) requires \(wH^2-H+{m'}^2+k^2/4\le0\). The allowed interval lies between the two roots of this quadratic equation and has length
\(\frac{\sqrt{1-(4{m'}^2+k^2)w}}{w}\). For the continuation in \(k_E^2\) it is convenient to rescale \(w\) separately for each mass so that the integration interval stays fixed. Restoring the Euclidean subscripts, we set \(w=y/(4{m'}^2+k_E^2)\) and \(B=\sqrt{1-k_E^2 w}\), obtaining
\begin{align}
 \Pi_E(k_E;\eta_{L,E},\eta_{R,E})
 &=\Pi_{{\rm scalar},E}(k_E^2)\,\Phi_E(k_E^2,0)\notag\\
 &\quad+\frac{g^2}{32\pi^2}
 \left[\int_0^1\frac{\sqrt{1-y}\,\dd y}{y\,B}
   \big[\Phi_E(k_E^2,w)-\Phi_E(k_E^2,0)\big]\right]_{m'=M_{\rm PV}}^{m'=m},
 \label{eq:app-euclidean-radial}\\
 \Phi_E(k_E^2,w)&=\exp\!\left[
 \frac{\rho}{k_E^2}\left(
   \ii\,\Delta\eta_E\cdot k_E
   -B\sqrt{k_E^2\,\Delta\eta_E^2-(\Delta\eta_E\cdot k_E)^2}
 \right)\right] \,
 \notag
\end{align}
where \(\Pi_{{\rm scalar},E}(k_E^2)\) is the ordinary scalar bubble in eq.~\eqref{eq:scalarBubble} evaluated at \(s=-k_E^2\). For fixed \(k_E^2\), \(B-1=O(w)\), so
\(\Phi_E(k_E^2,w)-\Phi_E(k_E^2,0)=O(w)=O(y/{m'}^2)\) uniformly over \(0\le y\le1\).
The factor of \(y\) cancels the \(1/y\) in the integration measure, leaving an integral of order \({m'}^{-2}\). The regulator contribution to the UV-finite remainder therefore vanishes as \(M_{\rm PV}\to\infty\), leaving all regulator dependence
in the ordinary scalar bubble, as anticipated.

After continuing \(k_E^2\to-s\) and choosing the root as in Appendix~\ref{app:wick-families}, we return to \(w=y/(4{m'}^2-s)\) for real \(s<4m^2\). Then \(\dd y/y=\dd w/w\) and \(\sqrt{1-y}=f_{m'}(w)\) on \(0\le w\le w_{m'}\), giving eq.~\eqref{eq:uncontracted}.

\subsection{The root selected by Wick rotation}\label{app:wick-families}
At \(\rho>0\), the contour determines which root enters \(\Phi_\sigma(s,w)\) in eq.~\eqref{eq:Phi}. We first find the time axes for which the rotated vertex remains bounded. These are the valid rotations introduced in Section~\ref{ssec:Minkowski_loop}.

For \(\ell^0\to\ii\ell^4\), the Minkowski loop has the algebraic form of eq.~\eqref{eq:euclidean-loop} with \(\ell_E=(\bm\ell,\ell^4)\), \(k_E=(\bm k,-\ii k^0)\), and \(\Delta\eta_E=(\Delta\bm\eta,-\ii\Delta\eta^0)\). The external Euclidean vectors can be complex. We use frames with \(|k^0|<2m\) below the pair threshold so the matter poles stay off the Euclidean line. For a candidate time axis, let \(a_\ell=\Delta\bm\eta\cdot\bm\ell\) and \(b_\ell=\bm k\cdot\bm\ell\). The modulus of the rotated phase is
\begin{equation}
 \left|e^{\ii\rho\,\Delta\eta\cdot\ell/(k\cdot\ell)}\right|
 =\exp\!\left[-\rho\,\frac{\ell^4(a_\ell k^0-b_\ell\Delta\eta^0)}
                            {(k^0\ell^4)^2+b_\ell^2}\right].
 \label{eq:modulus}
\end{equation}
For \(k^0\ne0\), the modulus grows exponentially in a wedge near \(\ell^4=b_\ell=0\) if \(a_\ell\ne0\) there. If the \((k,\Delta\eta)\) plane contains a timelike direction, one can choose the time axis in that plane with both \(k^0\) and \(\bm k\) nonzero. Then \(a_\ell\) is proportional to \(b_\ell\), and the exponent in eq.~\eqref{eq:modulus} remains bounded as $\ell^4,b_\ell\to0$. For a spacelike plane choose the time axis orthogonal to it. This gives \(k^0=\Delta\eta^0=0\), and the modulus equals one. If just \(k^0\) vanishes while \(\Delta\eta^0\ne0\), the exponent is proportional to \(\ell^4/b_\ell\) and grows on one side of \(b_\ell=0\). For collinear $\Delta\eta$ and $k$, the ratio
$\Delta\eta\cdot\ell/(k\cdot\ell)$ is a constant whenever \(k\cdot\ell \neq 0\). For spacelike $k$, the case in which the $(k,\Delta\eta)$ plane is null is obtained by taking a boundary value in the results below.

\paragraph{Fixing the root at nonzero null momentum.}
For \(s=0\) and \(\Delta\eta\cdot k\ne0\), the plane spanned by $k$ and $\Delta\eta$ contains a timelike direction and a second null direction. Choosing its normalization such that $k\cdot q_\Delta=1$, the second null direction is
\begin{equation}
 q_\Delta=\frac{\Delta\eta}{\Delta\eta\cdot k}
   -\frac{\Delta\eta^2}{2(\Delta\eta\cdot k)^2}\,k,\qquad
 \frac{\Delta\eta\cdot\ell}{k\cdot\ell}=\frac{\Delta\eta^2}{2\,\Delta\eta\cdot k}
          +(\Delta\eta\cdot k)\frac{q_\Delta\cdot\ell}{k\cdot\ell}.
 \label{eq:qD}
\end{equation}
For future null \(k\), take the third axis opposite to \(\bm k\) and write \(\zeta=\ell^3+\ii\ell^4=r e^{\ii\phi}\). On the rotated line, \(k\cdot\ell=k^0\zeta\) and \(q_\Delta\cdot\ell=-\bar\zeta/(2k^0)\). The rotated phase is
\begin{equation}
 e^{\ii\rho\,\Delta\eta\cdot\ell/(k\cdot\ell)}
 =\exp\!\left[\frac{\ii\rho\,\Delta\eta^2}{2\,\Delta\eta\cdot k}
   -\frac{\ii\rho\,\Delta\eta\cdot k}{2(k^0)^2}e^{-2\ii\phi}\right].
 \label{eq:rotatedphase}
\end{equation}
The phase is bounded by \(e^{\rho|\Delta\eta\cdot k|/[2(k^0)^2]}\), so the Pauli--Villars-subtracted integral converges directly at \(s=0\). Here \(\bm\ell_T\) denotes the two components transverse to \(k\) and \(q_\Delta\). For loop mass \(m'\), set \(H=r^2+|\bm\ell_T|^2+{m'}^2\) and \(w=r^2/H^2\). Since \(k\cdot\ell=k^0\zeta\), the propagator product $P_+ P_-$ is \(H^2[1-(k^0)^2w e^{2\ii\phi}]\). Its inverse has a convergent geometric series because \((k^0)^2w\le (k^0)^2/(4{m'}^2)<1\). The angular average pairs the \(n\)-th term of this series with the \(n\)-th term of the \(\phi\)-dependent exponential in eq.~\eqref{eq:rotatedphase}, giving
\begin{equation}
 \left\langle\frac{e^{\ii\rho\,\Delta\eta\cdot\ell/(k\cdot\ell)}}{P_+P_-}\right\rangle_\phi
 =\frac{1}{H^2}\exp\!\left[\ii\rho\left(
    \frac{\Delta\eta^2}{2\,\Delta\eta\cdot k}
    -\frac{w}{2}\,\Delta\eta\cdot k\right)\right].
 \label{eq:lightconePhi}
\end{equation}
The exponential in eq.~\eqref{eq:lightconePhi} is \(\Phi_+(0,w)\). In the ultraviolet \(w\to0\), so \(\Phi_+(0,0)=e^{\ii\rho\Delta\eta^2/(2\,\Delta\eta\cdot k)}\) multiplies the scalar logarithm.
Both the log coefficient and the finite-$w$ result \eqref{eq:lightconePhi} agree with the $s\to 0$ limit of \eqref{eq:uncontracted}
when we select the root $D\to \Delta\eta\cdot k$.
The result is independent of the choice of frame admitting a valid Wick rotation. A similar calculation for past-directed null momentum again yields $D\to \Delta\eta\cdot k$. This is consistent with exchanging legs, which reverses \(k\) \emph{and} exchanges their $\eta$ labels, flipping $\Delta\eta$. 

\paragraph{Two roots for spacelike $k$, timelike $\Delta\eta_\perp$.}
Now take \(s<0\) with \(\Delta\eta_\perp\) timelike. Boosts can change the sign of $k^0$; the frame $k^0=0$ yields an unbounded phase in \eqref{eq:modulus}. Among the frames whose time axis lies
in the $(k,\Delta\eta)$ plane, those with $k^0\neq0$
admit valid rotations and fall into two classes: Wick rotations in frames with $k^0>0$ give a different result from those in frames with $k^0<0$. To identify the root on each side, take the third axis opposite to \(\bm k\). In the null basis \(\hat n_\pm=(1,0,0,\mp1)/\sqrt{2}\) the external vectors are
\begin{equation}
 k=\delta\,\hat n_++\gamma\,\hat n_-,\qquad
 \Delta\eta=a_+\hat n_++a_-\hat n_-,\qquad b_\Delta=a_-\delta-a_+\gamma .
 \label{eq:null-basis}
\end{equation}
Then \(s=2\gamma\delta\), \(\Delta\eta\cdot k=a_+\gamma+a_-\delta\), and \(D^2=b_\Delta^2\). Note that $b_\Delta$ is the determinant of the components of $k$ and $\Delta\eta$ along $\hat n_\pm$, so its sign is also invariant under boosts in the $(k,\Delta\eta)$ plane. On the rotated line, again write \(\ell^3+\ii\ell^4=r e^{\ii\phi}\) so that \(\hat n_\pm\cdot\ell=\pm r e^{\pm \ii\phi}/\sqrt{2}\). Introducing
$H=r^2+|\bm\ell_T|^2+{m'}^2-s/4$, $w=r^2/H^2$, and $B=\sqrt{1+sw}$, with $\bm\ell_T$ orthogonal to the $(k,\Delta\eta)$ plane, we can write the $\phi$ average at fixed $r$ and $\bm\ell_T$, with $z=e^{2\ii\phi}$, as
\begin{equation}
 \frac{1}{H^2}\oint_{|z|=1}\frac{\dd z}{2\pi\ii}\,
 \frac{\exp[\ii\rho(a_+z-a_-)/(\delta z-\gamma)]}
      {z-\tfrac12 w(\delta z-\gamma)^2}.
 \label{eq:euclidean-angular}
\end{equation}
The poles descending from the propagator, at \(z_\pm=(1\pm B)^2/(2w\delta^2)\), are outside and inside the unit circle, respectively. They cannot cross it while the matter poles stay off the Euclidean energy line. The vertex singularity is at \(z=\gamma/\delta\) which, in our conventions, is inside the unit circle for $k^0>0$ and outside for $k^0<0$. On the side of the unit circle free of that singularity, \eqref{eq:euclidean-angular} evaluates to the residue of the one enclosed pole. For $k^0>0$ that is \(z_+\). The derivative of the angular denominator is \(-B\), canceled by the minus sign from evaluating the contour integral using the exterior pole, and the average phase is \(\Phi_+(s,w)\) with \(D=b_\Delta\). For $k^0<0$ we enclose \(z_-\), the derivative is \(B\), and the average phase is \(\Phi_-(s,w)\) with \(D=-b_\Delta\). Thus
\begin{equation}
D=\sign(k^0) b_\Delta = \sign(k^0) \sign(\Delta\eta_\perp^0) \sqrt{(\Delta\eta\cdot k)^2-\Delta\eta^2 k^2}.\label{eq:classes}
\end{equation}
Reinserting the angular average gives the same radial representation as in eq.~\eqref{eq:euclidean-averaged},
\begin{equation}
 \Pi(k;\eta_L,\eta_R)
 =\frac{g^2}{32\pi^2}\int_0^\infty\dd(r^2)\int_0^\infty\dd(|\bm\ell_T|^2)
 \left[\frac{\Phi_\sigma(s,w)}{H^2B}\right]_{m'=M_{\rm PV}}^{m'=m},
\end{equation}
now with \(\sigma=\sign(k^0)\) and the phase and signed root of eqs.~\eqref{eq:Phi} and \eqref{eq:classes}. Adding and subtracting $\Phi_\sigma(s,0)$ and performing the remaining radial integrals as in Appendix \ref{app:euclidean-loop} give eq.~\eqref{eq:uncontracted}.

On approach to the future null ray \(\hat n_+\), \(\gamma\to0\) and the residue at $z_+$ gives \(D=b_\Delta\to\Delta\eta\cdot k\). The same residue calculation applies for timelike $k$ with $0 < s < 4m^2$ in any frame admitting a valid Wick rotation.

\paragraph{A common root for spacelike $\Delta\eta_\perp$.}
With \(k\) still spacelike, take \((\Delta\eta_\perp)^2<0\). The plane spanned by \(k\) and \(\Delta\eta\) is now spacelike. By eq.~\eqref{eq:modulus}, we must choose a time axis orthogonal to both vectors, so that \(k^0=\Delta\eta^0=0\). The ratio \(\Delta\eta\cdot\ell/(k\cdot\ell)\) then remains real throughout the Wick rotation. Reversing the signs of the scalar products in eq.~\eqref{eq:app-euclidean-radial} gives \(s\,(\Delta\eta_\perp)^2\) under the square root multiplying \(B\). Matching to \(\Phi_\sigma(s,w)\) fixes \(D=\ii\sqrt{s\,(\Delta\eta_\perp)^2}\).

\paragraph{Timelike $k$, in brief.}
For \(0<s<4m^2\), \(\Delta\eta_\perp\) is spacelike and both roots \(D=\pm\sqrt{-s\,(\Delta\eta_\perp)^2}\) are real. At fixed \(\Delta\eta\) with \(\Delta\eta\cdot k\neq0\), each branch continues in \(s\) from its null ray, \(\Pi_+\) with the root that tends to \(\Delta\eta\cdot k\) on the future light cone. The $\Pi_-$ branch is also defined at future timelike momenta; it can be reached by analytic continuation in the complex $\Delta\eta$ plane but not by continuation in $k$ through the forward light cone, where it is singular. Likewise, both branches exist at past timelike momenta but only the $\Pi_-$ branch can be reached by continuing $k$ through the light cone.
For timelike \(k\), both roots of $D$ are even under
\(\Delta\eta\to-\Delta\eta\). Regularity on the light cone,
however, requires \(D\to\Delta\eta\cdot k\), which is odd
under this reversal. Thus neither choice of root gives a regular light-cone limit for all $\Delta\eta$. This obstruction does not survive the spin integration: the matrix elements of Section~\ref{sec:overlaps} are analytic in $s$ through the light cone.

\paragraph{The two roots as limits of a single analytic function.}
For spacelike \(k\), \(\xi_\perp\) is future timelike. With \(X_\lambda=\Delta\eta_\perp+\ii\sigma\lambda\xi_\perp\) as in eq.~\eqref{eq:displaced-root}, we have
\begin{equation}
 s\,X_\lambda^2=-K^2\left[(\Delta\eta_\perp)^2-\lambda^2\xi_\perp^2+2\ii\sigma\lambda\,\Delta\eta_\perp\cdot \xi_\perp\right],\qquad K=\sqrt{-s}.
\end{equation}
For real \(\Delta\eta\) and \(\lambda>0\) this is never real and negative, because \(\Delta\eta_\perp\cdot \xi_\perp=0\) requires \((\Delta\eta_\perp)^2\le0\). The principal square root is therefore analytic on real \(\Delta\eta\). For spacelike \(\Delta\eta_\perp\), \(D_{\sigma,\lambda}=\ii\sqrt{sX_\lambda^2}\) tends to \(\ii\sqrt{s\,(\Delta\eta_\perp)^2}\) as \(\lambda\to0^+\). With \(\Delta\eta_\perp\) timelike, \(\Delta\eta_\perp\cdot \xi_\perp\) has the sign of \(\Delta\eta_\perp^0\). The argument of the square root reaches the negative real axis from below when \(\sigma \Delta\eta_\perp^0>0\) and from above otherwise, and the limit is \(\sigma\,\operatorname{sgn}(\Delta\eta_\perp^0)\sqrt{-s\,(\Delta\eta_\perp)^2}\), as in eq.~\eqref{eq:classes}. At \(\Delta\eta=0\) the displaced root is \(\ii\lambda\sqrt{(\xi\cdot k)^2-s\,\xi^2}\) for either \(\sigma\). This value is continuous through \(s=0\) and provides the starting value for following the root along the continuation contour at timelike \(k\). Exchanging the two external legs reverses both \(k\) and \(\Delta\eta\) and interchanges the two branches, so that \(\Pi_-(k;\eta_L,\eta_R)=\Pi_+(-k;\eta_R,\eta_L)\).

\subsection{Covariant integral representation for spacelike \texorpdfstring{$k$}{k}}
\label{app:covariant-matter-directions}

This subsection supplies the detailed Minkowski-space analysis of $\Pi(k;\eta_L,\eta_R)$ summarized in Section~\ref{ssec:minkowski-phase-average} and derives the covariant integral representation \eqref{eq:minkowski-phase-shell} of the phase-average $\Phi_\sigma(s,w)$.

For $s=k^2<0$, we use a loop mass $m'$ and write $[F_{m'}]_{\rm PV}=F_m-F_{M_{\rm PV}}$ for the Pauli--Villars subtraction.

\paragraph{Separating scale and direction.}
Set $A_{m'}={m'}^2-s/4$. The propagators combine as
\begin{equation}
 \frac{1}{P_+P_-}=\frac12\int_{-1}^{1}
 \frac{\dd x}{[\ell^2+x(k\cdot\ell)-A_{m'}+\ii\epsilon]^2}.
 \label{eq:app-direction-feynman}
\end{equation}
Write $r=k\cdot\ell$, $v_\ell=\ell/r$, and $t=1/r$. Inserting $\int\dd r\,\delta(r-k\cdot\ell)$ and rescaling $\ell=r v_\ell$ gives the measure
\begin{equation}
 \dd^4\ell=|r|^3\,\dd r\,\dd^4v_\ell\,\delta(k\cdot v_\ell-1)
          =\frac{\dd t}{|t|^5}\,\dd^4v_\ell\,\delta(k\cdot v_\ell-1).
\end{equation}
Combining the factor of $t^4$ from the two propagators with the measure $\dd t/|t|^5$ leaves $\dd t/|t|$. The remaining integrand is invariant under $(t,x)\mapsto(-t,-x)$ at fixed $v_\ell$, so restricting
the integration to $t>0$ and multiplying by two cancels
the factor of $1/2$ in eq.~\eqref{eq:app-direction-feynman}. Starting with real $v_\ell$ and undeformed $\Delta\eta$, the single-mass expression becomes
\begin{equation}
 \Pi_{m'}=-\frac{\ii g^2}{2(2\pi)^4}
 \int\dd^4v_\ell\,\delta(k\cdot v_\ell-1)\,e^{\ii\rho\Delta\eta\cdot v_\ell}
 \int_0^\infty\frac{\dd t}{t}\int_{-1}^1\dd x\,
 \frac{1}{[v_\ell^2+x t-A_{m'} t^2+\ii\epsilon t^2]^2}.
 \label{eq:app-direction-t}
\end{equation}
We use the same $v_\ell$ and the same limits of integration in $t$ for both masses in the Pauli--Villars subtraction.

\paragraph{Integrating the scale with Pauli--Villars subtraction.}
At each mass, change variables from $x$ to $w=x t-A_{m'} t^2$. Then $\dd t\,\dd x/t=\dd t\,\dd w/t^2$, with $-t-A_{m'} t^2\le w\le t-A_{m'} t^2$. For $w>0$ the allowed $t$ lie between the roots of $A_{m'} t^2-t+w=0$, provided $w\le w_{m'}=1/(4A_{m'})$. For $w<0$ the two endpoints are $(\sqrt{1-4A_{m'} w}\mp1)/(2A_{m'})$. Taking the difference of their reciprocals gives
\begin{align}
 \int_{\{t>0:\,-t-A_{m'} t^2\le w\le t-A_{m'} t^2\}}\frac{\dd t}{t^2}
 &=\begin{cases}
 -1/w, & w<0,\\[2pt]
 f_{m'}(w)/w, & w>0,
 \end{cases}\notag\\
 f_{m'}(w)&=
 \begin{cases}
 \sqrt{1-w/w_{m'}}, & 0<w<w_{m'},\\
 0, & w\ge w_{m'} .
 \end{cases}
 \label{eq:app-direction-weight}
\end{align}
The negative-$w$ weight is independent of $m'$ and therefore cancels in the Pauli--Villars subtraction. To justify the endpoint at $w=0$, keep a common lower cutoff on $t$ until after subtraction. The reciprocal of the lower integration limit in $t$ is $1/|w|+O(A_{m'})$ as $w\to0$ from either side. The Pauli--Villars-subtracted weight therefore remains bounded near $w=0$ as the common cutoff is removed.

We can first evaluate the scale integral for $\operatorname{Im}v_\ell^2>0$ and then approach real $v_\ell^2$ from above, taking its Feynman boundary value. In this order the $+\ii\epsilon t^2$ in eq.~\eqref{eq:app-direction-t} and the $+\ii\epsilon$ below specify the same Feynman prescription. The contour $\mathcal C$ initially runs along the real $v_\ell^0$ axis. We describe its deformation below. The subtracted result is
\begin{equation}
 \Pi_{\rm PV}=-\frac{\ii g^2}{2(2\pi)^4}
 \int_0^\infty\frac{\dd w}{w}\,[f_m(w)-f_{M_{\rm PV}}(w)]
 \int_{\mathcal C}\dd^4v_\ell\,\delta(k\cdot v_\ell-1)
 \frac{e^{\ii\rho\Delta\eta\cdot v_\ell}}{(v_\ell^2+w+\ii\epsilon)^2}.
 \label{eq:app-direction-double-pole}
\end{equation}

\paragraph{The $v_\ell^0$ contour.}
On the pole surface $k\cdot v_\ell=1$, $v_\ell^2=-w$, the projection $v_{\ell\perp}=v_\ell-k/s$ is timelike, with $v_{\ell\perp}^2=B^2/(-s)$ where $B=\sqrt{1+sw}$ is real throughout the range $0\le w\le w_m$ that contributes to eq.~\eqref{eq:app-direction-double-pole}.  The hyperboloid therefore has two sheets, $\mathcal H_+$ and $\mathcal H_-$, on which $v_{\ell\perp}$ is future and past directed, respectively.  The sheet $\mathcal H_\sigma$ is selected by $\theta(\sigma n\cdot v_{\ell\perp})$ for any future timelike $n$.

Since the double pole is $-\partial_w$ of the simple pole,
we first evaluate the contour integral for the latter. For a future-directed displacement $\xi=q$, choose the time axis along $q_\perp$, which equals $q-k/s$ for $k\cdot q=1$. At fixed $\bm v_{\ell T}$, the two
components of $v_\ell$ transverse to $k$ and $q$, start at $\Delta\eta^0=0$, where the undeformed phase is independent of $v_\ell^0$. Wick-rotate the real $v_\ell^0$ line first, then displace $\Delta\eta$ to $\zeta_\sigma=\Delta\eta+\ii\sigma\lambda q$ with real $\lambda>0$. The displaced phase damps the right half-plane for $\sigma=+1$ and the left half-plane for $\sigma=-1$. We therefore close the contour running from $-\ii\infty$ to $+\ii\infty$ in the corresponding half-plane, enclosing the positive- or negative-$v_{\ell\perp}^0$ pole, respectively. The opposite residue signs compensate for the opposite contour orientations, giving $-2\pi\ii$ times the simple-pole surface integral on $\mathcal H_\sigma$ in either case. We then continue to general $\zeta_\sigma$ on the selected sheet of the hyperboloid. The surface integral is
\begin{equation}
 S_\sigma(w)=
 \int\dd^4v_\ell\,\delta(k\cdot v_\ell-1)\,\delta(v_\ell^2+w)\,
 \theta\bigl(\sigma n\cdot v_{\ell\perp}\bigr)\,e^{\ii\rho\zeta_\sigma\cdot v_\ell}.
 \label{eq:app-direction-surface}
\end{equation}
Applying $-\partial_w$, we therefore obtain $2\pi\ii\,\partial_w S_\sigma(w)$ for the integral over $v_\ell$ in eq.~\eqref{eq:app-direction-double-pole} on either branch. In particular,
\begin{align}
 \left.\Pi_\sigma\right|_{\Delta\eta\to\zeta_\sigma}
 &=\frac{g^2}{16\pi^3}\int_0^\infty\frac{\dd w}{w}
 [f_m(w)-f_{M_{\rm PV}}(w)]\,\partial_w S_\sigma(w),
 \label{eq:app-direction-pi-surface}\\
 \Phi_{\sigma,\lambda}(s,w)&=\frac{2B}{\pi}\,\partial_w S_\sigma(w).
 \label{eq:app-direction-surface-phase}
\end{align}
In eq.~\eqref{eq:app-direction-pi-surface}, $\partial_w S_\sigma$ differentiates only $\delta(v_\ell^2+w)$ at fixed $k$ and $\zeta_\sigma$. Equation~\eqref{eq:app-direction-surface-phase} reproduces eq.~\eqref{eq:minkowski-phase-shell}, with the displacement kept until the $\lambda\to0^+$ limit is taken.

To check the phase and normalization, write $X_\lambda=\Delta\eta_\perp+\ii\sigma\lambda q_\perp$ and set $L_\sigma=-\ii\sigma\rho X_\lambda$. We take the root with $\operatorname{Re}\sqrt{L_\sigma^2}>0$. The integral over $\sigma v_{\ell\perp}$ is a Laplace transform on the future-directed sheet of the hyperboloid.
For $L_\sigma$ real future timelike, work in its rest
frame and write $E=\sigma v_{\ell\perp}^0$. The measure then reduces
to $(\pi/K)\,\dd E$, with $E\ge B/K$ and $K=\sqrt{-s}$. Performing that integral and analytically continuing to complex $L_\sigma$ gives
\begin{align}
 S_\sigma(w)&=\frac{\pi}{K\sqrt{L_\sigma^2}}\,
 \exp\!\left[\frac{\ii\rho}{s}\zeta_\sigma\cdot k-\frac{B}{K}\sqrt{L_\sigma^2}\right],\\
 \Phi_{\sigma,\lambda}(s,w)&=\exp\!\left[\frac{\ii\rho}{s}
   \bigl(\zeta_\sigma\cdot k-BD_{\sigma,\lambda}\bigr)\right],
 \qquad D_{\sigma,\lambda}=\ii\sqrt{sX_\lambda^2}.
\end{align}
This gives the root in eq.~\eqref{eq:displaced-root}. At fixed $\Delta\eta$, $\Phi_{\sigma,\lambda}(s,w)\to\Phi_\sigma(s,w)$ as $\lambda\to0^+$.

\paragraph{Isolating the logarithm and taking the large regulator-mass limit.}
Combining eqs.~\eqref{eq:app-direction-pi-surface} and~\eqref{eq:app-direction-surface-phase} gives the weight $[f_m(w)-f_{M_{\rm PV}}(w)]\,\dd w/(wB)$. At finite regulator mass the two terms cancel to leading order as $w\to0$. As $M_{\rm PV}$ increases, the interval $w_{M_{\rm PV}}\ll w\ll w_m$ opens up, with weight $\dd w/w$ and phase tending to $\Phi_\sigma(s,0)$. In fact, integrating $[f_m(w)-f_{M_{\rm PV}}(w)]\,\dd w/w$ gives $\log(w_m/w_{M_{\rm PV}})$. The factor $1/B-1=O(w)$ contributes a finite correction to this logarithm.

Add and subtract $\Phi_\sigma(s,0)$ in the numerator while keeping $1/B$ in both terms. The constant term reproduces the scalar bubble in eq.~\eqref{eq:scalarBubble}, since its remaining integral is the same loop with unit phase. This gives eq.~\eqref{eq:uncontracted} in the form
\begin{align}
 \Pi_\sigma
 &=\Piscalar(s)\,\Phi_\sigma(s,0)+\frac{g^2}{32\pi^2}[R_{m'}]_{\rm PV},\\
 R_{m'}&=\int_0^{w_{m'}}\frac{f_{m'}(w)\,\dd w}{w B}
 \bigl[\Phi_\sigma(s,w)-\Phi_\sigma(s,0)\bigr].
 \label{eq:app-direction-remainder}
\end{align}
At fixed \(k,\rho,\Delta\eta\), the difference of phases is \(O(w)\) and cancels the \(1/w\) in the measure. Since \(w_{m'}=1/(4{m'}^2-s)\), the remainder \(R_{m'}\) falls as \(1/{m'}^2\) for large loop mass.

\section{Spin overlaps of the one-loop self-energy}\label{app:diagonal}\label{app:pair}
We compute the spin overlaps of the one-loop self-energy needed in Section~\ref{sec:overlaps}. The spin factor $\Phi_+(s,w)$ admits two representations, as an integral over loop directions in eq.~\eqref{eq:minkowski-phase-shell} and as an explicit function of the spin coordinates in eq.~\eqref{eq:Phi}. We exploit both to give two independent calculations of the helicity-zero matrix element $\Pi_{00}(s)$. In Appendix~\ref{app:spin-setup} we perform the spin integrals before integrating over loop directions, allowing for arbitrary identical sources. In Appendix~\ref{app:loop-first} we reverse the order of integration, specializing to $V_L=V_R=q$ with $q$ null. The agreement of these calculations provides an important check on our prescriptions. Appendix~\ref{app:spin-unequal} extends the first calculation to unequal sources, allowing us to obtain the general helicity matrix elements near the light cone in Appendix~\ref{app:spin-helicity}.

\subsection{Spin overlaps before integration over loop directions (equal sources)}\label{app:spin-setup}
We take $s=k^2<0$ and normalized sources $k\cdot V_i=1$ whose projections $V_{i\perp}$ are future timelike. We keep the Pauli--Villars mass finite. Let $q$ be future null with $k\cdot q=1$, and use the displacement $\Delta\eta\to\Delta\eta+\ii\lambda q$ of eq.~\eqref{eq:displaced-root}. Let $K=\sqrt{-s}$, $\bar{\rho}=\rho/K$, $\bar{\lambda}=\lambda/K$, and $B=\sqrt{1+sw}$. In $G_\lambda(s,w;V_L,V_R;u_L,u_R)$ we omit the sources when understood and the squared radii when both are one.

\paragraph{Spin integrals at fixed matter direction.}
At fixed \(v_\ell\) on \(\mathcal H_+\), the vertex phases in eq.~\eqref{eq:minkowski-phase-shell} combine with the external sources in eq.~\eqref{eq:G-overlap} to give the two plane waves
\[
 e^{\ii\rho\eta_L\cdot(v_\ell-V_L)},\qquad
 e^{-\ii\rho\eta_R\cdot(v_\ell-V_R)}.
\]
The free spin integral~\eqref{eq:planewave} is even in its argument. For the measures \(\delta'(\eta_i^2+u_i)\) with squared radii \(u_i>0\), we therefore obtain
\begin{equation}
 G_\lambda=\frac{2B}{\pi}\,\partial_w\!
 \int_{\mathcal H_+}\!\dd^4v_\ell\,\delta(k\cdot v_\ell-1)\delta(v_\ell^2+w)\,
 e^{-\rho\lambda q\cdot v_\ell}
 \prod_{i=L,R}J_0\!\left(\rho\sqrt{-u_i(v_\ell-V_i)^2}\right).
 \label{eq:Gdef}
\end{equation}
The derivative $\partial_w$ acts on the entire integral over $\mathcal H_+$ at fixed $V_L,V_R$, which in this representation only depends on $w$ through the $\delta(v_\ell^2+w)$ factor.
In the frame \(k=(0,0,0,K)\), \(q=(1,0,0,-1)/K\), the product of these plane waves grows at most as \(e^{\rho(\sqrt{u_L}+\sqrt{u_R})|v_\ell^0|}\) on the compact spheres of eq.~\eqref{eq:euclid-measure}. For \(\lambda>K(\sqrt{u_L}+\sqrt{u_R})\) the damping dominates this growth, so we can integrate in either order. After the spin integrals the Bessel arguments grow at most as \(\sqrt{v_\ell^0}\), and eq.~\eqref{eq:Gdef} therefore continues analytically to \(\operatorname{Re}\lambda>0\).

\paragraph{The integral over $v_\ell$.}
Put $p=\rho v_{\ell\perp}$ and $Q_i=\rho V_{i\perp}$, so that $p^2=\bar{\rho}^2 B^2$. With $\hat n=Kq_\perp=(k-sq)/K$ as the future unit time axis, write $p=(E,\sqrt{E^2-\bar{\rho}^2 B^2}\,\hat{\bm e}_\phi)$, where $\hat{\bm e}_\phi$ is a unit spatial direction in $k^\perp$. At fixed $s<0$, $2B\,\partial_w=s\,\partial_B$, so eq.~\eqref{eq:Gdef} becomes
\begin{equation}
 G_\lambda=-\frac{e^{\bar{\rho}\bar{\lambda}}}{\bar{\rho}}\,\partial_B\!
 \int_{\bar{\rho}B}^\infty\!\dd E\,e^{-\bar{\lambda}E}
 \int_0^{2\pi}\!\frac{\dd\phi}{2\pi}\,
 \prod_{i=L,R}J_0\!\left(\sqrt{-u_i(p-Q_i)^2}\right).
 \label{eq:woundG}
\end{equation}
At large $E$ the squared Bessel arguments grow as $2u_iE\,Q_i\cdot(1,\hat{\bm e}_\phi)>0$ and the Bessel functions on both legs oscillate. On the opposite component both factors grow exponentially as the damping is removed. Reflecting $v_\ell$, $V_i$ and $q$ through $k/s$ exchanges the sheets and preserves the integrand, so the corresponding overlap for past timelike projections on $\mathcal H_-$ is the same function of the invariants. For a spacelike $Q_i$, $Q_i\cdot(1,\hat{\bm e}_\phi)$ changes sign with angle on either component and the Bessel function on that leg grows over a range of angles.

\paragraph{Identical sources.}
For $V_L=V_R=V$, put $Q_L=Q_R=Q$ and $\sqrt{Q^2}=\bar{\rho}B_V$, with $B_V=\sqrt{1-sV^2}$. Both Bessel factors depend on $Y=-(p-Q)^2=-\rho^2(v_\ell-V)^2$. In the rest frame of $Q$, $Y=2\bar{\rho}B_V E_Q-\bar{\rho}^2(B^2+B_V^2)$, where $E_Q=p\cdot Q/(\bar{\rho}B_V)$. The invariant measure is $\dd E_Q\,\dd\phi/(2\pi)$. Writing $F(Y)=J_0(\sqrt{u_LY})J_0(\sqrt{u_RY})$ and changing variables in eq.~\eqref{eq:woundG} gives
\begin{equation}
 G_\lambda=-\frac{e^{\bar{\rho}\bar{\lambda}}}{2\bar{\rho}^2 B_V}\,\partial_B
 \int_{Y_{\min}}^\infty\!\dd Y\,F(Y)
 \int_0^{2\pi}\!\frac{\dd\phi}{2\pi}\,e^{-\bar{\lambda}\hat n\cdot p},
 \qquad Y_{\min}=-\bar{\rho}^2(B-B_V)^2 .
 \label{eq:spin-first-equal-primitive}
\end{equation}
At fixed $Y,q$, $\partial_B(\hat n\cdot p)$ is bounded at large $Y$ and at worst $O((Y-Y_{\min})^{-1/2})$ near $Y_{\min}$. Since $\hat n\cdot p\ge(\hat n^0-|\bm{\hat n}|)E_Q$ and $F(Y)=O(Y^{-1/2})$ for positive radii, differentiating the damping factor gives $O(\sqrt{\bar{\lambda}})$ as $\bar{\lambda}\to0^+$. The lower limit gives
\begin{equation}
 G(s,w;V,V;u_L,u_R)=
 \left(1-\frac{B}{B_V}\right)F(Y_{\min}).
 \label{eq:spin-first-equal-radii}
\end{equation}
This expression is regular as either radius approaches one. Setting both radii to one yields
\begin{equation}
 G(s,w;V,V)=\left(1-\frac B{B_V}\right)
 J_0^2\!\left(\frac{\rho\sqrt{s}(w+V^2)}{B+B_V}\right).
 \label{eq:spin-first-identical}
\end{equation}
The Bessel factor is entire in its squared argument. At $w=0$, it tends to one as $s\to0$, so $G(s,0;V,V)=-sV^2/2+O(s^2)$ for bounded $V^2$.

\paragraph{The common null source.}
For $V=q$, $B_V=1$ and eq.~\eqref{eq:spin-first-identical} reduces to
\begin{equation}
 G(s,w;q,q)=(1-B)\,
 J_0^2\!\left(\frac{\rho\sqrt{s}\,w}{1+B}\right).
 \label{eq:spin-first-null}
\end{equation}
The scalar-bubble coefficient $G(s,0;q,q)$ vanishes. In the remainder of eq.~\eqref{eq:projected}, we set $y=(4{m'}^2-s)w$ separately for each loop mass $m'$ to put both integrals on the unit interval. We obtain
\begin{equation}
 \Pi_{00}(s)=\frac{g^2}{32\pi^2}
 \left[\int_0^1\frac{\sqrt{1-y}\,\dd y}{yB}
 (1-B)\,J_0^2\!\left(\frac{\rho\sqrt{s}\,w}{1+B}\right)
 \right]_{m'=M_{\rm PV}}^{m'=m},
 \qquad w=\frac{y}{4m'^2-s}.
 \label{eq:spin-first-null-full}
\end{equation}
At fixed $w$, $G=-sw/2+O(s^2)$, so eq.~\eqref{eq:spin-first-null-full} gives $\Pi'_{00}(0)=-g^2/(384\pi^2m^2)$ when the regulator decouples.

The Gaussian average in eq.~\eqref{eq:direct-null-gaussian}, derived for null \(k\), in fact gives \(G_\lambda(s,0;q,q)\) for every spacelike \(k\), even at finite \(\lambda\). To see this, resolve \(v_\ell\) into components along \(k\), \(q\), and a vector \(v_{\ell T}\) transverse to both,
\begin{equation}
 v_\ell=q+x(k-sq)+v_{\ell T},\qquad x=q\cdot v_\ell,\qquad
 -v_{\ell T}^2=2x-sx^2+w,\qquad x\ge-\frac{w}{1+B}.
 \label{eq:spin-direction-coordinates}
\end{equation}
On $\mathcal H_+$ the two delta functions in eq.~\eqref{eq:Gdef} give $\dd x\,\dd\phi/2$, where $\phi$ is the azimuth of $\bm v_{\ell T}$. For $V_L=V_R=q$ the same variable becomes $Y=\rho^2(w+2x)$. At unit radii, integrating over $\phi$ gives
\begin{equation}
 G_\lambda(s,w;q,q)=\frac B{\rho^2}\,\partial_w
 \left[e^{\rho\lambda w/2}
 \int_{Y_{\min}}^{\infty}\!\dd Y\,e^{-\lambda Y/(2\rho)}J_0^2(\sqrt Y)\right],
 \qquad Y_{\min}=\frac{\rho^2sw^2}{(1+B)^2}.
 \label{eq:spin-first-null-regulated}
\end{equation}
At $w=0$, both $Y_{\min}$ and $\partial_wY_{\min}$ vanish, so the derivative of the prefactor gives exactly the Gaussian average in eq.~\eqref{eq:direct-null-gaussian}, for every spacelike $s$. At nonzero $w$ that term vanishes as $O(\sqrt{\lambda})$ when the damping is removed. The moving endpoint gives the factor $1-B$ in eq.~\eqref{eq:spin-first-null}, since $\partial_wY_{\min}=\rho^2(B-1)/B$.

\subsection{Spin overlaps after integration over loop directions (equal null sources)}\label{ssec:newLoopFirst}\label{app:loop-first}
We compute \(\Pi_{00}(s)\) for spacelike \(k\) on the \(\sigma=+\) branch. Take \(k=(0,0,0,K)\) and \(q=(1,0,0,-1)/K\), with \(K=\sqrt{-s}\). We use the displacement in eq.~\eqref{eq:displaced-root} with $\xi=q$. Since $k\cdot q=1$ gives $q$ units of inverse momentum, $\lambda$ has units of momentum. We use the dimensionless parameters $\bar{\rho}=\rho/K$ and $\bar{\lambda}=\lambda/K$.

The calculation has three stages. At large $\lambda$ the displaced phase is analytic throughout the spin-contour deformation, and both measures take their compact Euclidean form, eq.~\eqref{eq:euclid-measure}. A change of variables expresses this in terms of a nested integral that simply encodes the geometry of the compact $\eta$-support, and the CSP phase enters through the one-dimensional $t$ integral in eq.~\eqref{eq:loop-first-t-integral}. That integral is analytic in \(\lambda\) and continues the overlap to small \(\lambda\), where the contour runs along the branch cut of the root. Removing \(\lambda\) then gives the coefficient of the ultraviolet logarithm, which vanishes, and the finite remainder~\eqref{eq:diagonal}. The final paragraphs isolate the contribution of the branch cut and state the result. Appendix~\ref{app:spin-unequal} uses the other order of integration.

We write \(\eta_\parallel\) for the component of a spin coordinate along \(k\), \(\bm x\) for the three components of \(\eta_\perp\) after Wick rotation, and \(\bm\eta_T\) for the two components transverse to both \(k\) and \(q\).

\paragraph{\boldmath Large \(\lambda\).}
With \(\bm\eta_{iT}\) the components of \(\eta_i\) transverse to \(k\) and \(q\), the displaced root $R_\lambda$ in Minkowski spin coordinates has \(R_\lambda^2=|\bm\eta_{LT}-\bm\eta_{RT}|^2-(\Delta\eta^0+\ii \bar{\lambda})^2\). Its branch points are at \(\Delta\eta^0=-\ii \bar{\lambda}\pm|\bm\eta_{LT}-\bm\eta_{RT}|\), and with the principal root its cuts run outward from them along the line \(\operatorname{Im}\Delta\eta^0=-\bar{\lambda}\). At fixed spatial components \(\bm\eta_i\), the poles of the measure on leg \(i\) are at \(\eta_i^0=\pm\sqrt{\omega_i}\), with \(\omega_i=|\bm\eta_i|^2-u_ie^{\ii\varphi}\) as \(u_i\) is carried around the origin. Since \((\operatorname{Im}\sqrt{\omega})^2=(|\omega|-\operatorname{Re}\omega)/2\) for any complex \(\omega\), and here \(|\omega_i|-\operatorname{Re}\omega_i\le u_i(1+\cos\varphi)\), the poles satisfy \(|\operatorname{Im}\eta_i^0|\le\sqrt{u_i}\). Hence \(|\operatorname{Im}\Delta\eta^0|\le\sqrt{u_L}+\sqrt{u_R}\) wherever the two discontinuities sample the phase. For \(\bar{\lambda}>\sqrt{u_L}+\sqrt{u_R}\) the cuts are never reached, and each measure reduces to its compact Euclidean form, eq.~\eqref{eq:euclid-measure}, on a sphere of squared radius $u_i$.

Write \(\eta_i^0=\ii\eta_{i,E}^0\), \(\eta_{\parallel i}=\eta_i^3\) and \(\bm x_i=(\eta_i^1,\eta_i^2,\eta_{i,E}^0)\). Let \(\bm\Delta=\bm x_L-\bm x_R\), \(r_\Delta=|\bm\Delta|\), and let \(z_\Delta=\eta_{L,E}^0-\eta_{R,E}^0\) be its component along Euclidean time. The displaced root in this frame is \(D_{+,\lambda}=\ii KR_\lambda\), with
\begin{equation}
 R_\lambda=\sqrt{\bar{\lambda}^2+r_\Delta^2+2\bar{\lambda}z_\Delta},
 \label{eq:Rroot}
\end{equation}
positive at large \(\bar{\lambda}\). Geometrically, \(R_\lambda\) is the distance from \(\bm\Delta\) to the point at \(-\bar{\lambda}\) on the Euclidean time axis. The two sources contribute \(e^{-\ii\rho\,q\cdot\Delta\eta}\), which cancels the dependence of the phase on \(\eta_{\parallel L}-\eta_{\parallel R}\). The product of the sources with \(\Phi_{+,\lambda}(s,w)\) is \(e^{\bar{\rho}(\bar{\lambda}+z_\Delta)-\bar{\rho}BR_\lambda}\), and the compact form of the spin integrals gives
\begin{equation}
 G_\lambda(s,w)=
 \left.\partial_{u_L}\partial_{u_R}
 \int \prod_{i=L,R}
 \left[
 \frac{\dd\eta_{\parallel i}\,\dd^3\bm x_i}{\pi^2}\,
 \delta\!\left(u_i-\eta_{\parallel i}^2-|\bm x_i|^2\right)
 \right]e^{\bar{\rho}(\bar{\lambda}+z_\Delta)-\bar{\rho}BR_\lambda}
 \right|_{u_L=u_R=1}.
 \label{eq:general_Glambda}
\end{equation}

\paragraph{Variables adapted to the root.}
The exponential in~\eqref{eq:general_Glambda} depends on \(\bm x_L-\bm x_R\) only through its length \(r_\Delta\) and its Euclidean time component \(z_\Delta\). The two $\delta$-functions depend on the individual radii \(r_i=|\bm x_i|\).
At fixed \(r_\Delta\), write \(\bm x_R\) in cylindrical coordinates \((h_R,R_{\rm cyl},\psi)\) about the axis \(\bm\Delta\). Then \(r_R^2=h_R^2+R_{\rm cyl}^2\) and \(r_L^2=(h_R+r_\Delta)^2+R_{\rm cyl}^2\). Their difference fixes \(h_R\), and their Jacobian gives \(R_{\rm cyl}\,\dd R_{\rm cyl}\,\dd h_R=r_L\,\dd r_L\,r_R\,\dd r_R/r_\Delta\) in the positive measure, so that \(\dd^3\bm x_R=r_L\,\dd r_L\,r_R\,\dd r_R\,\dd\psi/r_\Delta\). For the direction of \(\bm\Delta\), use its Euclidean time component \(z_\Delta\) and its azimuth \(\phi\), so that \(\dd^3\bm\Delta=r_\Delta\,\dd r_\Delta\,\dd z_\Delta\,\dd\phi\). Together these give
\begin{equation}
 \dd^3\bm x_L\,\dd^3\bm x_R
 =r_L\,\dd r_L\,r_R\,\dd r_R\,
 \dd\phi\,\dd r_\Delta\,\dd z_\Delta\,\dd\psi,
 \qquad
 \begin{gathered}
 |r_L-r_R|\le r_\Delta\le r_L+r_R,\\
 -r_\Delta\le z_\Delta\le r_\Delta,
 \end{gathered}
 \label{eq:magicMeasure}
\end{equation}
 where \(\phi\) and \(\psi\) are respectively azimuths of $\bm\Delta$ about the time axis and of \(\bm x_R\) about \(\bm\Delta\), both running from \(0\) to \(2\pi\). In these variables the measure does not depend on \(z_\Delta\). Now change variables from \(z_\Delta\) to \(t=R_\lambda-\bar{\lambda}\),
\begin{equation}
 z_\Delta=t+\frac{t^2-r_\Delta^2}{2\bar{\lambda}},\qquad
 \dd z_\Delta=\left(1+\frac{t}{\bar{\lambda}}\right)\dd t,\qquad -r_\Delta<t<r_\Delta.
 \label{eq:t-variable}
\end{equation}
The limits follow at $\bar{\lambda}>\sqrt{u_L}+\sqrt{u_R}$ from \(R_\lambda=\bar{\lambda}\pm r_\Delta\) at \(z_\Delta=\pm r_\Delta\). The \(z_\Delta\) integral becomes
\begin{equation}
 \int_{-r_\Delta}^{r_\Delta}\dd t\,
 \left(1+\frac{t}{\bar{\lambda}}\right)
 \exp\!\left[\bar{\rho}(1-B)(\bar{\lambda}+t)-\frac{\bar{\rho}}{2\bar{\lambda}}\left(r_\Delta^2-t^2\right)\right].
 \label{eq:loop-first-t-integral}
\end{equation}

\paragraph{\boldmath Lowering \(\lambda\).}
The advantage of the change of variables in eq.~\eqref{eq:t-variable} is now apparent. The square root has disappeared from the integrand, and the limits of integration in eq.~\eqref{eq:loop-first-t-integral} are independent of \(\lambda\). Even the point at which the square root vanishes, \(t=-\bar{\lambda}\), is perfectly regular. Indeed, the integrand vanishes there. Since all remaining integrations are over bounded domains, eq.~\eqref{eq:loop-first-t-integral} provides the analytic continuation of the spin integral to arbitrarily small positive \(\lambda\).\footnote{Equivalently, we can hold \(\lambda\) fixed at any positive value and evaluate the discontinuities in \(u_L\) and \(u_R\) on sufficiently small circles that the poles never encounter the branch cuts, then analytically continue the result to unit radii.}

The proximity of the branch cuts to the real \(\eta^0\) axes at small \(\lambda\) poses no intrinsic difficulty for the discontinuity prescription. As the poles cross a cut, the integration contours simply follow them onto the second sheet. The advantage of starting at large \(\lambda\) is that it suggests a change of variables in which the integration contour remains a fixed real interval for all \(\lambda>0\).

It is instructive to see what the continuation does in the original variable. The branch point \(R_\lambda=0\) is at \(z_\Delta=z_b\equiv-(\bar{\lambda}^2+r_\Delta^2)/(2\bar{\lambda})\). It lies below \(-r_\Delta\) and reaches the lower limit of the \(z_\Delta\) integral when \(\bar{\lambda}=r_\Delta\). For \(\bar{\lambda}<r_\Delta\) the image of the \(t\) interval starts at \(z_\Delta=-r_\Delta\), runs out to the branch point with \(R_\lambda\) negative, returns to \(-r_\Delta\) with \(R_\lambda\) positive, and then covers \(-r_\Delta<z_\Delta<r_\Delta\). On the added piece \(|z_\Delta|>r_\Delta\), so the transverse components of \(\bm\Delta\) are imaginary and the integration has left the real Euclidean spheres. At the lower limit \(R_\lambda=\bar{\lambda}-r_\Delta\), which is negative, and not \(|\bar{\lambda}-r_\Delta|\). This is the sign in eq.~\eqref{eq:classes}. In particular, for a separation along the time axis, \(\bm\eta_{LT}=\bm\eta_{RT}\), the displaced root is linear, \(R_\lambda=\bar{\lambda}+z_\Delta\), and as \(\lambda\to0\) it continues to \(D_+=K\,\Delta\eta_\perp^0\), which is odd in \(\Delta\eta_\perp^0\). The principal root would give \(K|\Delta\eta_\perp^0|\), which is on neither branch. The added piece of contour along the cut is the new contribution anticipated in Section~\ref{ssec:newEtaIntegral}, which the compact formula~\eqref{eq:euclid-measure} with the principal root omits. Figure~\ref{fig:branchcut} shows the continuation, both in the \(\eta^0\) plane of one leg and in the variable \(z_\Delta\).
\begin{figure}[htbp]
\centering
\begin{tikzpicture}[>=Stealth,scale=1.0, every node/.style={font=\footnotesize}]
 \newcommand{\cutline}[3]{\draw[gray!70!black,semithick] #1 \foreach \i in {1,...,#2} { -- ++(#3,.06) -- ++(#3,-.06)};}
 \newcommand{\bpt}[1]{\draw[gray!70!black,thick] #1 ++(-.07,-.07) -- ++(.14,.14) #1 ++(-.07,.07) -- ++(.14,-.14);}
 \begin{scope}
   \draw[->,gray] (-2.35,0)--(2.4,0) node[right] {\(\operatorname{Re}\eta^0\)};
   \draw[->,gray] (0,-2.35)--(0,1.95) node[above] {\(\operatorname{Im}\eta^0\)};
   \cutline{(-.32,-2.00)}{14}{-.065}
   \cutline{(.32,-2.00)}{14}{.065}
   \bpt{(-.32,-2.00)} \bpt{(.32,-2.00)}
   \node[gray!70!black,anchor=west] at (.75,-1.72) {\(\operatorname{Im}\eta^0=-\bar{\lambda}\)};
   \draw[thick,->] (-2.15,0) .. controls (-1.3,0) and (-1.2,-1.55) .. (-.45,-1.55);
   \draw[thick] (-.45,-1.55) .. controls (1.25,-1.55) and (-1.15,1.45) .. (.33,1.55)
      .. controls (1.15,1.62) and (1.3,0) .. (2.15,0);
   \fill[contour] (0,-1.10) circle(2.6pt) node[left=3pt] {$-\ii\beta$};
   \fill[contour2] (0,1.10) circle(2.6pt) node[right=3pt] {$+\ii\beta$};
   \node[below,align=center] at (0,-2.55) {(a) Large \(\lambda\): the cuts lie below\\ the region swept by the poles.};
 \end{scope}
 \begin{scope}[xshift=7.1cm]
   \draw[->,gray] (-2.35,0)--(2.4,0) node[right] {\(\operatorname{Re}\eta^0\)};
   \draw[->,gray] (0,-2.35)--(0,1.95) node[above] {\(\operatorname{Im}\eta^0\)};
   \cutline{(-.30,-.42)}{15}{-.065}
   \cutline{(.30,-.42)}{15}{.065}
   \bpt{(-.30,-.42)} \bpt{(.30,-.42)}
   \node[gray!70!black,anchor=west] at (.95,-.72) {\(\operatorname{Im}\eta^0=-\bar{\lambda}\)};
   \draw[thick,->] (-2.15,0) -- (-1.78,0);
   \draw[thick] (-1.80,0) .. controls (-1.52,0) and (-1.42,-.18) .. (-1.34,-.42);
   \draw[thick] (-.98,-.42) .. controls (-1.02,-.18) and (-.92,0) .. (-.70,0)
      .. controls (-.30,0) and (-.80,1.58) .. (.10,1.58)
      .. controls (.98,1.58) and (1.25,0) .. (2.15,0);
   \draw[thick,dashed] (-1.34,-.42) .. controls (-1.16,-1.05) and (-.80,-1.78) .. (0,-1.78)
      .. controls (.85,-1.78) and (.85,-.80) .. (0,-.80)
      .. controls (-.45,-.80) and (-.86,-.72) .. (-.98,-.42);
   \fill[contour] (0,-1.10) circle(2.6pt) node[left=3pt] {$-\ii\beta$};
   \fill[contour2] (0,1.10) circle(2.6pt) node[right=3pt] {$+\ii\beta$};
   \node[below,align=center] at (0,-2.55) {(b) Small \(\lambda\): the contour reaches the\\ lower pole through the cut (dashed: second sheet).};
 \end{scope}
 \begin{scope}[xshift=3.9cm,yshift=-5.0cm]
   \draw[->,gray] (-4.75,0)--(3.3,0) node[right] {\(\operatorname{Re}z_\Delta\)};
   \draw[->,gray] (0,-.75)--(0,.95) node[above] {\(\operatorname{Im}z_\Delta\)};
   \cutline{(-3.30,0)}{10}{-.065}
   \bpt{(-3.30,0)}
   \node[gray!70!black,above=3pt] at (-3.30,0) {\(z_b\)};
   \draw[thick,dashed,->] (-1.60,-.11) -- (-2.55,-.11);
   \draw[thick,dashed] (-2.50,-.11) -- (-3.30,-.11) arc (270:180:.11);
   \draw[thick] (-3.41,0) arc (180:90:.11);
   \draw[thick,->] (-3.30,.11) -- (-2.35,.11);
   \draw[thick] (-2.40,.11) -- (-1.78,.11) .. controls (-1.66,.11) and (-1.62,0) .. (-1.48,0);
   \draw[thick,->] (-1.50,0) -- (.55,0);
   \draw[thick] (.50,0) -- (1.60,0);
   \fill (-1.60,-.11) circle(1.8pt);
   \fill (1.60,0) circle(1.8pt);
   \node[below=2pt] at (-1.42,-.11) {\(-r_\Delta\)};
   \node[below=2pt] at (1.60,0) {\(r_\Delta\)};
   \node[below=2pt] at (-2.55,-.11) {\(R_\lambda<0\)};
   \node[above=2pt] at (-2.40,.11) {\(R_\lambda>0\)};
   \node[above=2pt] at (.80,0) {\(R_\lambda>0\)};
   \node[below,align=center] at (-.55,-1.0) {(c) The same continuation in the variable \(z_\Delta\), for \(\bar{\lambda}<r_\Delta\).};
 \end{scope}
\end{tikzpicture}
\caption{The continuation to small \(\lambda\). Panels (a) and (b) show the $\eta_L^0$ plane with $\eta_R^0=0$. The branch cuts of the displaced root lie along $\operatorname{Im}\eta_L^0=-\bar\lambda$. After $u_L$ has been carried once around the origin, the poles return to $\pm\ii\beta$, with $\beta=\sqrt{u_L-|\bm\eta_L|^2}$, as in Figure~\ref{fig:mainpoletransport}. (a) For \(\lambda>K(\sqrt{u_L}+\sqrt{u_R})\) the cuts lie below the region swept by the poles, and both residues are taken on the first sheet. (b) At small \(\lambda\) and small transverse separation of the two spin coordinates, the pole that descends to $-\ii\beta$ passes below a cut. The contour follows it onto the second sheet of the root (dashed), and its residue is taken with \(R_\lambda\to-R_\lambda\). (c) The same continuation in the variable \(z_\Delta\) of eq.~\eqref{eq:t-variable}, for \(\bar{\lambda}<r_\Delta\). The contour starts at \(-r_\Delta\) with \(R_\lambda=\bar{\lambda}-r_\Delta<0\), runs to the branch point \(z_b\), returns with \(R_\lambda>0\), and then covers \(-r_\Delta<z_\Delta<r_\Delta\).}
\label{fig:branchcut}
\end{figure}

\paragraph{The coefficient of the ultraviolet logarithm.}
The coefficient of the ultraviolet logarithm in eq.~\eqref{eq:projected} is $G(s,0)$. At $w=0$ the term \(\bar{\rho}(1-B)(\bar{\lambda}+t)\) in the exponent of eq.~\eqref{eq:loop-first-t-integral} vanishes even at finite \(\lambda\), so the odd term \(t/\bar{\lambda}\) in the measure integrates to zero. In the remaining integral, \(t\) has the same range and measure as \(z_\Delta\) in eq.~\eqref{eq:magicMeasure}. We may therefore equate
$\int\dd t\,e^{-\frac{\bar{\rho}}{2\bar{\lambda}}(r_\Delta^2-t^2)}$ with an identical integral over $z_{\Delta}$, $\int\dd z_{\Delta}\,e^{-\frac{\bar{\rho}}{2\bar{\lambda}}(r_\Delta^2-z_{\Delta}^2)}$ and invert the change of variables \eqref{eq:magicMeasure} to obtain
\begin{equation}
 G_\lambda(s,0)=
 \left.\partial_{u_L}\partial_{u_R}
 \int \prod_{i=L,R}
 \left[
 \frac{\dd\eta_{\parallel i}\,\dd^3{\bm x}_i}{\pi^2}\,
 \delta\!\left(u_i-\eta_{\parallel i}^2-|{\bm x}_i|^2\right)
 \right]e^{-\frac{\bar{\rho}}{2\bar{\lambda}}|\bm\eta_{LT}-\bm\eta_{RT}|^2}
 \right|_{u_L=u_R=1},
 \label{eq:uv-relabel}
\end{equation}
with \(\bm\eta_{iT}=(\eta_i^1,\eta_i^2)\), where we have used $r_\Delta^2 = z_\Delta^2+|\bm\eta_{LT}-\bm\eta_{RT}|^2$.
The components \(\eta_{i,E}^0\) and \(\eta_{\parallel i}\) now enter only through the \(\delta\) functions. Integrating over these two components in polar coordinates gives a uniform measure on the transverse disk \(|\bm\eta_{iT}|^2\leq u_i\). Differentiating with respect to \(u_i\) picks out its boundary, as in Appendix~\ref{app:free},
\begin{equation}
 \begin{aligned}
 &\partial_{u_i}\int\dd\eta_{\parallel i}\,\dd\eta_{i,E}^0\,
 \delta\!\left(\eta_{\parallel i}^2+(\eta_{i,E}^0)^2+|\bm\eta_{iT}|^2-u_i\right)\\
 &\qquad=\pi\,\partial_{u_i}\Theta\!\left(u_i-|\bm\eta_{iT}|^2\right)
 =\pi\,\delta\!\left(u_i-|\bm\eta_{iT}|^2\right).
 \end{aligned}
 \label{eq:circle-delta}
\end{equation}
At \(u_L=u_R=1\) each spin integral therefore reduces to an average over the unit circle. The integrand depends only on the relative angle \(\theta\) between the two transverse spin coordinates, through \(|\bm\eta_{LT}-\bm\eta_{RT}|^2=2(1-\cos\theta)\). Using \(\bar\rho/\bar\lambda=\rho/\lambda\), we obtain
\begin{equation}
 G_\lambda(s,0)=
 \int_0^{2\pi}\frac{\dd\theta}{2\pi}\,
 e^{-(\rho/\lambda)(1-\cos\theta)}
 =e^{-\rho/\lambda}I_0(\rho/\lambda)
 \;\underset{\lambda\to0^+}{\sim}\;\sqrt{\frac{\lambda}{2\pi\rho}} .
 \label{eq:uv-bessel}
\end{equation}
In the physical limit $\lambda\to 0$, the coefficient of the ultraviolet logarithm vanishes for every spacelike \(s\). Only spin coordinates whose transverse directions agree to within an angle of order \(\sqrt{\lambda/\rho}\) contribute, and their measure vanishes with \(\lambda\).

The finite-$\lambda$ result elucidates the qualitative difference between \(\rho=0\) and arbitrarily small nonzero $\rho$ in terms of an order of limits: Taking $\rho\to 0$ at finite $\lambda$ in \eqref{eq:uv-bessel} yields $e^0 I_0(0)=1$, recovering the usual ultraviolet logarithm.  For any nonzero $\rho$, the $\lambda\to0$ limit instead evaluates the large-argument behavior of $I_0$.  Its exponential growth is canceled by the prefactor, leaving $\sqrt{\lambda}$ damping and a vanishing limit.

The choice of branch matters. For the same external sources, reversing the displacement in~\eqref{eq:general_Glambda} replaces the Gaussian damping in~\eqref{eq:loop-first-t-integral} by exponential growth. The integral remains finite at fixed \(\lambda>0\), but the overlap with \(\Pi_-\) diverges as \(\lambda\to0^+\) and so is not defined.

\paragraph{Check at null momentum.}
At nonzero null \(k\) there is no square root, and the coefficient of the scalar bubble follows in a few lines. By Section~\ref{ssec:Minkowski_loop} the phase is \(\Phi_+(0,0)=\exp[\ii\rho\,\Delta\eta^2/(2\,k\cdot\Delta\eta)]\). The displacement \(\Delta\eta\to\Delta\eta+\ii\lambda q\) gives \(\Phi_{+,\lambda}(0,0)\), which we multiply by the two sources. Their product \(e^{-\ii\rho\,q\cdot\Delta\eta}\) cancels the part of the phase that depends on \(q\cdot\Delta\eta\), leaving
\begin{equation}
 \exp\!\left[-\frac{\ii\rho\,|\bm\eta_{LT}-\bm\eta_{RT}|^2}{2(k\cdot\Delta\eta+\ii\lambda)}\right],
\end{equation}
where \(\bm\eta_{LT}-\bm\eta_{RT}\) is the separation transverse to \(k\) and \(q\). For sufficiently large \(\lambda\), the integrand is analytic on the two Euclidean three-spheres of eq.~\eqref{eq:compact}. The spin integral at null momentum (Appendix~\ref{app:free}) sets \(k\cdot\eta_i=0\) on each leg and averages its transverse spin coordinate over the unit circle. With \(\theta\) the angle between the two coordinates, \(|\bm\eta_{LT}-\bm\eta_{RT}|^2=2(1-\cos\theta)\), and continuing to \(\lambda>0\) gives \(G_\lambda(0,0)=e^{-\rho/\lambda}I_0(\rho/\lambda)\), the same as eq.~\eqref{eq:uv-bessel}.

\paragraph{\boldmath The limit \(\lambda\to0\) for all \(w\).}
We now extract the part that survives at nonzero \(w\). The same argument gives a second derivation of the \(w=0\) result. At small \(\lambda\) the quadratic term in the exponent of eq.~\eqref{eq:loop-first-t-integral} suppresses the integrand except within layers of width \(\bar{\lambda}/(\bar{\rho}\,r_\Delta)\) about \(t=\pm r_\Delta\). The factor \(1/\bar{\lambda}\) in the measure is what produces a finite limit from these layers. To isolate it, note that the derivative of the exponent is \(\bar{\rho}(1-B)+\bar{\rho}t/\bar{\lambda}\). With \(c=\bar{\rho}(1-B)\), integration by parts yields
\begin{equation}
 e^{c\bar{\lambda}}\left[
 \frac{e^{cr_\Delta}-e^{-cr_\Delta}}{\bar{\rho}}
 +B\int_{-r_\Delta}^{r_\Delta}\dd t\,
 \exp\!\left[ct-\frac{\bar{\rho}}{2\bar{\lambda}}\left(r_\Delta^2-t^2\right)\right]
 \right].
 \label{eq:endpoint-bulk}
\end{equation}
The first term comes from the endpoints $t=\pm r_\Delta$.
In the second term, we replace the integral over \(t\) by the identical integral over \(z_\Delta\), as in eq.~\eqref{eq:uv-relabel}. Apart from the factor \(B\,e^{c\bar{\lambda}}\), this term is the spin integral of \(e^{cz_\Delta-\rho|\bm\eta_{LT}-\bm\eta_{RT}|^2/(2\lambda)}\) over the two measures. Fourier transform its Gaussian with respect to the two components of $\bm\eta_{LT}-\bm\eta_{RT}$. Applying the free integral~\eqref{eq:planewave} to \(e^{cz_\Delta+\ii\bm p\cdot(\bm\eta_{LT}-\bm\eta_{RT})}\) on each leg gives, at unit radii,
\begin{equation}
 \big\langle e^{cz_\Delta-\rho|\bm\eta_{LT}-\bm\eta_{RT}|^2/(2\lambda)}\big\rangle
 =\frac{\lambda}{\rho}\int_0^\infty p\,\dd p\,
 e^{-\lambda p^2/(2\rho)}J_0^2\!\left(\sqrt{p^2-c^2}\right),
\end{equation}
where the brackets denote the two spin integrals in eq.~\eqref{eq:general_Glambda}. We take \(\partial_{u_L}\partial_{u_R}\) before setting \(u_L=u_R=1\). The squared Bessel function is bounded at finite \(p\) and falls as \(O(1/p)\) at large \(p\), so the integral including its prefactor is \(O(\sqrt{\lambda})\).
Aside from the prefactor \(e^{c\bar{\lambda}}\to1\), the endpoint term does not depend on \(\lambda\). It can be written as
\begin{equation}
 \frac{e^{cr_\Delta}-e^{-cr_\Delta}}{\bar{\rho}}
 =(1-B)\int_{-r_\Delta}^{r_\Delta}\dd z_\Delta\,e^{c\,z_\Delta}.
 \label{eq:endpoint-identity}
\end{equation}
In terms of \(\bm x_L\) and \(\bm x_R\), the exponential factorizes, and
\begin{equation}
 G(s,w)=(1-B)\prod_{i=L,R}
 \left[\partial_{u_i}
 \int\frac{\dd\eta_{\parallel i}\,\dd^3\bm x_i}{\pi^2}\,
 \delta\!\left(u_i-\eta_{\parallel i}^2-|\bm x_i|^2\right)e^{\epsilon_i c\,\eta_{i,E}^0}
 \right]_{u_i=1},
 \label{eq:loop-first-factorized}
\end{equation}
with \(\epsilon_L=+1\) and \(\epsilon_R=-1\). Each factor is a free spin integral~\eqref{eq:planewave} and equals \(I_0(c)\). Hence
\begin{equation}
 G(s,w)=(1-B)\,I_0(c)^2
 =(1-B)\,J_0^2\!\left(\frac{\rho\,w\sqrt{s}}{1+B}\right)
 =-\frac{sw}{2}+O(s^2),
 \qquad c^2=-\frac{\rho^2s\,w^2}{(1+B)^2}.
 \label{eq:diagonal}
\end{equation}
This agrees with the spin-first result in eq.~\eqref{eq:spin-first-null}.

\paragraph{What the branch cut contributes.}
We can now see why it matters that \(R_\lambda=\bar{\lambda}-r_\Delta\) at the lower limit of integration, even when this quantity is negative. Had the root been reset to its principal value at small \(\lambda\), the \(z_\Delta\) integral at \(w=0\) would give, as \(\lambda\to0\), a nonzero coefficient for the scalar bubble. The piece of contour along the cut contributes the opposite amount:
\[
 \int_{-r_\Delta}^{r_\Delta}\dd z_\Delta\,e^{\bar{\rho}(z_\Delta-r_\Delta)}
 =\frac{1-e^{-2\bar{\rho}r_\Delta}}{\bar{\rho}},
 \qquad
 -\int_{-\infty}^{-r_\Delta}\dd z_\Delta\,e^{\bar{\rho}z_\Delta}\,2\sinh(\bar{\rho}r_\Delta)
 =-\frac{1-e^{-2\bar{\rho}r_\Delta}}{\bar{\rho}}.
\]
At general \(w\) the principal root alone would give \(e^{-\bar{\rho}Br_\Delta}\,2\sinh(\bar{\rho}r_\Delta)/\bar{\rho}\), which depends on \(\bar{\rho}=\rho/\sqrt{-s}\) and has an essential singularity at \(s=0\). The piece along the cut contributes \(-e^{-\bar{\rho}r_\Delta}\,2\sinh(\bar{\rho}Br_\Delta)/\bar{\rho}\). Their sum is the endpoint term \(2\sinh(cr_\Delta)/\bar{\rho}\) of eq.~\eqref{eq:endpoint-bulk}. Factoring out \(1-B=-sw/(1+B)\) leaves \(2\sinh(cr_\Delta)/c\), which is entire in \(c^2\). The contribution of the cut is thus what removes the ultraviolet coefficient and what makes the overlap analytic at the light cone.

\paragraph{The result.}
Since \(G(s,0)=0\) exactly, the scalar bubble drops out of eq.~\eqref{eq:projected} before the regulator mass is taken to infinity. In the remainder, \(1-B=-sw/(1+B)\) cancels the \(1/w\) in the measure. We rescale \(w\) as in eq.~\eqref{eq:spin-first-null-full} and expand at fixed \(y\). Using \(\int_0^1\sqrt{1-y}\,\dd y=2/3\) and decoupling the regulator gives
\begin{equation}
 \Pi_{00}(s)=-\frac{g^2 s}{384\pi^2m^2}+O(s^2).
 \label{eq:Pi00}
\end{equation}
This result takes the form of eq.~\eqref{eq:intro-csp}, with $n_J=-1/12$ for the temporal current.
The helicity-zero state remains massless, and the strength of massless exchange receives a finite correction. Equation~\eqref{eq:diagonal} is analytic at \(s=0\) and even in \(\sqrt s\), so eq.~\eqref{eq:Pi00} holds on both sides of the light cone, and the same result follows by direct computation at timelike \(k\) below the pair production threshold.

\subsection{Unequal sources and the equal-radius limit}\label{app:spin-unequal}
To obtain the helicity matrix elements in eq.~\eqref{eq:helgen}, we need to vary $V_L$ and $V_R$ independently about a common null vector $q$. We therefore return to eq.~\eqref{eq:woundG} with $V_{L\perp}$ and $V_{R\perp}$ future timelike. If we set both spin radii to one before taking $\lambda\to0^+$, the overlap need not be differentiable where the sources coincide. We instead keep the radii sufficiently far apart as we take this limit, then analytically continue each result to $u_L=u_R=1$. The two orderings of the radii give the same answer for the null vectors used in eq.~\eqref{eq:helgen}. More generally, their average enters the quadratic action.

\paragraph{Separating the radii.}
We can see the advantage of separating the radii directly from eq.~\eqref{eq:woundG}. At large \(E\), the two Bessel functions oscillate in \(\sqrt E\) with frequencies
\[
 \Omega_i(\phi)=\sqrt{2u_i Q_i\cdot(1,\hat{\bm e}_\phi)}.
\]
We would like one of the two to oscillate faster than the other at every angle. This is the case precisely when \(Q_L-(u_R/u_L)Q_R\) is timelike, or equivalently when \(u_R/u_L<\gamma_-\) or \(u_R/u_L>\gamma_+\), where
\[
 \gamma_\pm=\frac{Q_L\cdot Q_R\pm\sqrt{(Q_L\cdot Q_R)^2-Q_L^2Q_R^2}}{Q_R^2}
\]
are the positive roots of \((Q_L-\gamma Q_R)^2=0\). Both tend to one as \(V_L,V_R\to q\).

In the first range the left Bessel function oscillates faster, and in the second the right one does. Writing the more rapidly oscillating Bessel function of the two as \(J_0=(H_0^{(1)}+H_0^{(2)})/2\), we can tilt the large-\(\sqrt E\) portion of the integration contour slightly upwards for \(H_0^{(1)}\) and downwards for \(H_0^{(2)}\). In either case the exponential decay of the Hankel function more than compensates for the exponential growth of the other Bessel function. Since the difference in frequencies is bounded away from zero at all angles, this remains true for sufficiently small complex variations of the sources. We can therefore take \(\lambda\to0^+\) and obtain an overlap analytic in both sources. We evaluate it below by Laplace transformation.

\paragraph{Laplace transform in the radii.}
The Laplace transform of \(J_0(\sqrt{uY})\) in \(u\), with weight \(e^{-\tau u}\), is \(e^{-Y/(4\tau)}/\tau\). Transform both radii in eq.~\eqref{eq:woundG} with \(\tau_L,\tau_R>0\), and put \(S=\tau_L+\tau_R\) and \(\tau_{\rm eff}=\tau_L\tau_R/S\). The dependence on \(p\) becomes \(e^{-p\cdot P}\), with \(P=\bar{\lambda}\hat n+Q_L/(2\tau_L)+Q_R/(2\tau_R)\) future timelike. In the rest frame of \(P\) the integral over \(E\) and \(\phi\) is \(e^{-\bar{\rho} B\sqrt{P^2}}/\sqrt{P^2}\), so the damping can be removed, and \(\sqrt{P^2}\to M/(2\tau_{\rm eff})\). The transform of the overlap is then
\begin{equation}
 \widehat G=
 \frac{1-\bar{\rho} B/M}{\tau_L\tau_R}
 \exp\!\left[\frac{(Q_L-Q_R)^2}{4S}
             +\frac{(M-\bar{\rho} B)^2}{4\tau_{\rm eff}}\right],\qquad
 M=\frac{\sqrt{(\tau_RQ_L+\tau_LQ_R)^2}}{S}.
 \label{eq:avg-transform}
\end{equation}
For identical sources this transform factorizes and reproduces eq.~\eqref{eq:spin-first-equal-radii}.

\paragraph{Inverting the transform.}
Invert first in $\tau_L$ at fixed $\tau_R$ and put $\zeta=\tau_L/\tau_R$. Then
\begin{align}
 N(\zeta)&=\sqrt{(Q_L+\zeta Q_R)^2},\qquad
 C_\zeta=\frac{\bar{\rho}^2 B^2+Q_L^2+\zeta(\bar{\rho}^2 B^2+Q_R^2)-2\bar{\rho} B N(\zeta)}{4\zeta},\nonumber\\
 \widehat G&=\frac{1}{\zeta\tau_R^2}\left(1-\frac{\bar{\rho} B(1+\zeta)}{N(\zeta)}\right)e^{C_\zeta/\tau_R}.
 \label{eq:inverse-transform}
\end{align}
The root is positive for $\zeta>0$ and has its cut on $[-\gamma_+,-\gamma_-]$. Closing to the left encloses the origin and the cut. On the cut, $\zeta=-\gamma$, so the exponential factors in the inverse Laplace transform combine to give $e^{\tau_R(u_R-\gamma u_L)}$. Since $\mathcal L^{-1}_{\tau\to x}[e^{C/\tau}/\tau]=\Theta(x) I_0(2\sqrt{Cx})$, the cut drops out for $u_R/u_L<\gamma_-$. For $u_R/u_L>\gamma_+$, reversing the order of inversion gives the same contour integral with $L$ and $R$ interchanged. The result for collinear sources follows by continuity within these ranges.

On the small circle about $\zeta=0$, the second inversion gives $I_0(2\sqrt{C_\zeta(u_R+\zeta u_L)})$. To verify this, expand $e^{\zeta\tau_R u_L}$ and $e^{C_\zeta/\tau_R}$ in powers $n,j$. Terms with $n>j$ have zero residue because $C_\zeta$ has at most a simple pole. For $n\le j$ the inverse of $\tau_R^{n-j-1}$ contributes $u_R^{j-n}/(j-n)!$. The binomial sum at each $j$ gives $[C_\zeta(u_R+\zeta u_L)]^j/(j!)^2$. Finally set $z_c=\zeta/(1+\zeta)$, $T_c=z_c(1-z_c)$ and define
\[
 u(z_c)=(1-z_c)u_R+z_c u_L,\quad
 V(z_c)=(1-z_c)V_L+z_c V_R,\quad B_V(z_c)=\sqrt{1-sV(z_c)^2}.
\]
Since $N(\zeta)=(1+\zeta)\bar{\rho} B_V(z_c)$, the result for the first range is
\begin{equation}
 \begin{aligned}
 G_L(s,w;u_L,u_R)&=\oint_0\frac{\dd z_c}{2\pi\ii T_c}
 \left(1-\frac{B}{B_V(z_c)}\right)\\
 &\quad\times I_0\!\left(\sqrt{u(z_c)\left[\frac{\bar{\rho}^2[B-B_V(z_c)]^2}{T_c}+\rho^2(V_L-V_R)^2\right]}\right).
 \end{aligned}
 \label{eq:leftres}
\end{equation}
The small counterclockwise circle excludes $1$ and the zeros of $B_V^2$, and $B_V(0)=+\sqrt{1-sV_L^2}$. Exchanging both sources and radii gives $G_R$. Since $B_V(0)\ne0$, we can keep the same small circle about the origin as we vary $V_L$ and $V_R$ independently in a complex neighborhood of their initial values. The same argument applies with $L$ and $R$ interchanged.
 
\paragraph{Why the two orderings are averaged.}
Both $G_L$ and $G_R$ can be continued to $u_L=u_R=1$ because $I_0(\sqrt Y)$ is entire in $Y$. The sources enter eq.~\eqref{eq:leftres} through \((V_L-V_R)^2\) and
\begin{equation}
 V(z_c)^2=(1-z_c)\,V_L^2+z_c\,V_R^2-T_c\,(V_L-V_R)^2 .
\end{equation}
At unit radii, exchanging the legs exchanges \(V_L^2\) and \(V_R^2\) in this expression and changes nothing else, so \(G_L=G_R\) whenever \(V_L^2=V_R^2\). This includes all pairs of sources with \(V_L^2=V_R^2=0\), in particular those used to generate the helicity matrix elements in eq.~\eqref{eq:helgen}. For sources of unequal norm the two can differ. Interchanging the legs exchanges the cross terms in the quadratic action, so their normalized sum is
\begin{equation}
 G(s,w)=\tfrac12[G_L(s,w;1,1)+G_R(s,w;1,1)] .
 \label{eq:ordered-mean}
\end{equation}
To see why we separate the radii before removing \(\lambda\), consider a simple example at \(w=0\). Take \(Q_R=\bar\rho\hat n\) and \(Q_L=(\bar\rho+d)\hat n\), with \(|d|\ll\bar\rho\). Then \(\bar\rho B_V(z_c)=\bar\rho+d(1-z_c)\), and eq.~\eqref{eq:leftres} gives \(G_L=d/\bar\rho+O(d^2/\bar\rho^2)\), \(G_R=0\). Suppose we had set both radii to one from the outset. For \(d>0\) the left Bessel function oscillates faster, so removing \(\lambda\) gives \(G_L\). For \(d<0\) the right Bessel function oscillates faster, and we obtain \(G_R\). Thus
\begin{equation}
 G_{\rm direct}=\frac{d+|d|}{2\bar\rho}+O(d^2/\bar\rho^2),\qquad
 G=\frac{d}{2\bar\rho}+O(d^2/\bar\rho^2).
 \label{eq:cone}
\end{equation}
The first expression has a cusp at \(d=0\), where the sources coincide. Its derivative depends on which side we approach from. Separating the radii and continuing each result to unit radii gives the second expression, which is analytic when the two sources coincide.

\subsection{Helicity matrix elements near the light cone}\label{app:spin-helicity}
At $w=0$ and $V_L^2=0$, $B=B_V(0)=1$. The prefactor $1-1/B_V$ is $O(z_c)$ and $\bar{\rho}^2(B-B_V)^2/T_c=O(z_c)$, so the integrand of eq.~\eqref{eq:leftres} is regular at zero and $G_L(s,0)=0$ for any allowed $V_R$. Exchanging the labels proves the corresponding result for $G_R$ when $V_R^2=0$. Thus, for two null vectors \(V_L\) and \(V_R\) satisfying \(k\cdot V_L=k\cdot V_R=1\) with future timelike projections, both orderings give \(G(s,0)=0\) on the \(\Phi_+\) branch for every spacelike \(s\), even when \(V_L\ne V_R\). For identical sources $V_L=V_R=V$, $B_V$ is constant. At unit radii the series for $I_0$ and $\operatorname{Res}_0 T_c^{-j-1}=\binom{2j}{j}$ give the check
\begin{equation}
 G(s,w;V,V)=\left(1-\frac B{B_V}\right)
 J_0^2\!\left(\frac{\rho\sqrt{s}(w+V^2)}{B+B_V}\right),\qquad
 B_V=\sqrt{1-sV^2}.
 \label{eq:nonnull}
\end{equation}
This reproduces the equal-source result in eq.~\eqref{eq:spin-first-identical}, including the common null case in eq.~\eqref{eq:spin-first-null}.

To approach a nonzero null momentum $k_0$, take $k(s)=k_0+s q/2$, with $k_0\cdot q=1$, and choose sources satisfying $k(s)\cdot V_i(s)=1$ whose invariants are bounded and analytic in $s$. On the small circle $B_V\to+1$ and
\[
 \bar{\rho}^2[B-B_V(z_c)]^2=-\rho^2 s\,\frac{[w+V(z_c)^2]^2}{[B+B_V(z_c)]^2}.
\]
Thus eq.~\eqref{eq:leftres} is analytic through $s=0$. At unit radii the Bessel factor tends to $J_0(\rho r)$, $r^2=-(V_L-V_R)^2|_0$, and $1-B/B_V=-s[w+V(z_c)^2]/2+O(s^2)$. Taking the residue picks out $V_L^2$, or $V_R^2$ for the other ordering. Their mean gives
\[
 G(s,0)=-\tfrac{s}{4}(V_L^2+V_R^2)|_0\,J_0(\rho r)+O(s^2),\qquad
 G(s,w)-G(s,0)=-\tfrac{sw}{2}J_0(\rho r)+O(s^2w).
\]
The extra factor of $w$ in the second remainder follows from analyticity in $w$ on the circle. At any fixed $s<4m^2$, for $V_L,V_R$ sufficiently close to $q$, the same circle can be used for all $0\le w\le w_m$, since $B>0$ and $B_V$ is separated from zero. The $O(w)$ difference cancels the $1/w$ in eq.~\eqref{eq:projected}, even after any fixed number of source derivatives. Rescaling $w$ as in eq.~\eqref{eq:spin-first-null-full} and using $\int_0^1\sqrt{1-y}\,\dd y=2/3$ gives
\begin{equation}
 \Pi_{LR}(s)=-s\,J_0(\rho r)
 \left[\frac{g^2}{384\pi^2m^2}
       +\frac{\Piscalar(0)}{4}\,(V_L^2+V_R^2)\big|_{s=0}\right]+O(s^2),
 \label{eq:leading-general}
\end{equation}
consistent with eq.~\eqref{eq:spin-first-identical} when $V_L=V_R$. Curiously, the Pauli--Villars-regulated scalar bubble $\Piscalar(0)$ contributes to the slope even for $V_L=V_R=V$ with $V^2\ne0$. This could potentially appear in matter scattering matrix elements, but without computing the full one-loop vertex and resumming the $\Pi$ insertions in the full CSP propagator, its physical interpretation is unclear.

To obtain the diagonal helicity matrix elements, take $V_L=q+\alpha\varepsilon_+$, $V_R=q+\beta\varepsilon_-$ and $z=\rho^2\alpha\beta$. Then $\rho^2(V_L-V_R)^2=4z$ and $\rho^2 V(z_c)^2=-4T_c z$. At $u_L=u_R=1$, the integrands for $G_L$ and $G_R$ are identical. Writing $F(z)=I_0(2\sqrt z)$, we expand in $s$ on the fixed circle and use $\operatorname{Res}_0 T_c^{-1}=1$ and $\operatorname{Res}_0 T_c^{-2}=2$ to obtain
\begin{equation}
 G=-\tfrac{sw}{2}F+
 s^2\left[\tfrac{w^2}{8}F+
 \left(\tfrac{\rho^2w^3}{16}-\tfrac{3w^2z}{8}\right)F'\right]+O(s^3).
 \label{eq:helicityresult}
\end{equation}
The coefficient of $z^n$ in $F$ is $1/(n!)^2$. Acting with eq.~\eqref{eq:helgen} for $n=|h|$ therefore gives
\begin{equation}
 G_{hh}(s,w)=-\frac{sw}{2}+
 s^2\left[\frac{1-3n}{8}w^2+\frac{\rho^2w^3}{16(n+1)}\right]+O_h(s^3).
 \label{eq:Ghh}
\end{equation}
After the same rescaling in eq.~\eqref{eq:projected}, we expand $w=y/(4{m'}^2-s)$ and $1/B$ at fixed $y$. The next two moments of $\sqrt{1-y}$, $4/15$ and $16/105$, then give eq.~\eqref{eq:secondorder}. In particular $\Pi'_{11}(0)=\Pi'_{00}(0)$, as required by the spin-scale test of Section~\ref{sec:spin-scale}.

\paragraph{Timelike momentum.}
For \(V_L,V_R\) near \(q\), the results above continue from spacelike \(s\) to \(0<s<4m^2\). We have also evaluated the overlaps directly at timelike \(k\), with the same two continuations in the spin radii, and the result agrees with \(G_L\) and \(G_R\) of eq.~\eqref{eq:leftres}.

\section{Spin overlaps of the one-loop tadpoles}\label{app:tensor-tadpole}
We derive eqs.~\eqref{eq:tadpolemoment} and~\eqref{eq:tensor-tadpole-overlaps} for the scalar-like and graviton-like currents. In each case the radial matter integral gives the ordinary UV-sensitive tadpole. The spin integrals reduce to averages over a disk, with the graviton-like current requiring just one additional moment.

\paragraph{The spin contour.}
Since \(S'_u[T]=\partial_uS_u[T]\), it suffices to compute \(S_u[T]\) at arbitrary \(u>0\). For \(f\) analytic throughout the contour deformation of Appendix~\ref{app:free}, the \(\eta^0\) integral gives
\begin{equation}
 S_u[f]=\frac{1}{2\pi^2}
 \int_{|\bm\eta|<\sqrt u}\frac{\dd^3\bm\eta}{\beta}
 \left[f(\ii \beta,\bm\eta)+f(-\ii \beta,\bm\eta)\right],\qquad \beta=\sqrt{u-|\bm\eta|^2}.
 \label{eq:tad-shell-sum}
\end{equation}
Choose a future unit timelike \(\xi\) and take \(\xi\cdot k>0\). We displace only the tadpole argument, taking \(f(\eta)=T(\eta_\lambda,k)\) with \(\eta_\lambda=\eta-\ii\lambda\xi\) as in Section~\ref{ssec:tad-scalar}. In the rest frame of \(\xi\) the poles remain at \(\eta^0=\pm\ii \beta\), and we evaluate \(T\) at \(\eta_\lambda^0=\pm\ii \beta-\ii\lambda\). For each fixed \(k\) with \(p_\xi=\sqrt{(\xi\cdot k)^2-k^2}>0\), we first take \(\lambda\) large enough that both residues sample the same branch of the square root in \(T\).

\paragraph{The matter integral.}
Take \(k\) future timelike, \(s=k^2>0\). For real \(\eta\) choose a frame in which \(k\) and \(\eta\) lie in the \(0\)-\(3\) plane with \(0<k^+<k^-\), where \(v^\pm=v^0\pm v^3\). After Wick rotation \(\ell^0=\ii\ell^4\) as in Section~\ref{ssec:Minkowski_loop}, we have
\[
 \ell^3+\ii\ell^4=r_\ell e^{\ii\phi},\qquad \omega=e^{-2\ii\phi},\qquad
 \frac{\eta\cdot\ell_{(4)}}{k\cdot\ell_{(4)}}=\frac{\eta^--\eta^+\omega}{k^--k^+\omega}.
\]
Since \(k^-/k^+>1\), the phase \(F(\omega)=e^{-\ii\rho\,\eta\cdot\ell_{(4)}/(k\cdot\ell_{(4)})}\) is analytic on and inside the unit circle. The angular average picks out its constant term,
\begin{equation}
 \langle F\rangle_\phi=F(0)=e^{-\ii\rho L},\qquad
 L=\frac{\eta^-}{k^-}=\frac{\eta\cdot k-D_\eta}{s},\qquad
 D_\eta=\frac{k^-\eta^+-k^+\eta^-}{2}.
 \label{eq:tad-planar-phase}
\end{equation}
The remaining integrations give \(T_S\), yielding eq.~\eqref{eq:tadpolekernel}.

For the graviton-like current the prefactor
\[
 (k\cdot\ell_{(4)})^2=\frac{r_\ell^2}{4}
 \left[\frac{(k^-)^2}{\omega}-2s+(k^+)^2\omega\right]
\]
introduces a simple pole at \(\omega=0\). By Cauchy's formula, \(\langle F/\omega\rangle_\phi=F'(0)\), so
\[
 \left\langle(k\cdot\ell_{(4)})^2 F\right\rangle_\phi
 =\frac{r_\ell^2}{4}\left[(k^-)^2F'(0)-2sF(0)\right]
 =\frac{r_\ell^2}{2}(-s+\ii\rho D_\eta)e^{-\ii\rho L}.
\]
The polynomial subtractions average to \(-r_\ell^2(s-\ii\rho\,\eta\cdot k)/(2\rho^2)\). Averaging over the remaining angles gives \(r_\ell^2\to 2\ell_E^2/d\) and \(\ell_{(4)}^2\to-4\ell_E^2/d\). Here \(\ell_E\) is the full \(d\)-dimensional Euclidean loop momentum.

We continue eq.~\eqref{eq:tad-planar-phase} to the displaced argument using \(D_{\eta_\lambda}^2=(\eta_\lambda\cdot k)^2-s\eta_\lambda^2\) and \(L(\eta_\lambda,k)=(\eta_\lambda\cdot k-D_{\eta_\lambda})/s\), with the branch specified below. We obtain
\begin{equation}
 T(\eta_\lambda,k)=16T_{\rm GR}
 \left[\left(\frac14-\frac{s-\ii\rho D_{\eta_\lambda}}{4\rho^2}\right)
 e^{-\ii\rho L(\eta_\lambda,k)}+\frac{s-\ii\rho\,\eta_\lambda\cdot k}{4\rho^2}\right].
 \label{eq:tad-direct-tensor-kernel}
\end{equation}
The normalization includes the coupling \(4\kappa\) and the symmetry factor \(1/2\) for a real scalar. Dropping the scaleless integral of unity in \(\ell_E^2/(\ell_E^2+m^2)=1-m^2/(\ell_E^2+m^2)\) gives
\begin{equation}
 -\frac{8\kappa m^2}{d}\,\mu^{4-d}\!
 \int\!\frac{\dd^d\ell_E}{(2\pi)^d}\frac{1}{\ell_E^2+m^2}
 \ \xrightarrow{\ \overline{\rm MS}\ }\
 \frac{\kappa m^4}{8\pi^2}\left(\frac32-\log\frac{m^2}{\mu^2}\right)
 =16T_{\rm GR}.
 \label{eq:tad-tensor-normalization}
\end{equation}
For \(d=4-2\varepsilon\), the \(O(\varepsilon)\) term in \(4/d=1+\varepsilon/2+\cdots\) multiplies the pole and contributes \(1/2\) to the finite constant \(3/2\).

\paragraph{The spin integral at large \(\lambda\).}
In the rest frame of \(\xi\), choose the third axis opposite to \(\bm k\). Then \(k^\pm=\xi\cdot k\mp p_\xi\), so eq.~\eqref{eq:tad-planar-phase} gives \(D_\xi=(k^--k^+)/2=p_\xi\). At \(\eta=0\) this fixes the root and the damping factor,
\begin{equation}
 D_{-\ii\lambda\xi}=-\ii\lambda p_\xi,\qquad
 e^{-\ii\rho L(-\ii\lambda\xi,k)}
 =\exp\!\left[-\frac{\rho\lambda}{\xi\cdot k+p_\xi}\right].
 \label{eq:tad-displaced-center}
\end{equation}
The opposite sign would give \(\xi\cdot k-p_\xi\) in the denominator, which vanishes on the future light cone. We continue \(D_{\eta_\lambda}\) from the root in eq.~\eqref{eq:tad-displaced-center}.

\emph{Reduction to a disk.}
To work in the rest frame of \(k\), we deform the time direction of the compact contour from \(\xi\) to \(k/\sqrt{s}\), keeping the displacement \(-\ii\lambda\xi\) fixed. Throughout the deformation \(\eta\) remains bounded, so \(D_{\eta_\lambda}^2=-\lambda^2p_\xi^2+O(\lambda)\) stays away from zero for sufficiently large \(\lambda\).

In this frame \(D_{\eta_\lambda}^2=s\,\bm{\eta}_\lambda^2\). Choose the third axis along \(\bm\xi\) and write \(\eta^0=\ii t_1\). On the contour,
\[
 t_1^2+\bm\eta^2=u,\qquad
 D_{\eta_\lambda}^2=-\lambda^2p_\xi^2-2\ii\lambda p_\xi\sqrt{s}\,\eta^3+s(u-t_1^2).
\]
Only \(t_1\) and \(\eta^3\) enter the integrand. Integrating out the other two components leaves the uniform measure \(\dd t_1\,\dd\eta^3/\pi\) on \(t_1^2+(\eta^3)^2\le u\).

To eliminate the square root, set \(D_{\eta_\lambda}=-\ii\lambda p_\xi+\sqrt{s}\,t_2\). At fixed \(t_1\), with \(r^2=u-t_1^2\),
\[
 \eta^3=t_2+\frac{\ii\sqrt{s}}{2\lambda p_\xi}(t_2^2-r^2),\qquad
 \dd\eta^3=\left(1+\frac{\ii\sqrt{s}\,t_2}{\lambda p_\xi}\right)\dd t_2.
\]
For \(\lambda p_\xi>\sqrt{su}\), the endpoints \(\eta^3=\pm r\) map to \(t_2=\pm r\) on the chosen branch. The integrand is entire in \(t_2\), so we deform the path to the real interval \([-r,r]\). Denoting the uniform average over \(t_1^2+t_2^2\le u\) by brackets, we find
\[
 S_u[e^{-\ii\rho L}]
 =u\,e^{-\rho\lambda/(\xi\cdot k+p_\xi)}
 \left\langle\left(1+\frac{\ii\sqrt{s}\,t_2}{\lambda p_\xi}\right)e^{(\rho/\sqrt{s})(t_1+\ii t_2)}\right\rangle.
\]

\emph{Disk averages.}
The scalar-like current requires the weights \(1\) and \(t_2\). The factor \(D_{\eta_\lambda}\) in eq.~\eqref{eq:tad-direct-tensor-kernel} adds only \(t_2^2\). In polar coordinates \(t_1+\ii t_2=R e^{\ii\theta}\), angular averaging selects equal powers of \(t_1+\ii t_2\) and \(t_1-\ii t_2\). The radial integral then gives
\[
 \left\langle(t_1+\ii t_2)^m(t_1-\ii t_2)^n\right\rangle=\delta_{mn}\frac{u^n}{n+1}.
\]
Since the weights \(1,t_2,t_2^2\) contain at most two powers of \(t_1-\ii t_2\), expanding the exponential through quadratic order gives the exact result
\begin{equation}
 \left\langle(1,t_2,t_2^2)\,e^{(\rho/\sqrt{s})(t_1+\ii t_2)}\right\rangle
 =\left(1,\frac{\ii\rho u}{4\sqrt{s}},\frac{u}{4}-\frac{\rho^2u^2}{24s}\right).
 \label{eq:tad-disk-moments}
\end{equation}
For the scalar-like current the first two moments give
\begin{equation}
 S_u[e^{-\ii\rho L}]
 =u\,e^{-\rho\lambda/(\xi\cdot k+p_\xi)}
 \left(1-\frac{u\rho}{4\lambda p_\xi}\right).
 \label{eq:tad-scalar-phase-overlap}
\end{equation}
Multiplying by \(T_S\), differentiating before setting \(u=1\), and including the conjugate branch for \(\xi\cdot k<0\), we obtain eq.~\eqref{eq:tadpolemoment}.

For the graviton-like current the product of \(D_{\eta_\lambda}\) and the Jacobian is
\[
 (-\ii\lambda p_\xi+\sqrt{s}\,t_2)\left(1+\frac{\ii\sqrt{s}\,t_2}{\lambda p_\xi}\right)
 =-\ii\lambda p_\xi+2\sqrt{s}\,t_2+\frac{\ii s}{\lambda p_\xi}t_2^2.
\]
The polynomial term uses \(S_u[1]=u\) and \(S_u[\eta^\mu]=0\), so \(S_u[\eta_\lambda\cdot k]=-\ii\lambda u\,\xi\cdot k\) for \(\xi\cdot k>0\). Combining eqs.~\eqref{eq:tad-direct-tensor-kernel} and~\eqref{eq:tad-disk-moments} for both branches gives
\begin{equation}
 \begin{aligned}
 S_u[T]=16T_{\rm GR}\,u\Bigg\{&
 \frac{s-\lambda\rho|\xi\cdot k|}{4\rho^2}
 \\[1pt]&+e^{-\rho\lambda/(|\xi\cdot k|+p_\xi)}
 \left[\frac{\lambda\rho p_\xi-s}{4\rho^2}
       +\frac{2-u}{8}-\frac{u(6-u)\rho}{96\lambda p_\xi}\right]\Bigg\}.
 \end{aligned}
 \label{eq:tensor-shell-moments}
\end{equation}
To isolate \(C\), use \(S'_1[T]-S_1[T]=\left.\partial_u(S_u[T]/u)\right|_{u=1}\). Only the last two terms in brackets contribute, giving eq.~\eqref{eq:tensor-tadpole-overlaps}.

\paragraph{Continuation to null and spacelike momenta.}
The inverse powers of \(\sqrt{s}\) in eq.~\eqref{eq:tad-disk-moments} cancel in eqs.~\eqref{eq:tad-scalar-phase-overlap} and~\eqref{eq:tensor-shell-moments}. To see directly why the spin integrals are regular at \(s=0\), we use eq.~\eqref{eq:tad-shell-sum} in the rest frame of \(\xi\). At fixed nonzero spatial momentum, we decrease the energy \(\xi\cdot k\) through \(p_\xi=|\bm k|\), crossing the light cone. On the branch chosen in eq.~\eqref{eq:tad-displaced-center}, \(D_{\eta_\lambda}=-\ii\lambda p_\xi+O(1)\) uniformly on this contour, so
\[
 L(\eta_\lambda,k)=\frac{\eta_\lambda^2}{\eta_\lambda\cdot k+D_{\eta_\lambda}},\qquad
 \eta_\lambda\cdot k+D_{\eta_\lambda}=-\ii\lambda(\xi\cdot k+p_\xi)+O(1).
\]
For sufficiently large \(\lambda\) the denominator stays away from zero, even at \(s=0\) where \(D_{\eta_\lambda}=\eta_\lambda\cdot k\) and \(L=\eta_\lambda^2/(2\eta_\lambda\cdot k)\). We can therefore continue both spin integrals through the light cone without deforming the contour. For negative energies we use the conjugate branch at \(-k\). For either current the two branches give the same spin integrals at \(\xi\cdot k=0\).

For each fixed \(p_\xi>0\), eqs.~\eqref{eq:tad-scalar-phase-overlap} and~\eqref{eq:tensor-shell-moments} are analytic in \(\lambda\) for all \(\lambda>0\). We continue the integrated expressions to smaller positive \(\lambda\), even when a branch point reaches the original contour. The value of \(\lambda\) needed to justify the contour deformation depends on \(k\). We therefore make this continuation at each momentum before integrating over the packet.

\paragraph{The homogeneous limit.}
On the support of the packet of Section~\ref{ssec:tad-limit}, \(|\xi\cdot k|+p_\xi\le b_f k_\delta\) for some constant \(b_f\). Hence
\begin{equation}
 e^{-\rho\lambda/(|\xi\cdot k|+p_\xi)}
 \le e^{-\rho\lambda/(b_f k_\delta)}.
 \label{eq:tad-packet-damping}
\end{equation}
The singularity \(1/p_\xi\) is integrable in three spatial dimensions. Rescaling \(k\) by \(k_\delta\) shows that its packet average grows at most as \(1/k_\delta\), so the exponential dominates for fixed \(\rho,\lambda>0\). The polynomial term in eq.~\eqref{eq:tensor-shell-moments} vanishes uniformly since \(k^2=O(k_\delta^2)\) and \(|\xi\cdot k|=O(k_\delta)\). The same bounds hold after differentiation in \(u\). Both integrals in eq.~\eqref{eq:tadpole-matching} thus vanish before we remove \(\lambda\), giving \(C'=C=0\) for both currents.

\addtocontents{toc}{\protect\setcounter{tocdepth}{3}}
\bibliographystyle{JHEP}
\bibliography{references}
\end{document}